\documentclass[twocolumn,times,twocolappendix]{aastex701}

\newcommand*{\NTHUP}{Department of Physics, National Tsing Hua University, Hsinchu 30013, Taiwan}
\newcommand*{\NTHUA}{Institute of Astronomy, National Tsing Hua University, Hsinchu 30013, Taiwan}
\newcommand*{\CICA}{Center for Informatics and Computation in Astronomy, National Tsing Hua University, Hsinchu 30013, Taiwan}
\newcommand*{\NCTS}{Physics Division, National Center for Theoretical Sciences, National Taiwan University, Taipei 10617, Taiwan}
\newcommand*{\NTUP}{Department of Physics, National Taiwan University, Taipei 10617, Taiwan}
\newcommand*{\NTUA}{Institute of Astrophysics, National Taiwan University, Taipei 10617, Taiwan}
\newcommand*{\NCSU}{Department of Physics and Astronomy, North Carolina State University, Raleigh, NC 27695, USA}
\newcommand*{\NTUCTP}{Center for Theoretical Physics, National Taiwan University, Taipei 10617, Taiwan}

\newcommand{\rads}[1]{rad~s$^{-1}$}
\newcommand{\gcm}[1]{g~cm$^{-3}$}
\newcommand{\ergg}[1]{erg~g$^{-1}$}
\newcommand{\tpbms}[1]{%
  $t_{\mathrm{pb}} = #1$~ms%
}

\graphicspath{{figures/}}

\usepackage{xeCJK}

\received{\today}
\shorttitle{3D MHD CCSN Simulations}
\shortauthors{Hsieh et al.}

\begin{document}

\title{3D MHD Simulations of Rotating and Magnetized Core-Collapse Supernovae with the GPU-Accelerated GAMER Code}

\author[orcid=0000-0002-8947-723X]{He-Feng Hsieh}
\affiliation{\NTUA}
\affiliation{\NTUP}
\affiliation{\NCTS}
\email[show]{x.geometric@gmail.com}

\author[orcid=0000-0002-4301-8281]{Inhyeok Song}
\affiliation{\NTHUA}
\email{ihsong@gapp.nthu.edu.tw}

\author[orcid=0000-0002-1249-279X]{Hsi-Yu Schive (薛熙于)}
\affiliation{\NTUA}
\affiliation{\NTUP}
\affiliation{\NCTS}
\affiliation{\NTUCTP}
\email{hyschive@phys.ntu.edu.tw}

\author[orcid=0000-0002-1473-9880]{Kuo-Chuan Pan (潘國全)}
\affiliation{\NCTS}
\affiliation{\NTHUA}
\affiliation{\NTHUP}
\affiliation{\CICA}
\affiliation{\NCSU}
\email{kuochuan.pan@gapp.nthu.edu.tw}

\begin{abstract}

We present 17 three-dimensional magnetohydrodynamic core-collapse supernova (CCSN) simulations of a $40M_\odot$ progenitor using the GPU-accelerated \textsc{GAMER} code.
We systematically investigate the effects of rotation ($\Omega_0 = 0$, $0.5$, and $1.0$~rad~s$^{-1}$), magnetic field strength ($B_0 = 0$ to $3 \times 10^{11}$~G), and resolution on the postbounce evolution.
Our highest-resolution models achieve a resolution of $\sim250$~m in the proto-neutron star (PNS) and gain region within $150$~km.
Magnetized models exhibit substantial magnetic-field amplification, reaching $\gtrsim10^{16}$~G near the PNS, largely independent of the initial conditions.
A persistent local maximum in the radial magnetic-field profile develops at $\sim10$--$40$~km, fed by inward advection of amplified flux from the gain region, and migrates inward as the PNS contracts.
The PNS-averaged magnetic energy per unit mass undergoes a two-stage amplification before saturating around $10^{16}$~erg~g$^{-1}$: a magneto-rotational instability-driven stage that proceeds faster in rapidly rotating models, followed by an even faster, advection-driven stage that is most prominent in non-rotating models.
In exploding models, the magnetic-to-turbulent energy ratio in the gain region reaches $\sim1\%$, suggesting magnetic feedback may modulate the explosion dynamics.
For a Galactic CCSN at $10$~kpc, the gravitational-wave emission exhibits oscillation and Standing Accretion Shock Instability features detectable by the current LIGO--Virgo--KAGRA network.
In rapidly rotating models, the PNS-oscillation frequency decreases with increasing magnetic-field strength, providing a potential multi-messenger imprint of magnetic-field amplification.
The source code used in this work is publicly available at the \href{https://github.com/gamer-project/gamer}{GAMER GitHub repository}.

\end{abstract}


\section{Introduction}
\label{sec:introduction}

Core-collapse supernovae (CCSNe) represent the final evolutionary stage of massive stars, resulting in energetic explosions that are among the most violent events in the Universe. The collapsing core releases a large amount of gravitational binding energy, predominantly carried away by neutrinos with an energy of order $10^{53}$~erg. In addition to neutrino emission, CCSNe produce luminous optical transients whose luminosities can rival those of entire galaxies and are also expected to emit gravitational waves (GWs). These signals across multiple observational channels make CCSNe prime targets for multimessenger astronomy \citep{2025ARNPS..75..425J, 2025RvMP...97d1002M, 2026CQGra..43n3001M, 2026arXiv260525879M}.

In the neutrino-driven mechanism, neutrino heating deposits energy in the gain region, which can revive the stalled shock and power the explosion. Multidimensional hydrodynamic instabilities, including neutrino-driven convection and standing accretion shock instability (SASI), enhance the heating efficiency and provide additional turbulent pressure that facilitates shock revival \citep{2007ApJ...654.1006F, 2013ApJ...771...52M, 2015MNRAS.448.2141M}. In addition to hydrodynamic turbulence, magnetic fields could also influence the dynamics of CCSNe. The presence of strong magnetic fields can provide additional magnetic stress against the stalled shock, assisting neutrino-driven shock revival \citep{2014MNRAS.445.3169O, 2020MNRAS.498L.109M, 2022MNRAS.516.1752M, 2023MNRAS.518.3622V}. In rapidly rotating cores, magnetic fields can be amplified to dynamically dominant levels, driving magnetorotational explosions that launch bipolar jets \citep{2012ApJ...750L..22W, 2014ApJ...785L..29M, 2020ApJ...896..102K, 2020MNRAS.492.4613O, 2020MNRAS.494.4665P, 2021MNRAS.507..443B, 2023MNRAS.522.6070P, 2026MNRAS.548ag646S, 2026CQGra..43n5018P}. The origin and amplification of such strong magnetic fields in CCSNe therefore remain key questions.

During the collapse and postbounce phases of CCSNe, magnetic fields can be amplified through several mechanisms: Initial compression during collapse increases the field strength via magnetic flux conservation \citep[e.g.,][]{2014MNRAS.445.3169O}. In the postbounce phase, hydrodynamic instabilities, such as neutrino-driven convection and SASI, drive vortical and turbulent motions in the shock region that can further amplify magnetic fields through small-scale dynamo (SSD) action \citep{2010ApJ...713.1219E, 2012ApJ...751...26E}. Additionally, magnetorotational instability (MRI) can develop in differentially rotating cores, efficiently converting rotational energy into magnetic energy while facilitating angular momentum transport \citep{1998RvMP...70....1B, 2003ApJ...584..954A, 2009A&A...498..241O, 2016MNRAS.456.3782R}. Furthermore, the $\alpha$-$\Omega$ dynamo can operate in the convection zones of the proto-neutron star (PNS) and the gain region, potentially generating robust, large-scale dipolar magnetic fields \citep{2020SciA....6.2732R, 2022ApJ...924...75M, 2024MNRAS.528L..96M}. Collectively, these processes demonstrate that magnetic field amplification is an intrinsic feature of postbounce evolution and may play an important role in the explosion mechanism.

Accurately capturing magnetic field amplification in three-dimensional global CCSN simulations remains challenging because both SSD and MRI are sensitive to numerical resolution. In particular, the exponential growth of magnetic fields through SSD action requires adequately resolving turbulent eddies \citep{2010ApJ...721L.134S, 2011ApJ...731...62F}. Similarly, resolving the fastest-growing mode of MRI demands high spatial resolution in regions with strong rotational shear \citep{2013ApJ...770L..19S, 2015Natur.528..376M, 2016MNRAS.460.3316R}. Consequently, CCSN simulations with insufficient resolution may under-resolve these processes, leading to an underestimation of magnetic field amplification and its dynamical impact on the explosion.

In this work, we conduct a suite of three-dimensional magnetohydrodynamic CCSN simulations with different initial angular velocities, magnetic field strengths, and numerical resolutions to systematically assess their influence on the postbounce evolution.
We also perform hydrodynamic simulations with identical initial conditions but without magnetic fields for comparison.
Our highest-resolution models achieve a spatial resolution of $\sim0.25$~km in both the PNS and the gain region, allowing a detailed treatment of turbulence and magnetic field amplification.

In Section \ref{sec:methods}, we describe the numerical methods, progenitor models, and initial configurations. In Section \ref{sec:dynamics}, we discuss the influence of rotation, magnetic fields, and resolution on the postbounce dynamics. The impacts of the initial configurations and resolution on the evolution of magnetic fields are presented in Section \ref{sec:magfield}. In Section \ref{sec:gw}, we analyze GW emissions and the detectability of characteristic features in our models. A summary and conclusions are provided in Section \ref{sec:summary}.

\section{Numerical Methods}
\label{sec:methods}

We conducted a series of 3D CCSN simulations of a rotating and magnetized progenitor using the magnetohydrodynamics code \textsc{GAMER}\footnote{\url{https://github.com/gamer-project/gamer}} \citep{2018MNRAS.481.4815S, 2018ApJS..236...50Z}. The \textsc{GAMER} code solves the Newtonian magnetohydrodynamics equations in Cartesian coordinates using a hybrid parallelization scheme with MPI, OpenMP, and CUDA to leverage both CPUs and GPUs. The simulations employ the MUSCL–Hancock predictor-corrector time integration scheme \citep{Toro2009} combined with the piecewise parabolic method \citep[PPM;][]{1984JCoPh..54..174C} for spatial reconstruction and the HLLD Riemann solver \citep{2005JCoPh.208..315M}. The divergence-free constraint of the magnetic field is enforced using the constrained transport method \citep{2001JCoPh.174..614B, 2018ApJS..236...50Z}.

To adapt the \textsc{GAMER} code for CCSN simulations, we have incorporated several additional physics modules.
The general relativistic GR effects are accounted for by adopting the effective general relativistic corrections described in \citet{2006A&A...445..273M} (case A), which replaces the monopole component of the Newtonian gravitational potential.
As the relativistic correction is based on a spherically symmetric effective potential, quantities sensitive to the detailed structure of the PNS should be interpreted with this limitation in mind \citep{2018A&A...619A.118C, 2018ApJ...854...63O}.
The implementation of neutrino treatment is based on a parameterized deleptonization scheme \citep{2005ApJ...633.1042L} for the collapse phase and a ray-by-ray, multispecies leakage scheme \citep{2010CQGra..27k4103O, 2014ApJ...785..123C} for the postbounce phase. For the leakage scheme, we employ $180\times360$ rays in the polar and azimuthal directions, respectively. Radially, we use $1024$ bins extending to $3000$~km, with linear spacing of $0.5$~km within the inner $300$~km and logarithmic spacing from $300$ to $3000$~km. In addition, we scale the heating efficiency to $0.75$ so that the maximum stalled shock radius before shock recession and revival is consistent with the 1D results of \citet{2010CQGra..27k4103O}. We employ a modified version of the equation-of-state solver of \citet{2010CQGra..27k4103O}, adapted for integration into the \textsc{GAMER} code and for GPU acceleration. We use the finite-temperature tabulated LS220 equation of state, with a bulk incompressibility of $K = 220$ MeV \citep[LS220;][]{1991NuPhA.535..331L}. The GW emissions are extracted at runtime using the quadrupole formula by evaluating the second-order time derivative of the quadrupole moment \citep{1997PThPS.128..183O}.

We simulate the dynamical evolution of the $40 M_\odot$ zero-age main sequence progenitor model with solar metallicity from \citet{2007PhR...442..269W}. This high-mass progenitor is selected to investigate the explosion dynamics near the threshold of black hole formation under different rotation and magnetic field configurations \citep{2021ApJ...914..140P, 2026CQGra..43n5018P}.
The progenitor compactness $\xi_{2.5}$ is $0.536$ initially and increases to $0.585$--$0.587$ at core bounce across our models, where the compactness parameter is defined as \citep{2011ApJ...730...70O}
\begin{equation}
\xi_M =
\frac{ M / M_\odot }
{R(M_\mathrm{bary} = M)  / 1000~\mathrm{km} },
\end{equation}
with $R$ denoting the radius enclosing the specified baryonic mass.
For rotating models, we impose rotation about the $z$-axis according to
\begin{equation}
  \Omega(r) = \Omega_0 \frac{r_0^2}{r^2 + r_0^2},
\end{equation}
where $r$ is the spherical radius and $r_0 = 1000$~km is the scale length. The magnetic field is initialized from a vector potential following \citet{2007PASJ...59..771S}:
\begin{equation}
  (A_r, A_\phi, A_\theta) = \left(0, \frac{B_0}{2} \frac{R_0^3}{r^3 + R_0^3} r \sin\theta, 0 \right),
\end{equation}
where $R_0 = 1000$~km characterizes the topology of the poloidal field. In this study, we explore the parameter space of $\Omega_0 = 0.0$, $0.5,$ and $1.0$~\rads{}, and $B_0$ ranging from $0$ to $3 \times 10^{11}$~G (see Table~\ref{table:models}).

\begin{figure}[t]
    \centering
    \includegraphics[width=0.44\textwidth]{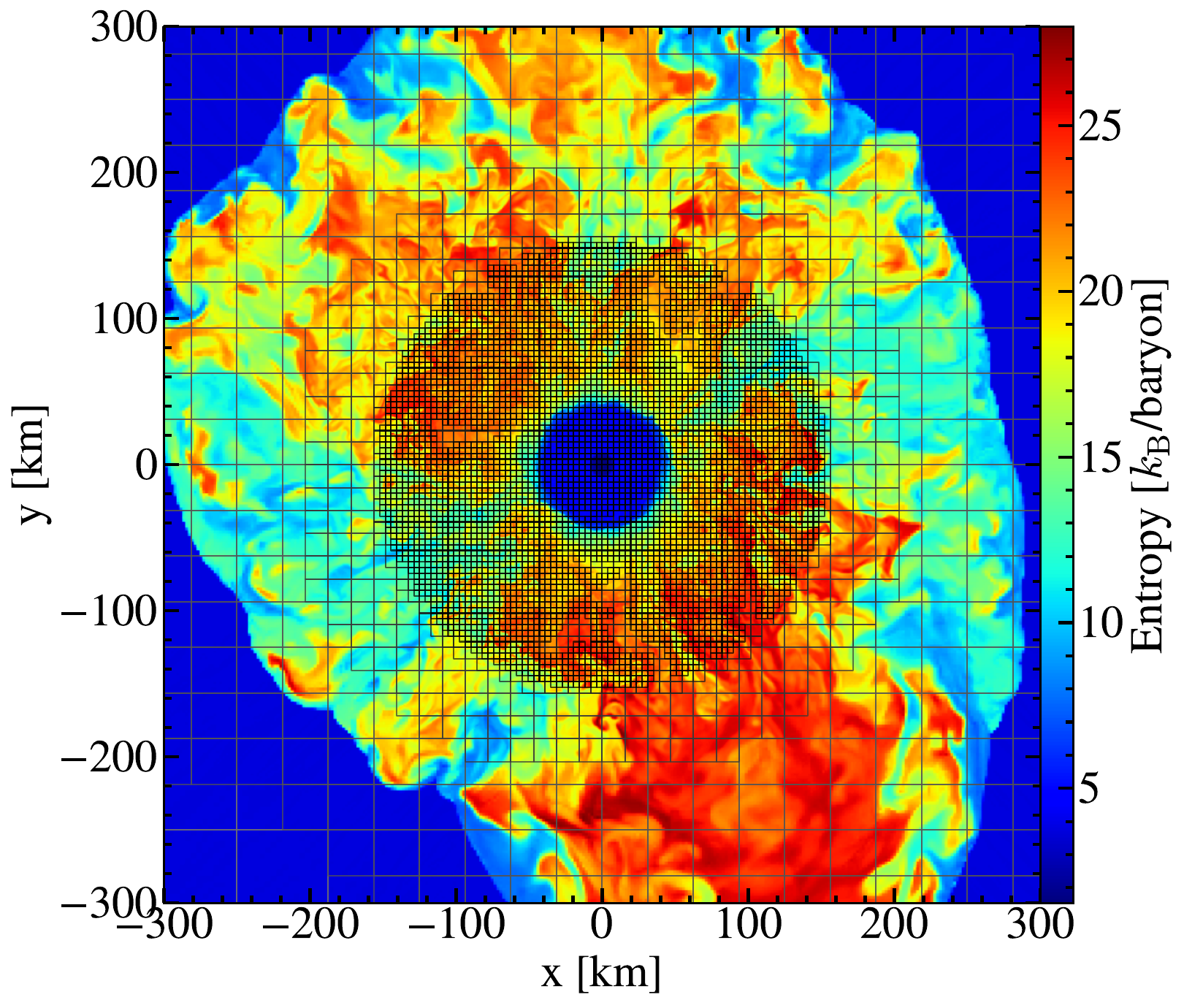}
  \caption{Example of the grid structure and refinement hierarchy for the exploding B11R10H model at \tpbms{250}, overlaid on the entropy distribution in the XY-plane. Each rectangle represents the cross-section of a 3D patch group containing $16^3$ grid cells.}
  \label{fig:grid_setup}
\end{figure}

The simulations are initialized with a base grid resolution of $125$~km, covering a domain of $20,000$~km with an outflow boundary condition at the outer boundary.
Adaptive mesh refinement is applied, with refinement triggered by the L\"ohner error estimator \citep{1987IJNMF...7.1093L}, following an approach similar to that adopted in \textsc{FLASH} \citep{2000ApJS..131..273F}. The estimator evaluates a second derivative normalized by the average gradient of a user-defined field. We apply the error estimator to density, pressure, and entropy, with a threshold of $0.8$ and a filter parameter of $0.01$.
To balance accuracy and computational cost, the effective angular resolution for cells beyond $150$~km is limited to $\Delta h/r > 0.3^\circ$ once the average shock radius exceeds this distance, with $\Delta h$ denoting the cell size.
Overall, our highest-resolution models reach a finest cell size of $\sim250$~m in the PNS and shock region within $r\leq150$~km, while the refinement beyond $150$~km is additionally limited by the angular-resolution criterion.
Figure \ref{fig:grid_setup} illustrates an example of the grid structure and refinement hierarchy for the exploding B11R10H model at $250$~ms postbounce.

\begin{deluxetable*}{ccccccccccc}
\label{table:models}
\tablewidth{0pt}
\tablecaption{Summary of model parameters and physical properties.
Columns from left to right describe the model name, initial magnetic field strength ($B_0$), and initial angular velocity ($\Omega_0$), followed by the finest spatial resolution ($\Delta x_\mathrm{min}$).
Reported physical properties include the explosion time ($t_\mathrm{exp}$), followed by the PNS mass ($M_\mathrm{pns}$) and spherically averaged radius ($R_\mathrm{pns}$) at \tpbms{300}. Magnetic field evolution is characterized by the global maximum field strength at core bounce ($B_\mathrm{max,bounce}$) and at \tpbms{300} ($B_\mathrm{max,300}$). The remaining columns list the magnetic energy per unit mass within the PNS ($\bar{e}_\mathrm{mag,pns}$) and the gain region ($\bar{e}_\mathrm{mag,gain}$) at \tpbms{300}.}
\tablehead{
Model & $B_0$ & $\Omega_0$ & $\Delta x_\mathrm{min}$ &
$t_\mathrm{exp}$ & $M_\mathrm{pns}$ & $R_\mathrm{pns}$ & $B_\mathrm{max,bounce}$ & $B_\mathrm{max,300}$ & $\bar{e}_\mathrm{mag,pns}$ & $\bar{e}_\mathrm{mag,gain}$ \\
& [$G$] & [rad/s] & [km] & [ms] & [$M_\odot$] & [km] & [G] & [G] & [erg/g] & [erg/g]
}
\startdata
B00R00H & $0.0$ & $0.0$ & $\sim 0.25$ & \texttt{X} & $2.20$ & $28.0$ & - & - & - & -  \\
B00R05H & $0.0$ & $0.5$ & $\sim 0.25$ & \texttt{X} & $2.19$ & $30.6$ & - & - & - & -  \\
B00R10H & $0.0$ & $1.0$ & $\sim 0.25$ & $277$ & $2.15$ & $32.8$ & - & - & - & -  \\
B10R00H & $10^{10}$ & $0.0$ & $\sim 0.25$ & \texttt{X} & $2.20$ & $28.1$ & $8.27 \times 10^{13}$ & $5.43 \times 10^{16}$ & $1.24 \times 10^{16}$ & $1.34 \times 10^{14}$
  \\
B10R05H & $10^{10}$ & $0.5$ & $\sim 0.25$ & \texttt{X} & $2.20$ & $30.6$ & $1.13 \times 10^{14}$ & $3.29 \times 10^{16}$ & $1.05 \times 10^{16}$ & $2.47 \times 10^{14}$  \\
B10R10H & $10^{10}$ & $1.0$ & $\sim 0.25$ & $278$ & $2.16$ & $33.7$ & $6.45 \times 10^{13}$ & $5.28 \times 10^{16}$ & $1.44 \times 10^{16}$ & $3.76 \times 10^{16}$  \\
B11R00H & $10^{11}$ & $0.0$ & $\sim 0.25$ & \texttt{X} & $2.20$ & $28.1$ & $8.25 \times 10^{14}$ & $5.06 \times 10^{16}$ & $1.48 \times 10^{16}$ & $8.18 \times 10^{15}$  \\
B11R05H & $10^{11}$ & $0.5$ & $\sim 0.25$ & \texttt{X} & $2.19$ & $30.7$ & $1.10 \times 10^{15}$ & $3.10 \times 10^{16}$ & $7.81 \times 10^{15}$ & $1.35 \times 10^{16}$ \\
B11R10H & $10^{11}$ & $1.0$ & $\sim 0.25$ & $288$ & $2.16$ & $38.6$ & $6.50 \times 10^{14}$ & $2.74 \times 10^{16}$ & $1.88 \times 10^{16}$ & $7.67 \times 10^{16}$  \\
\hline
B09R10L  & $10^{9}$  & $1.0$ & $\sim 1.00$ & $280$ & $2.15$ & $35.6$ & $4.39 \times 10^{12}$ & $2.69 \times 10^{16}$ & $1.84 \times 10^{16}$ & $5.63 \times 10^{15}$  \\
B10R10M  & $10^{10}$ & $1.0$ & $\sim 0.50$ & $288$ & $2.16$ & $32.9$ & $4.38 \times 10^{13}$ & $3.18 \times 10^{16}$ & $1.21 \times 10^{16}$ & $2.17 \times 10^{16}$ \\
B10R10L  & $10^{10}$ & $1.0$ & $\sim 1.00$ & $299$ & $2.16$ & $37.8$ & $4.39 \times 10^{13}$ & $2.31 \times 10^{16}$ & $2.88 \times 10^{16}$ & $3.13 \times 10^{16}$  \\
B10R10VL & $10^{10}$ & $1.0$ & $\sim 2.00$ & $296$ & $2.16$ & $38.9$ & $4.39 \times 10^{13}$ & $2.27 \times 10^{16}$ & $2.54 \times 10^{16}$ & $2.16 \times 10^{16}$  \\
B11R10M  & $10^{11}$ & $1.0$ & $\sim 0.50$ & \texttt{>300} & $2.18$ & $35.2$ & $4.37 \times 10^{14}$ & $1.91 \times 10^{16}$ & $8.29 \times 10^{15}$ & $7.05 \times 10^{16}$  \\
B11R10L  & $10^{11}$ & $1.0$ & $\sim 1.00$ & $287$ & $2.15$ & $34.9$ & $4.40 \times 10^{14}$ & $2.31 \times 10^{16}$ & $1.28 \times 10^{16}$ & $3.71 \times 10^{16}$  \\
B11R10VL & $10^{11}$ & $1.0$ & $\sim 2.00$ & \texttt{>300} & $2.18$ & $35.2$ & $4.40 \times 10^{14}$ & $2.89 \times 10^{16}$ & $1.61 \times 10^{16}$ & $2.39 \times 10^{16}$ \\
B11.5R10L & $3\times10^{11}$ & $1.0$ & $\sim 1.00$ & \texttt{>300} & $2.18$ & $38.3$ & $1.32 \times 10^{15}$ & $3.15 \times 10^{16}$ & $3.59 \times 10^{16}$ & $1.92 \times 10^{17}$  \\
\enddata
\tablecomments{For VL models, the resolution within the central $30$~km is capped at $\sim 1.00$~km to ensure numerical stability. The explosion time ($t_\mathrm{exp}$) is defined as the postbounce time when the average shock radius reaches $500$~km. The label \texttt{X} denotes models in which the shock remains stalled, while \texttt{>300} indicates the shock has revived but has not reached this threshold at \tpbms{300}.}
\end{deluxetable*}

To investigate the impact of resolution on MRI growth and postbounce dynamics, we also perform simulations with reduced finest resolutions of $\sim 0.50$, $1.00$, and $2.00$~km for models with $\Omega_0 = 1.0$~\rads{} and $B_0 = 10^{10}$ and $10^{11}$~G. In models with a nominal resolution of $\sim 2.00$~km, cells within the central $30$~km are maintained at a higher resolution of $1.00$~km to ensure numerical stability. All simulations are evolved to \tpbms{300}, where $t_\mathrm{pb}$ denotes the time after core bounce.

The wavelength of the fastest-growing MRI mode, $\lambda_\mathrm{FGM} = 2 \pi v_A / \Omega$, is estimated to be $10$--$200$~m at core bounce in our models, where $v_A$ is the Alfv\'{e}n velocity. As a result, the MRI remains formally under-resolved even at our highest resolution. Nevertheless, a resolution of $0.25$~km represents one of the highest spatial resolutions achieved in recent global 3D CCSN simulations.

Table~\ref{table:models} summarizes the key parameters and physical properties of our simulation suite. In the model nomenclature, the values following B and R indicate the initial magnetic field strength ($B_0$) and angular velocity ($\Omega_0$), respectively. The suffix denotes the finest spatial resolution ($\Delta x_\mathrm{min}$) achieved in the PNS and shock region: H ($0.25$~km), M ($0.50$~km), L ($1.00$~km), and VL ($2.00$~km). The fifth column lists the explosion time ($t_\mathrm{exp}$), defined as the postbounce time when the average shock radius exceeds $500$~km. We use the label \texttt{X} to denote models in which the shock remains stalled, and \texttt{>300} for models in which the shock has revived but has not reached this threshold at \tpbms{300}. The sixth and seventh columns provide the PNS mass ($M_\mathrm{pns}$) and spherically averaged radius ($R_\mathrm{pns}$) at \tpbms{300}, where the PNS surface is defined by a density threshold of $10^{11}$~\gcm{}. The eighth and ninth columns list the global maximum magnetic field strength at core bounce ($B_\mathrm{max,bounce}$) and at \tpbms{300} ($B_\mathrm{max,300}$). Finally, the last two columns present the magnetic energy per unit mass within the PNS ($\bar{e}_\mathrm{mag,pns}$) and the gain region ($\bar{e}_\mathrm{mag,gain}$), both evaluated at \tpbms{300}.

\begin{figure*}[ht]
    \centering
    \includegraphics[width=0.98\textwidth]{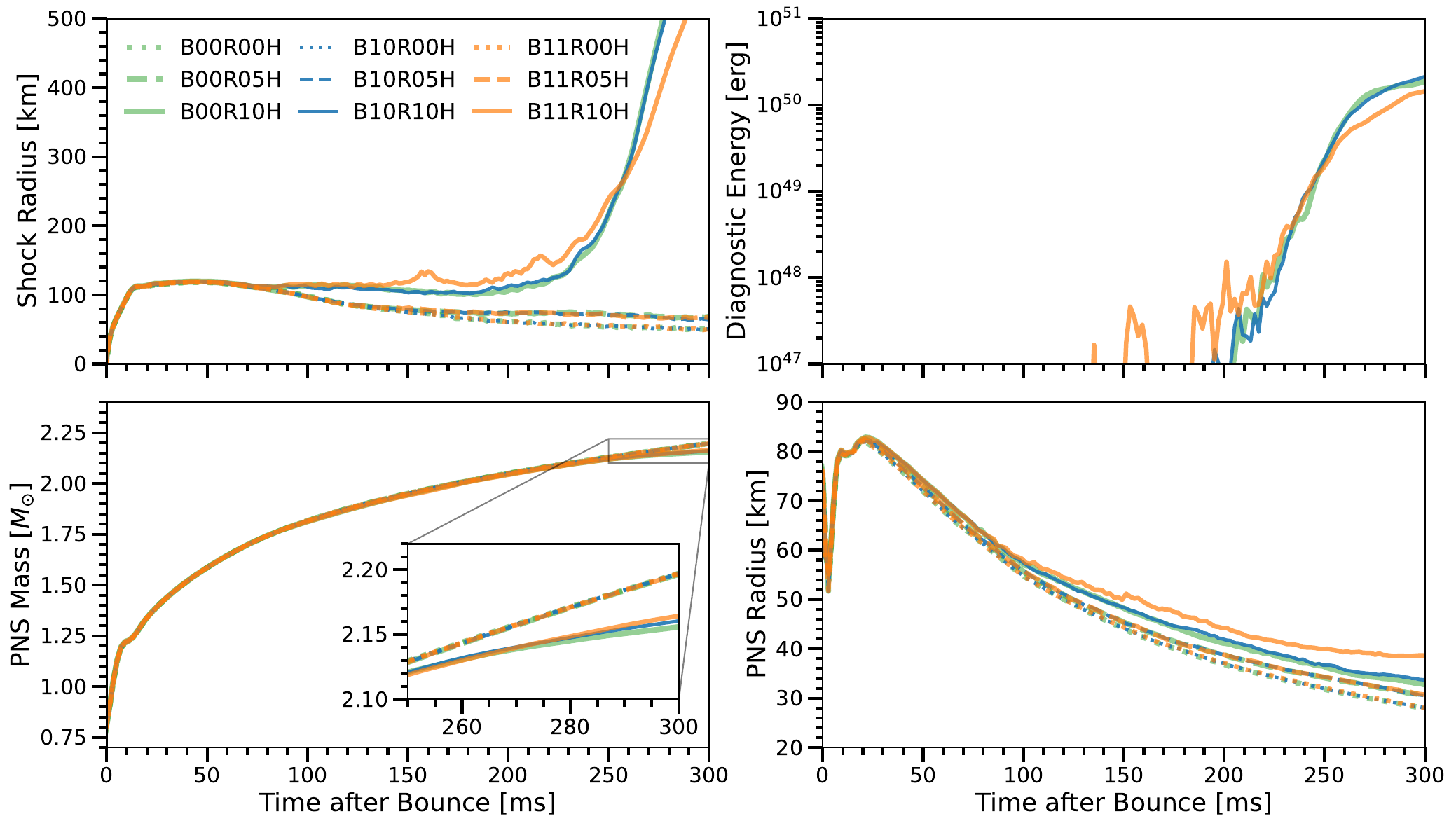}
  \caption{Temporal evolution of average shock radius (upper left), diagnostic explosion energy (upper right), PNS mass (lower left), and PNS radius (lower right) for the highest-resolution models with various initial rotation profiles and magnetic field strengths.}
  \label{fig:dynamic}
\end{figure*}

For the simulations performed in this study, most numerical routines adopt single-precision floating-point arithmetic to improve computational performance on GPUs. However, double-precision floating-point arithmetic is used for numerical operations involving accumulation to maintain numerical accuracy, including the construction of binned profiles for the effective GR potential and neutrino leakage scheme and the computation of GW emissions.
In Appendix \ref{appendix:prec}, we assess the reliability of single-precision floating-point arithmetic by comparing the results of the B11R10M, B11R10L, and B11R10VL models with those obtained using double-precision arithmetic.
The shock radius evolution differs between the two precision levels because of the chaotic nature of the system and its sensitivity to small density perturbations \citep{2018ApJ...854...63O}. Nevertheless, the overall physical evolution, including the PNS properties, energy-related quantities, and GW emissions, and the key conclusions discussed in this work remain in good agreement.

We summarize the computational cost for the B11R10H model, one of the most expensive models in our simulations, for which the total number of cells increases from $\sim6.8 \times 10^{7}$ initially to $\sim1.2 \times 10^{9}$ by the end of the simulation. The GPU-accelerated \textsc{GAMER} code achieves a throughput of $\sim(6-9) \times 10^{7}$ cell updates per second using four 16-core Intel Xeon Gold 6526Y processors and four NVIDIA L40S GPUs, requiring approximately 64 days to reach \tpbms{300}. A profiling analysis shows that the execution time is dominated by the fluid solver, gravity solver, time-step estimation, and the leakage scheme, which account for $48\%$, $18\%$, $12\%$, and $7\%$ of the total time, respectively.
In addition to the profiling, simulation snapshots are stored every $2$~ms, resulting in data volumes that increase from $7.5$~GB at bounce to $90$~GB at the end of the simulation as the shock expands. This cadence is nevertheless insufficient to resolve and visualize the rapidly growing MRI in rotating, magnetized CCSNe. To address this limitation without substantially increasing storage requirements, we employ the \texttt{libyt} interface \citep{2026ApJS..284...30T} to perform in situ extraction of fluid variables in the XY-, XZ-, and YZ-planes every $0.2$~ms via \texttt{yt} for post-processing. The in situ analysis introduces an additional computational overhead of $3$--$5\%$ of the total simulation time.

\section{Dynamics Overview}
\label{sec:dynamics}

\begin{figure*}[ht]
  \centering
  \begin{minipage}{.45\textwidth}
    \centering
    \includegraphics[width=0.99\linewidth]{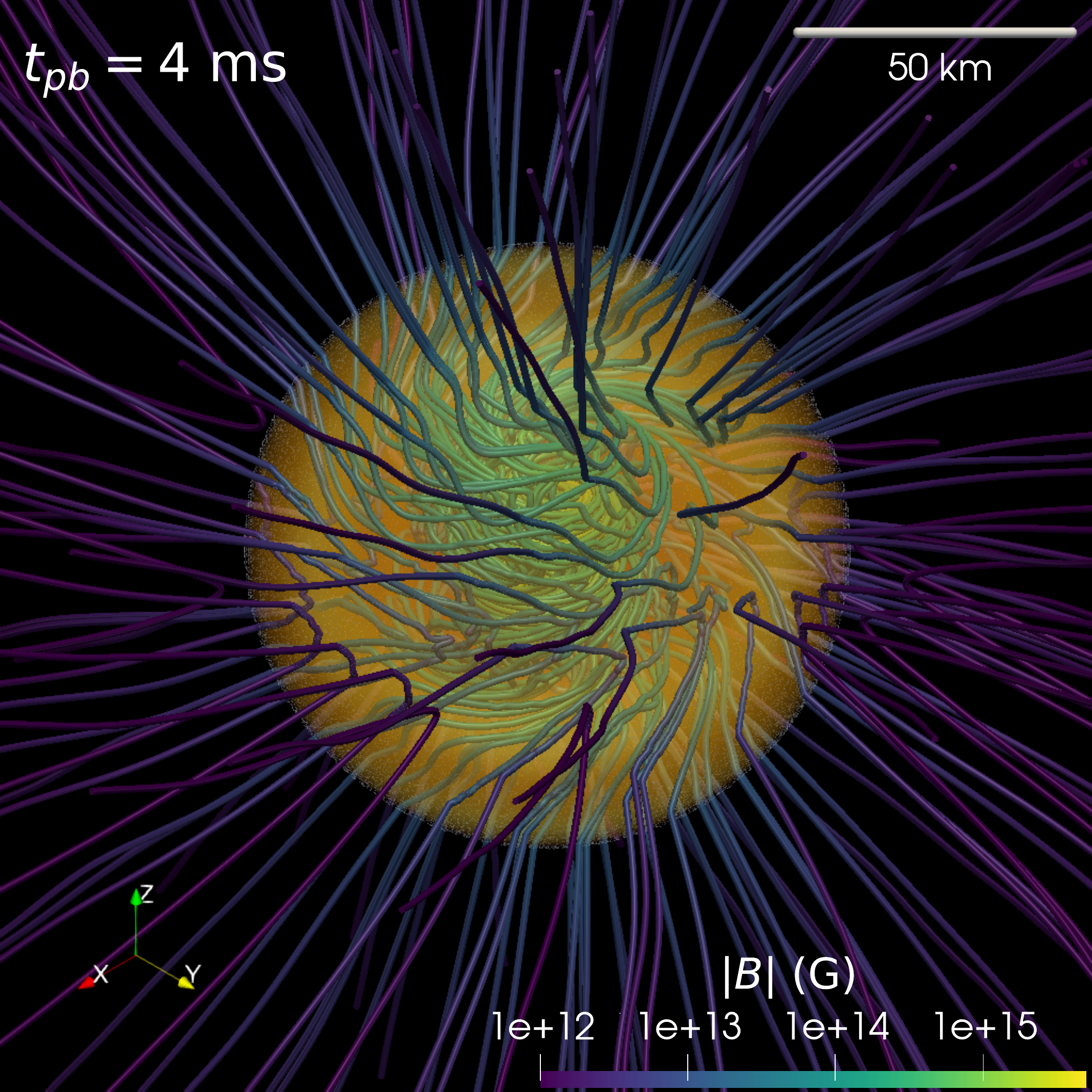}
  \end{minipage}%
  \hspace{0.01\linewidth}
  \begin{minipage}{.45\textwidth}
    \centering
    \includegraphics[width=0.99\linewidth]{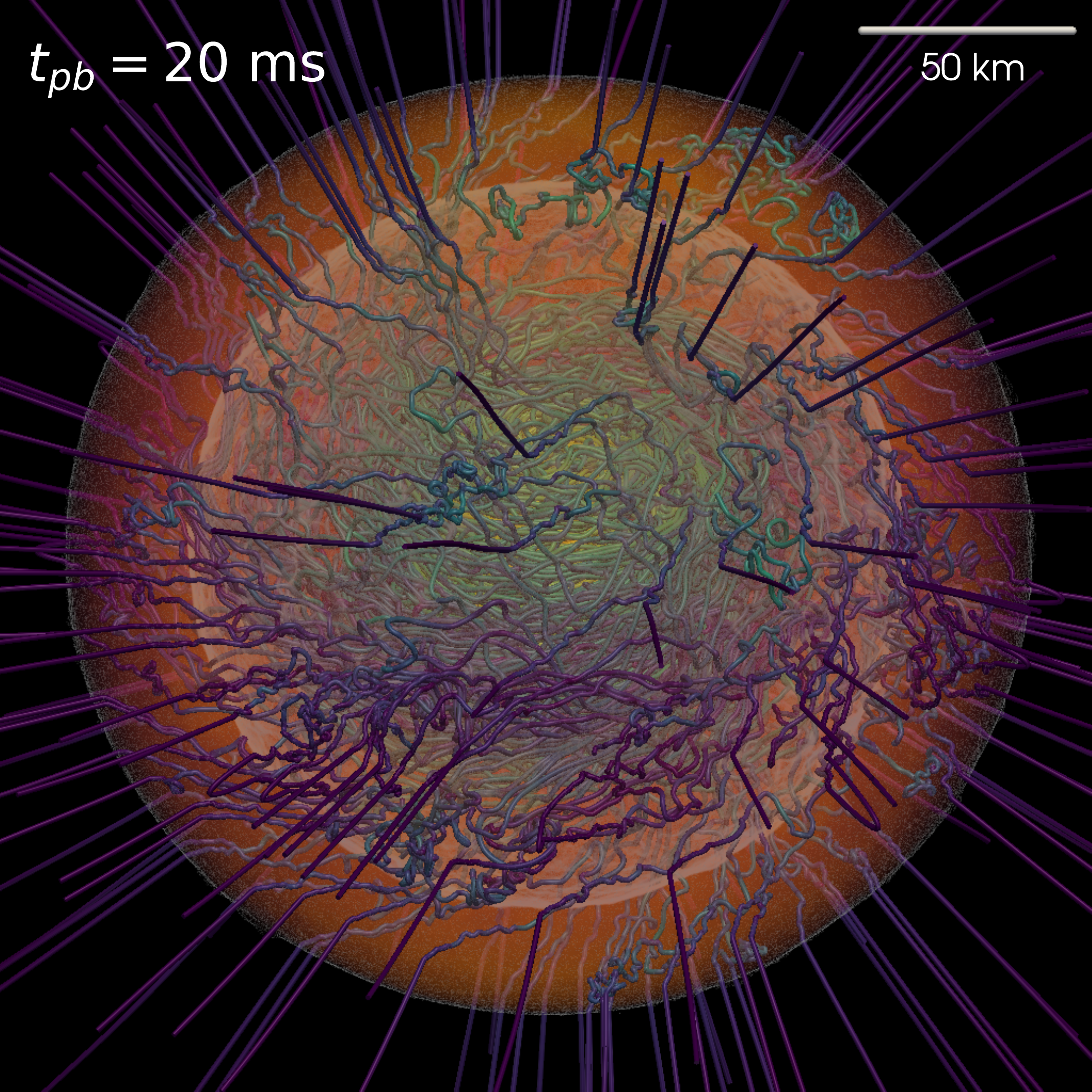}
  \end{minipage}%
  \vspace{0.5em}
  \begin{minipage}{.45\textwidth}
    \centering
    \includegraphics[width=0.99\linewidth]{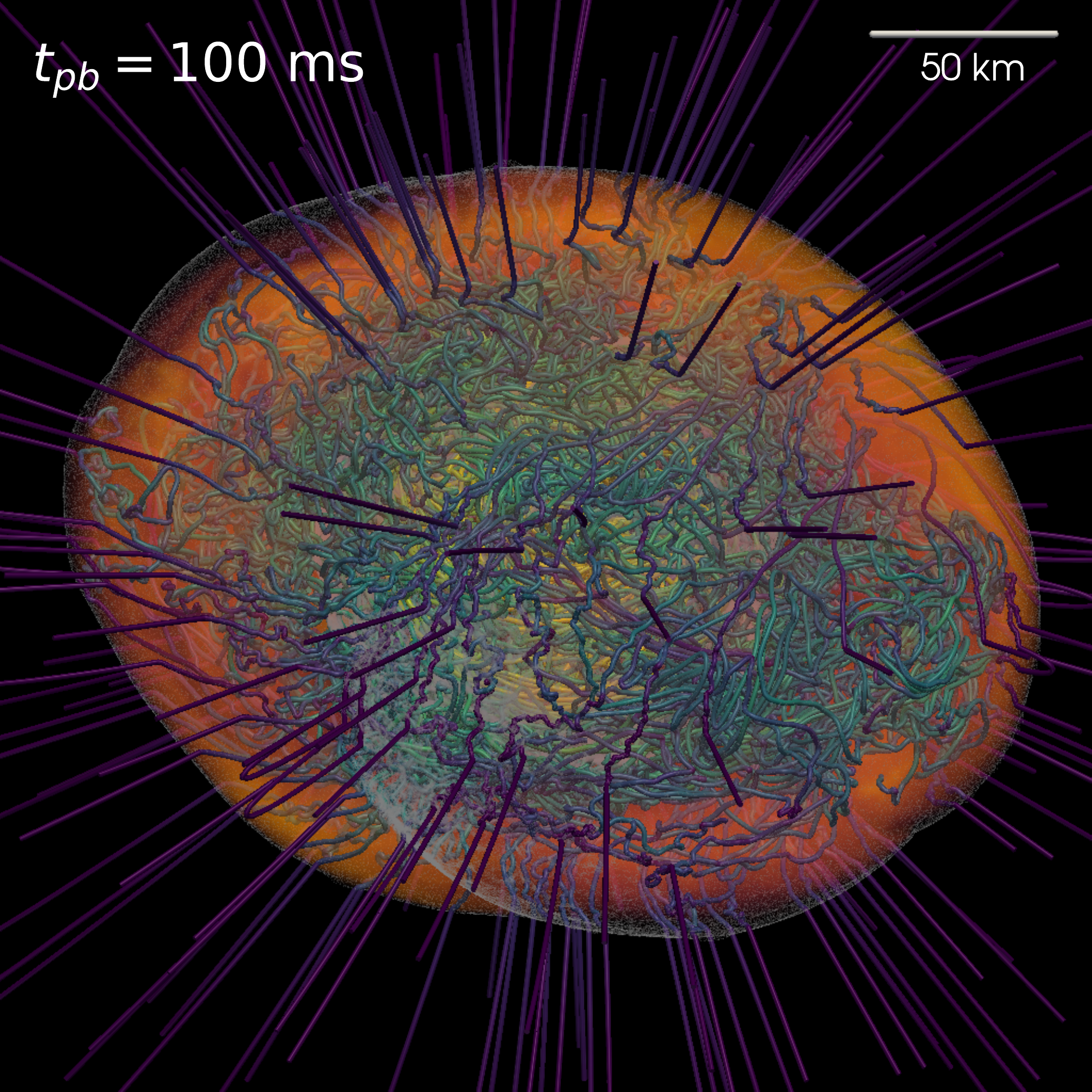}
  \end{minipage}%
  \hspace{0.01\linewidth}
  \begin{minipage}{.45\textwidth}
    \centering
    \includegraphics[width=0.99\linewidth]{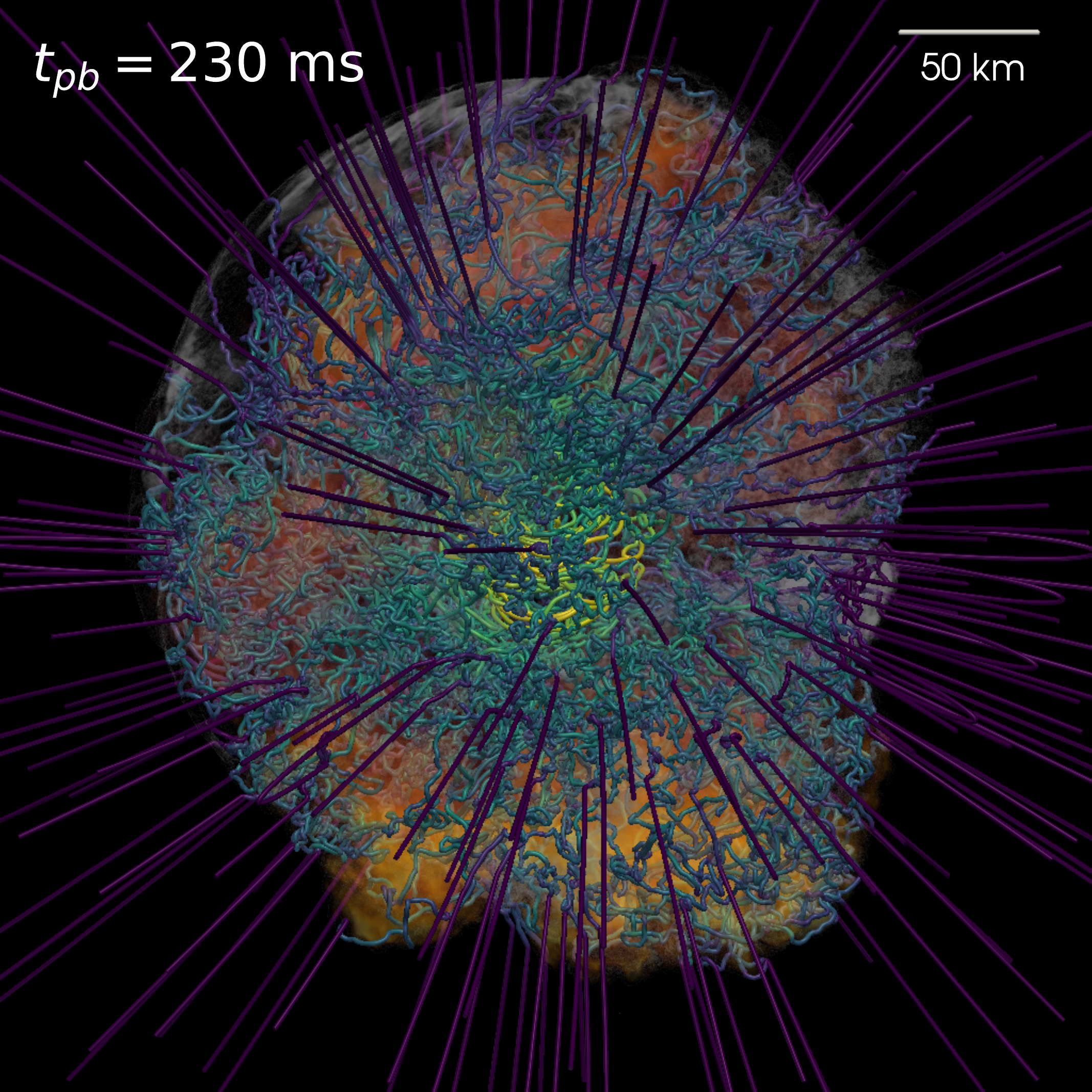}
  \end{minipage}%
  \caption{Three-dimensional volume rendering of the B11R10H model at four representative stages: near core bounce (\tpbms{4}, upper left), during MRI development (\tpbms{20}, upper right), at MRI saturation (\tpbms{100}, lower left), and around shock revival (\tpbms{230}, lower right). The PNS surface and shock front are shown in white transparent shells. Entropy within the shock region is visualized using a perceptually uniform colormap, ranging from low (red) to high (yellow). The entropy color scale is adjusted for each panel to accommodate the evolving range of values. Magnetic field lines are shown as streamlines, with color indicating the field strength according to the legend in the upper-left panel. The viewing angle is fixed across all panels, and the white line in the upper-right of each panel indicates the spatial scale.}
  \label{fig:3d_rendering}
\end{figure*}

\begin{figure}[ht]
    \centering
    \includegraphics[width=1.0\linewidth]{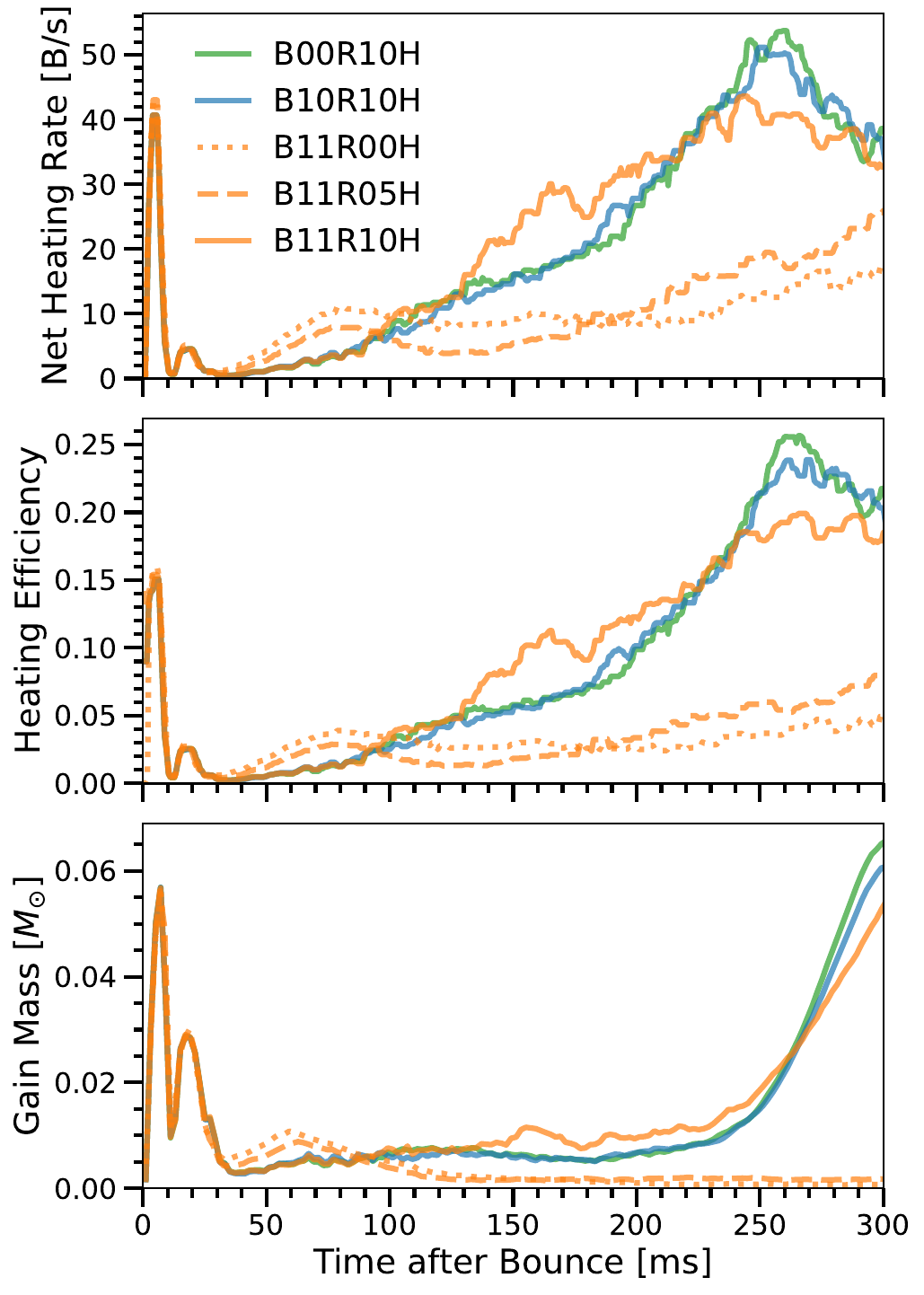}
  \caption{Temporal evolution of net neutrino heating rate (top), heating efficiency (middle), and mass in the gain region (bottom) for the highest-resolution models. Solid lines represent the models that explode: B00R10H (green), B10R10H (blue), and B11R10H (orange). The magnetized non-rotating (B11R00H; dotted orange) and slowly rotating (B11R05H; dashed orange) models are included for comparison.}
  \label{fig:heateff}
\end{figure}

\subsection{Highest-Resolution Models}

We begin by examining the results of our highest-resolution models to establish the impact of initial rotation and magnetic field on the postbounce dynamics. The upper-left panel of Figure \ref{fig:dynamic} shows the temporal evolution of the average shock radius. The shock radius evolution remains consistent among all models for the first $80$~ms and begins to diverge thereafter. In non-rotating and slowly rotating models (R00H and R05H series; $\Omega_0 \le 0.5$~\rads{}), the shock remains stalled within the simulation time. In contrast, rapidly rotating models (R10H series; $\Omega_0 = 1.0$~\rads{}) exhibit shock revival starting around \tpbms{230} and reach explosion by $t_\mathrm{pb} \approx 270$--$280$~ms.

The shock radius evolution of the non-magnetized B00H models is broadly consistent with \citet{2021ApJ...914..140P} for the same $40 M_\odot$ progenitor, in which their 3D models with $\Omega \le 0.5$~\rads{} failed to explode, and the model with $\Omega = 1.0$~\rads{} explodes around \tpbms{270}.

In Figure \ref{fig:3d_rendering}, we present 3D visualizations at four representative postbounce times for B11R10H, including volume renderings of entropy, a derived field constructed from a nonlinear combination of entropy and density to delineate the PNS surface and shock front, and magnetic field streamlines.
This figure provides a qualitative view of the global morphology and flow structure, while the evolution of the magnetic field is discussed in Section \ref{subsec:magfield_hires}.
The explosions in the R10H series are primarily neutrino-driven, as indicated by the absence of collimated magnetorotational jets and the low magnetic-to-turbulent energy ratio in the gain region ($\lesssim 1\%$, Section \ref{subsec:magfield_hires}).

Although the success of the explosion in our simulations is primarily determined by the initial rotation, the magnetic field plays a noticeable role in the postbounce dynamics in the rapidly rotating models. Figure \ref{fig:heateff} illustrates the net neutrino heating rate ($Q_\mathrm{net}$), the heating efficiency ($\eta_\mathrm{heat}$), and the mass of the gain region for the R10H series. The heating efficiency is defined as $\eta_\mathrm{heat} = Q_\mathrm{net} / (L_{\nu_{e},\mathrm{gain}} + L_{\nu_{\bar{e}},\mathrm{gain}})$, where $L_{\nu_{e},\mathrm{gain}}$ and $L_{\nu_{\bar{e}},\mathrm{gain}}$ are the electron-type neutrino luminosities integrated within the gain region. The non-exploding B11R00H and B11R05H models are included for reference, and their non-magnetized and weakly magnetized counterparts exhibit comparable trends. Among the exploding R10H models, B11R10H exhibits a higher net heating rate than B00R10H and B10R10H around \tpbms{150} due to its larger gain mass. However, this enhancement is transient, and its heating rate subsequently grows more slowly and eventually falls below those of B00R10H and B10R10H, leading to a delayed explosion despite a temporarily larger shock radius. This behavior contrasts with the magnetic-assisted explosions reported in non-rotating models by \citet{2020MNRAS.498L.109M} and \citet{2022MNRAS.516.1752M}, suggesting that the influence of magnetic fields on the explosion dynamics may differ when rotation is present.

To estimate the explosion energy of the R10H series, we evaluate the diagnostic explosion energy, defined as the total energy of unbound, exploding material:
\begin{equation}
E_\mathrm{diag} = \int \left[ \rho \left( \frac{1}{2} v^2 + e_\mathrm{int} + \Phi \right) + e_\mathrm{mag} \right] dV,
\end{equation}
where $\rho$ is the mass density, $v$ is the velocity, $e_\mathrm{int}$ is the specific internal energy, $\Phi$ is the gravitational potential, and $e_\mathrm{mag} = |{\bf{B}}|^2 / (8 \pi)$ is the magnetic energy density. The integration is performed over the volume where the material has positive energy and outward radial velocity. As shown in the upper-right panel of Figure \ref{fig:dynamic}, the diagnostic energies for the R10H series reach between $1.5$--$2.0 \times 10^{50}$~erg at \tpbms{300}. Despite the different explosion times, these values are comparable. The slightly lower diagnostic energy in B11R10H is likely a consequence of its delayed explosion and a shorter duration for energy growth.

\begin{figure*}[ht]
    \centering
    \includegraphics[width=0.99\textwidth]{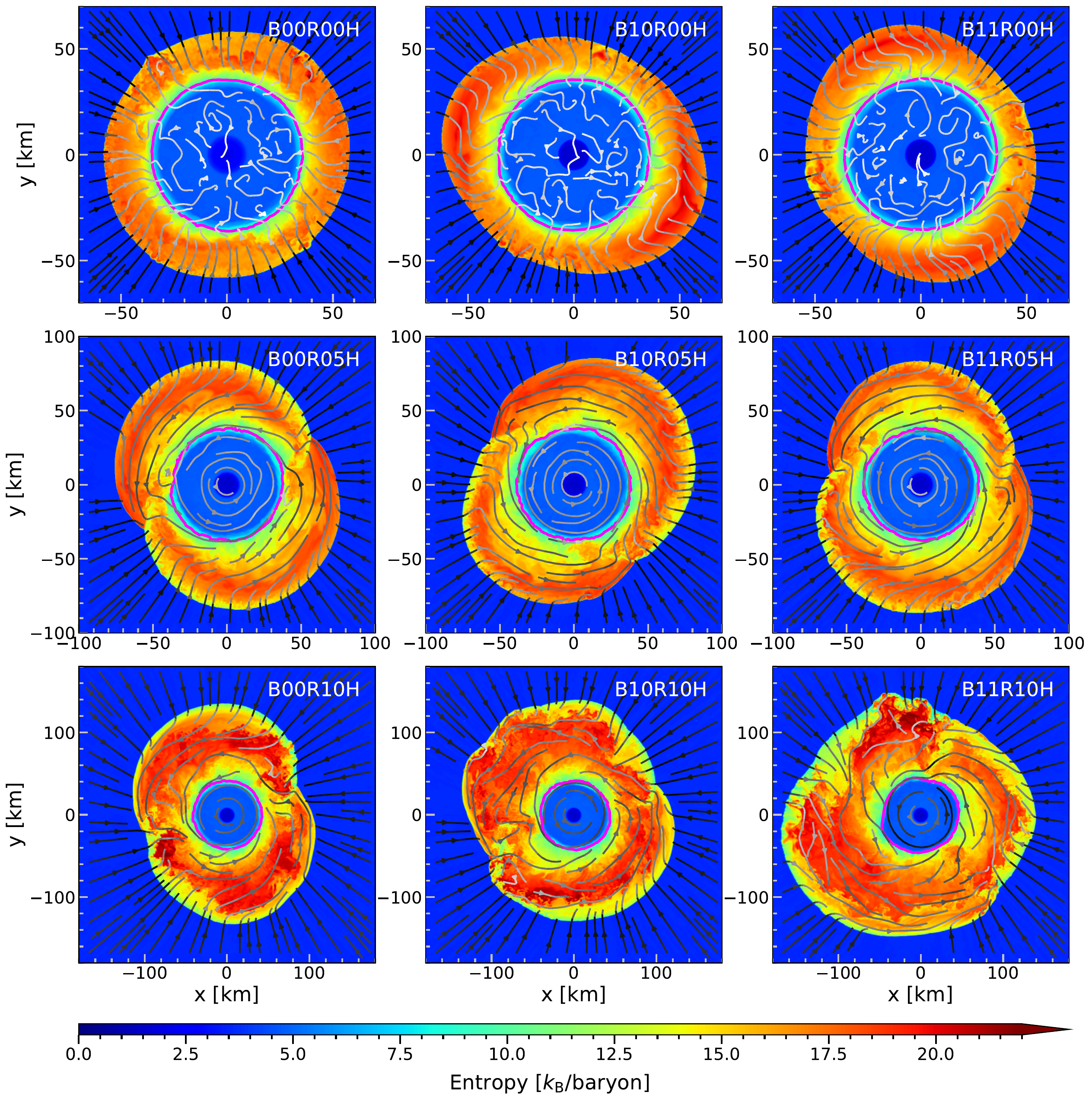}
  \caption{Entropy distributions in the XY-plane at $210$~ms postbounce for the highest-resolution models with various initial rotation profiles and magnetic field strengths. The magenta line indicates the isodensity contour at $10^{11}$~\gcm{}. The velocity streamlines are colored by speed, with white and black representing low and high speeds, respectively.}
  \label{fig:sliceplot_entropy}
\end{figure*}

The influence of rotation and magnetic field on the fluid dynamics is clearly visible in the morphology of the gain region. Figure \ref{fig:sliceplot_entropy} illustrates the entropy distribution in the XY-plane at \tpbms{210} for the highest-resolution models, with streamlines representing the velocity field. In the non-rotating models (top row), the shock region exhibits a large-scale dipolar entropy asymmetry, indicative of the sloshing mode of the SASI. In contrast, the rotating models (middle and bottom rows) develop pronounced non-axisymmetric entropy structures, consistent with the emergence of spiral SASI modes. This morphological asymmetry becomes more prominent with higher initial rotation and magnetic fields.

In addition to the large-scale deformation, small-scale high-entropy plumes associated with neutrino-driven convection are visible in all models, contributing to the turbulent dynamics in the gain region. These vigorous post-shock motions also disturb the PNS. While the PNS surface (magenta line) in the R00H series remains nearly spherical, non-axisymmetric distortions appear more pronounced in the rotating models, especially those with higher initial magnetic fields (e.g., model B11R10H). Such PNS deformation may modulate PNS oscillations, potentially leaving imprints on the GW features (see Section \ref{sec:gw}).

\begin{figure*}[ht]
    \centering
    \includegraphics[width=0.95\textwidth]{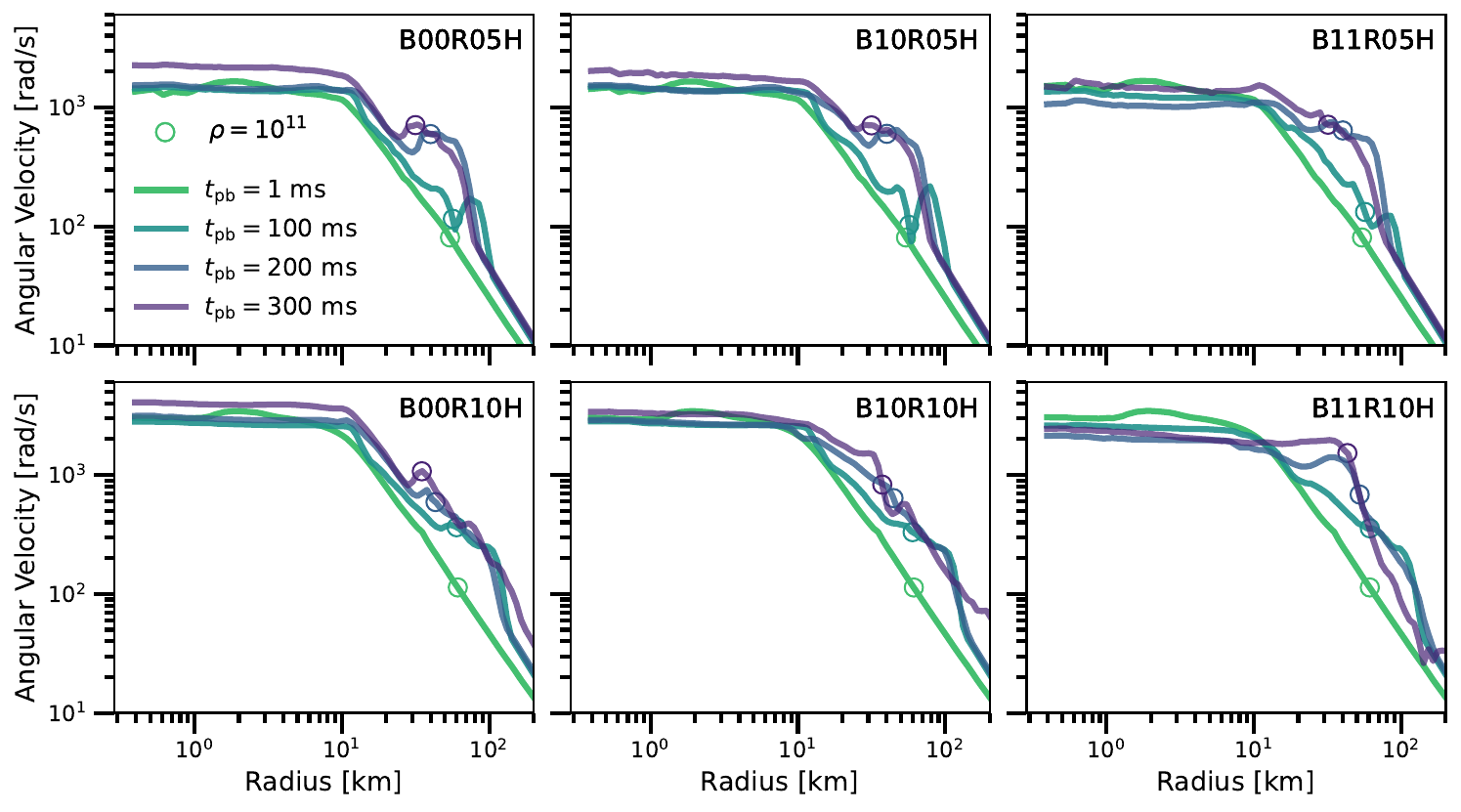}
  \caption{Azimuthally averaged profiles of angular velocity in the equatorial plane for the highest-resolution models at selected times. The top and bottom panels show the slowly and rapidly rotating models, respectively, with different initial magnetic field strengths. Circle markers denote the radii where the density is $10^{11}$~\gcm{}.}
  \label{fig:prof_omg}
\end{figure*}

Although the PNS surface is distorted in the rotating and magnetized models, the PNS mass remains comparable across the suite, as shown in the lower-left panel of Figure \ref{fig:dynamic}. The slightly lower PNS mass in the R10H series reflects the reduced accretion rate following shock revival. In contrast, the PNS radius is larger in the rotating models due to centrifugal support, which leads to an oblate structure (lower-right panel of Figure \ref{fig:dynamic}). This increase is not merely a consequence of spherical averaging, as the total PNS volume is also larger in these cases.

The degree of inflation is particularly sensitive to the initial magnetic field strength in the rapidly rotating models. Figure \ref{fig:prof_omg} shows the azimuthally averaged profile of angular velocity in the equatorial plane for the R05H and R10H series at various postbounce times. Models with stronger initial magnetic fields develop lower and flatter angular velocity profiles within the PNS at late times. This behavior is most pronounced in B11R10H, where the rotation profile becomes nearly uniform over the $10$--$40$~km range. This flattening indicates efficient outward transport of angular momentum mediated by magnetic stresses, which enhances centrifugal support in the outer PNS layers and thereby increases the PNS radius. Consequently, the evolved PNS radius in B11R10H exceeds those in B00R10H and B10R10H.

\subsection{Dependence on Resolution}

\begin{figure*}[ht!]
    \centering
    \includegraphics[width=1.0\linewidth]{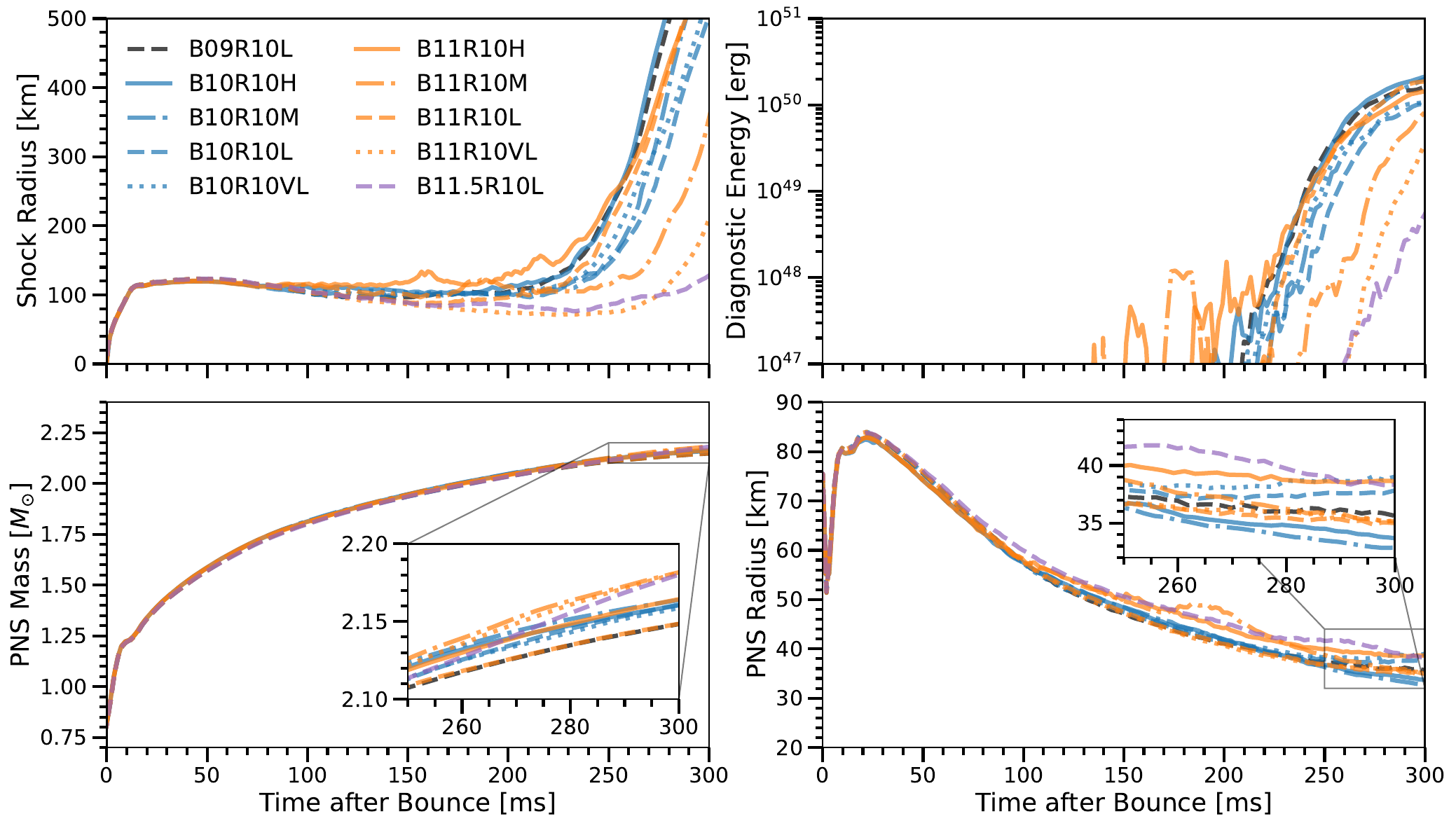}
  \caption{Same as Figure \ref{fig:dynamic}, but for the B10R10 and B11R10 series across various resolutions. The B09R10L and B11.5R10L models are also included to illustrate the dependence on the initial magnetic field strength.}
  \label{fig:dynamic_res}
\end{figure*}

To investigate the impact of spatial resolution, we compare the evolution of key observables for the B10R10H and B11R10H models with a series of lower-resolution counterparts in Figure \ref{fig:dynamic_res}. Although the PNS mass and radius remain comparable across models, the postbounce dynamics exhibit a clear dependence on spatial resolution. Generally, models with higher resolution lead to an earlier shock revival and yield a more energetic explosion, a trend consistent with \citet{2026MNRAS.548ag626V}. However, we note that the trend in explosion time does not show a monotonic dependence on resolution or floating-point precision (see Appendix \ref{appendix:prec}); for example, B11R10L exhibits an earlier shock revival than B11R10M, despite its lower resolution. This suggests that while the resolution affects the turbulent dynamics in the gain region, its quantitative impact on shock revival and explosion time remains stochastic. In particular, in the B11R10 series, we find that the spiral SASI activity is suppressed in the lowest-resolution model B11R10VL. This indicates that a certain minimum resolution is required to capture the essential multidimensional instabilities in the gain region, in agreement with the resolution dependence of SASI oscillations found in \citet{2015ApJ...808...70A}.

\subsection{Dependence on Initial Field Strengths}

In addition to the resolution study, Figure \ref{fig:dynamic_res} includes the B09R10L and B11.5R10L models to examine the dependence on the initial magnetic field strength, albeit at a lower resolution of $\sim 1$~km.
Comparing the R10L series (dashed lines), we find that a stronger initial magnetic field generally tends to delay shock revival and explosion. However, the shock radius evolution and explosion time are sensitive to small density perturbations because of the chaotic nature of the hydrodynamic instabilities behind the shock \citep{2018ApJ...854...63O}. Thus, the robustness of this trend requires further investigation.

\section{Magnetic Field Evolution}
\label{sec:magfield}

In the following, we analyze the evolution of the magnetic fields in our models, which are shaped by MRI in rotating models and SSD in both non-rotating and rotating cases.

\subsection{Highest-Resolution Models}
\label{subsec:magfield_hires}

We first describe the magnetic-field morphology illustrated by the 3D rendering in Figure \ref{fig:3d_rendering}.
At \tpbms{4} (upper left), around core bounce, the field configuration remains relatively laminar, largely reflecting compression and rotational winding during collapse. Subsequently, strong differential rotation in the PNS and gain region triggers the linear growth phase of the MRI. By \tpbms{20} (upper right), during the active growth phase, small-scale distortions and non-axisymmetric perturbations become apparent.
These features are consistent with continued magnetic field amplification.
The MRI-driven amplification is eventually terminated by parasitic instabilities, which destroy coherent channel modes and drive the system into a turbulent state \citep{2009A&A...498..241O, 2016MNRAS.456.3782R}.

At \tpbms{100} (lower left), corresponding to the saturation stage, the magnetic field becomes stochastic and tangled in both the PNS and the gain region. Following this saturation phase and before shock revival, the development of SASI enhances turbulent motions, thereby sustaining SSD amplification and leading to continued field growth. Finally, at \tpbms{230} (lower right), near the onset of shock revival, the gain region is spatially extended and dominated by small-scale turbulent magnetic fields, contributing additional pressure support that could be beneficial to the neutrino-driven explosion.

\begin{figure*}[ht!]
    \centering
    \includegraphics[width=1.0\textwidth]{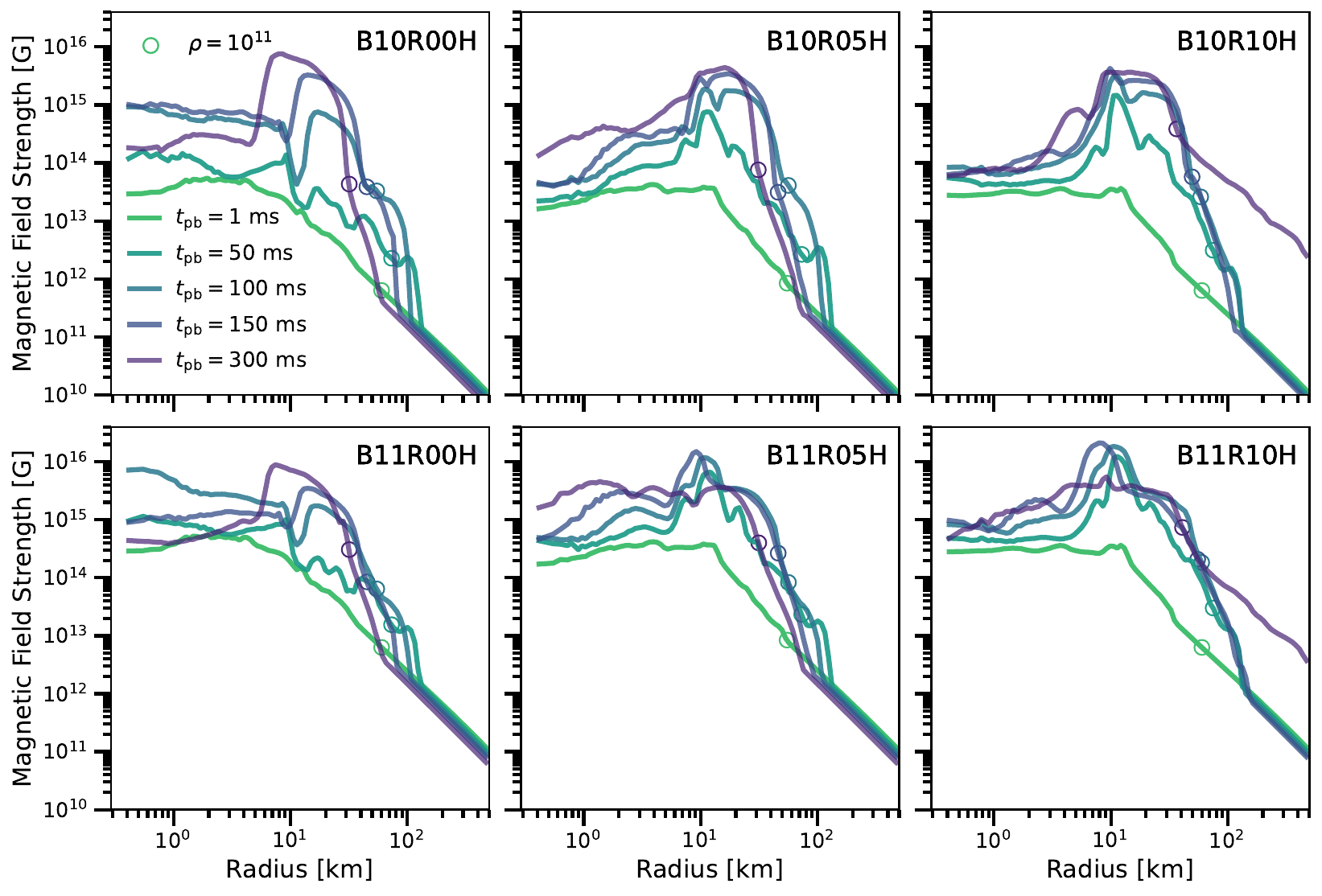}
  \caption{Spherically averaged profiles of magnetic field strength at selected times for the highest-resolution, magnetized models. The circle markers indicate the radii corresponding to a density of $10^{11}$~\gcm{}.}
  \label{fig:prof_mag}
\end{figure*}

To quantify the magnetic field evolution observed in the 3D renderings, Figure \ref{fig:prof_mag} presents the radial profiles of the spherically averaged magnetic field strength for the B10H and B11H series at several selected postbounce times. Across all models, the initially weak magnetic field undergoes substantial amplification, reaching $\sim 10^{15}-10^{16}$~G near the PNS surface, even in the non-rotating models.
During the postbounce phase, the magnetic field in both the PNS and the gain region increases by a factor of $\sim10$--$100$ relative to its value around bounce, with the strongest amplification occurring around $10$~km.
This level of amplification is comparable to the MRI-driven values reported by \citet{2016MNRAS.460.3316R}, although our models include contributions from both MRI and SSD.

A common feature that emerges in all models is a pronounced hump in the magnetic field strength near the PNS surface at radii of $\sim10$--$40$~km. Similar features have been reported in non-rotating models by \citet{2022MNRAS.516.1752M} and \citet{2025MNRAS.536..280N}. The hump resides in the convectively stable region of the PNS and is attributed to the accumulation of magnetic fields transported by accreting material from the gain region, as well as turbulent magnetic diffusion within the PNS \citep{2022MNRAS.516.1752M}. In our models, the hump becomes increasingly prominent over time, indicating sustained amplification and accumulation of magnetic energy in this region. The location of the hump gradually shifts inward as the PNS contracts.

Despite this shared feature, the temporal evolution differs between models. In the non-rotating models, the magnetic field grows gradually over time, with the hump broadening and increasing in strength. In contrast, the rotating models exhibit more rapid early-time amplification in the PNS surface, reaching higher field strengths by $t_\mathrm{pb} \approx 50$--$100$~ms. Additionally, in the exploding models B10R10H and B11R10H, the magnetic field in the gain region undergoes secondary amplification prior to shock revival, as indicated by the intensified field at \tpbms{300}.

\begin{figure*}[ht!]
    \centering
    \includegraphics[width=0.99\textwidth]{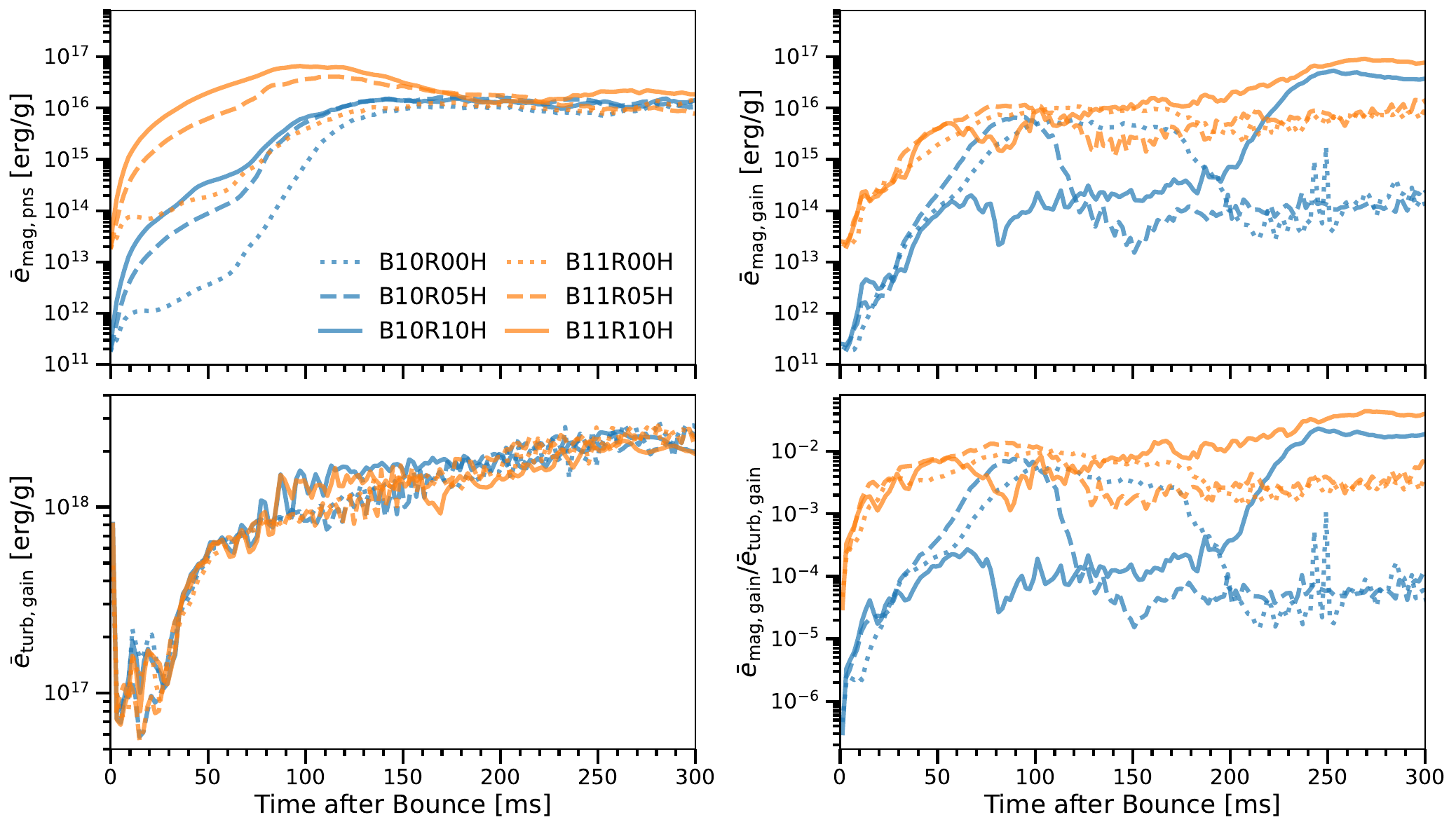}
  \caption{Temporal evolution of the magnetic and turbulent energies per unit mass and their ratios for the highest-resolution magnetized models. The upper panels show the mean magnetic energy within the PNS (left) and the gain region (right). The lower panels present the mean turbulent energy (left) and the magnetic-to-turbulent energy ratio (right), both calculated within the gain region.}
  \label{fig:emag}
\end{figure*}

Notably, in the B11R05H and B11R10H models, the hump becomes less pronounced toward the end of the simulation.
This behavior is associated with the progressive flattening of the rotation profile shown in Figure~\ref{fig:prof_omg}, consistent with MRI-driven angular momentum transport.
As the velocity shear weakens, the efficiency of shear-driven amplification is reduced, making it more difficult to counteract turbulent diffusion. Consequently, the magnetic field becomes more smoothly distributed within the PNS.

To further quantify the magnetic field evolution, we compute the magnetic energy per unit mass, defined as
\begin{equation}
\bar{e}_\mathrm{mag} = \frac{\int e_\mathrm{mag} dV}{\int \rho dV},
\end{equation}
which reduces the influence of mass accretion. The upper panels of Figure \ref{fig:emag} show the temporal evolution of this quantity in the PNS and gain region. In the PNS (upper left), the mean magnetic energy exhibits a two-stage amplification during the early postbounce evolution. In the first $70$~ms, rotating models show significantly faster growth than non-rotating counterparts, consistent with efficient MRI-driven amplification in regions of strong differential rotation. At later times ($t_\mathrm{pb} \approx 70$--$120$~ms), all models enter a second phase of more rapid amplification. Interestingly, the growth rate in this phase is higher in the non-rotating and slowly rotating models than in the rapidly rotating models, suggesting that MRI is no longer the dominant mechanism. Instead, this phase is more naturally explained by the inward advection of magnetic fields amplified in the gain region. After $t_\mathrm{pb} \sim 120$~ms, the mean magnetic energy in the PNS saturates at a similar level of $\sim 10^{16}$~\ergg{} across all models, largely independent of the initial rotation or magnetic field strength. In the B11R05H and B11R10H models, the mean magnetic energy temporarily exceeds this level before relaxing, likely reflecting a transient overshoot prior to settling into a quasi-steady state.

In the gain region (upper right), magnetic amplification is already efficient at early postbounce times in all models. The growth rate is comparable among models with the same initial magnetic field strength and shows little dependence on the initial rotation, indicating that SSD-driven amplification dominates in this region. Notably, within the B10H series, the mean magnetic energy becomes significantly higher in the non-rotating and slowly rotating models than in the rapidly rotating case after $t_\mathrm{pb} \sim 60$~ms. This behavior coincides with the onset of the second amplification phase in the PNS. The enhancement gradually diminishes around $t_\mathrm{pb} \approx 120$--$200$~ms in B10R00H and B10R05H, respectively, consistent with the enhanced magnetic field strength outside the PNS over the same interval, as shown in Figure \ref{fig:prof_mag}. A similar trend is present in the B11H series, although it is less pronounced due to the higher initial magnetic energy.

In the exploding models B10R10H and B11R10H, the mean magnetic energy in the gain region exhibits a secondary amplification phase prior to shock revival at $t_\mathrm{pb} \approx 210$--$220$~ms. This behavior is consistent with enhanced SSD activity induced by neutrino-driven convection and SASI. As the shock expands, the increased dwell time of accreted matter in the gain region allows turbulent eddies to complete more turnover cycles, thereby enhancing magnetic amplification \citep{2012ApJ...751...26E}. Consequently, the attained magnetic energy in the exploding models is higher than in the non-exploding models.

Across all models, the asymptotic magnetic energy in the gain region increases with the initial magnetic field strength. In addition, a clear dependence on rotation is observed: the non-exploding models (R00H and R05H) attain comparable asymptotic magnetic energies, whereas the rapidly rotating, exploding models (R10H) reach values that are one to two orders of magnitude higher.

To evaluate the influence of magnetic field amplification on the explosion dynamics, we compute the turbulent energy per unit mass and the magnetic-to-turbulent energy ratio in the gain region. Following \citet{2015ApJ...799....5C}, we define the turbulent energy per unit mass as
\begin{equation}
\bar{e}_\mathrm{turb} = \frac{\int \frac{1}{2} \rho [(v_r - \langle v_r \rangle)^2 + (v_\phi - \langle v_\phi \rangle)^2 + v_\theta^2] dV}{\int \rho dV},
\end{equation}
where $\langle v_r \rangle$ and $\langle v_\phi \rangle$ are the spherically averaged radial and azimuthal velocities, respectively.
The subtraction of $\langle v_\phi \rangle$ isolates the turbulent fluctuations from the coherent rotation imposed by the initial conditions. Additionally, we assume the mean polar velocity vanishes due to the symmetry of the initial conditions, i.e., $\langle v_\theta \rangle = 0$.

The lower panels of Figure \ref{fig:emag} show the mean turbulent energy and the magnetic-to-turbulent energy ratio in the gain region. The turbulent energy exhibits comparable magnitudes and temporal evolution across all models. Consequently, the magnetic-to-turbulent energy ratio is primarily controlled by the magnetic amplification efficiency in the gain region. Across all models, this ratio reaches $\sim 1\%$ only in the exploding models. In particular, the ratio in B11R10H exceeds this level around \tpbms{150}. This timing coincides with the distinct evolution of the shock radius shown in Figure \ref{fig:dynamic}, suggesting that magnetic feedback may become dynamically relevant and act as a secondary modifier of the explosion dynamics once this level is reached.

\begin{figure}[ht]
    \centering
    \includegraphics[width=1.0\linewidth]{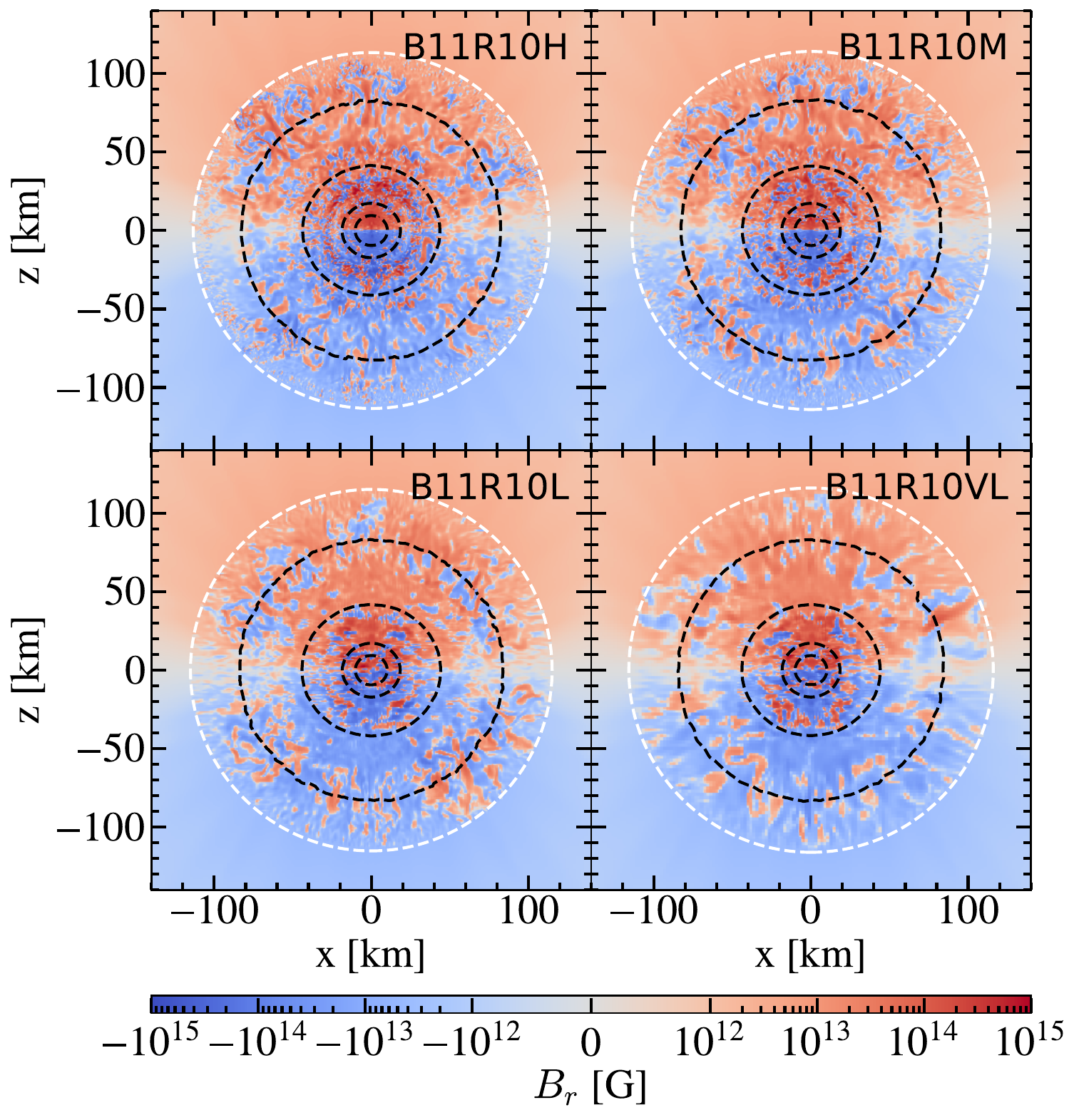}
  \caption{Distribution of the radial component of the magnetic field in the XZ-plane at \tpbms{20} for the B11R10 models with different resolutions. The black dashed lines denote the isodensity contour at $10^{11}$, $10^{12}$, $10^{13}$, and $10^{14}$~\gcm{}, respectively. The white dashed circle represents the average shock radius.}
  \label{fig:sliceplot_mag_B11R10_20ms}
\end{figure}

\begin{figure}[ht]
    \centering
    \includegraphics[width=0.99\linewidth]{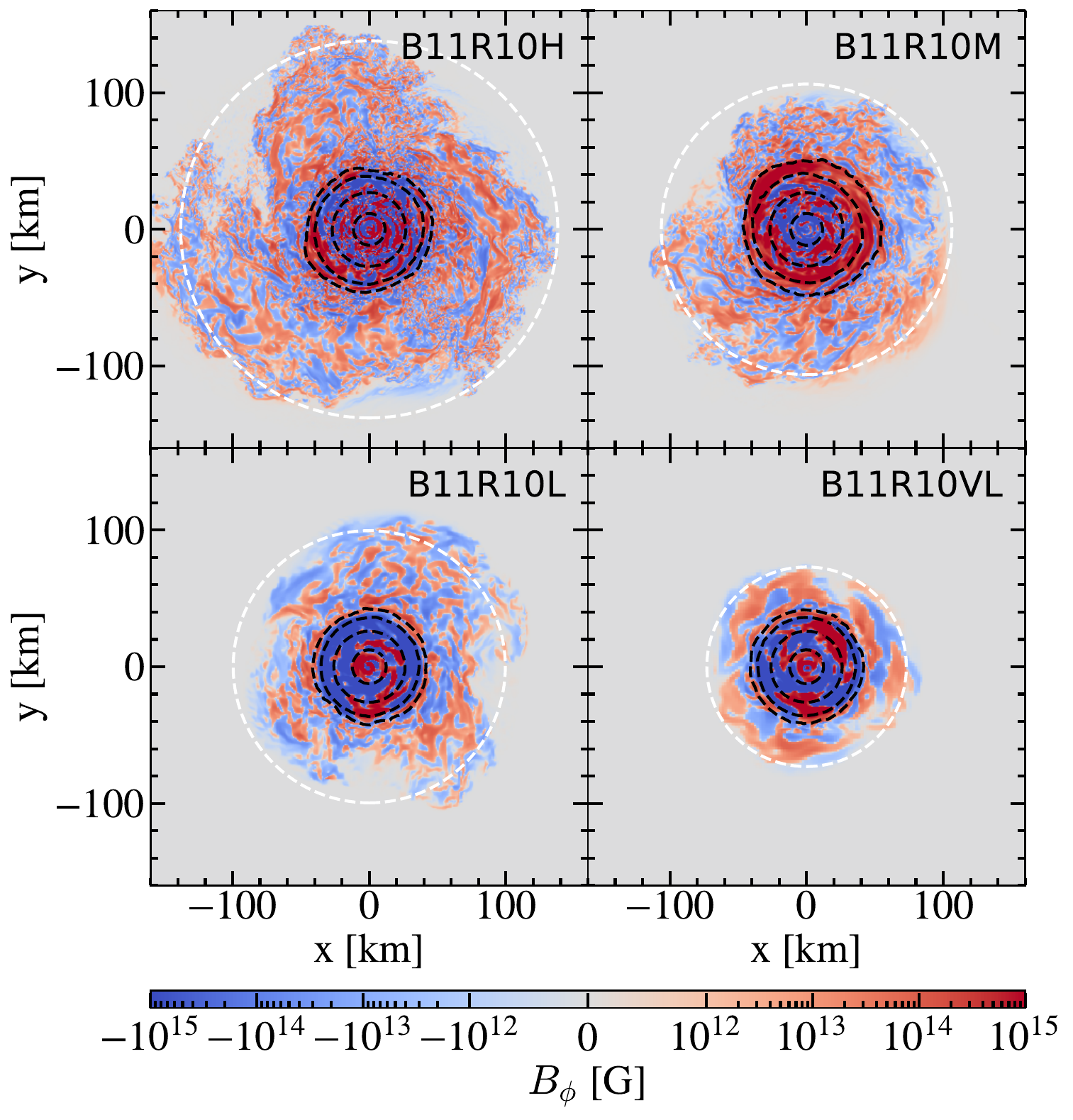}
  \caption{Same as Figure \ref{fig:sliceplot_mag_B11R10_20ms}, but displaying the azimuthal component of the magnetic field in the XY-plane at \tpbms{210}, prior to shock revival.}
  \label{fig:sliceplot_mag_B11R10_210ms}
\end{figure}

\begin{figure*}[ht!]
    \centering
    \includegraphics[width=1.0\textwidth]{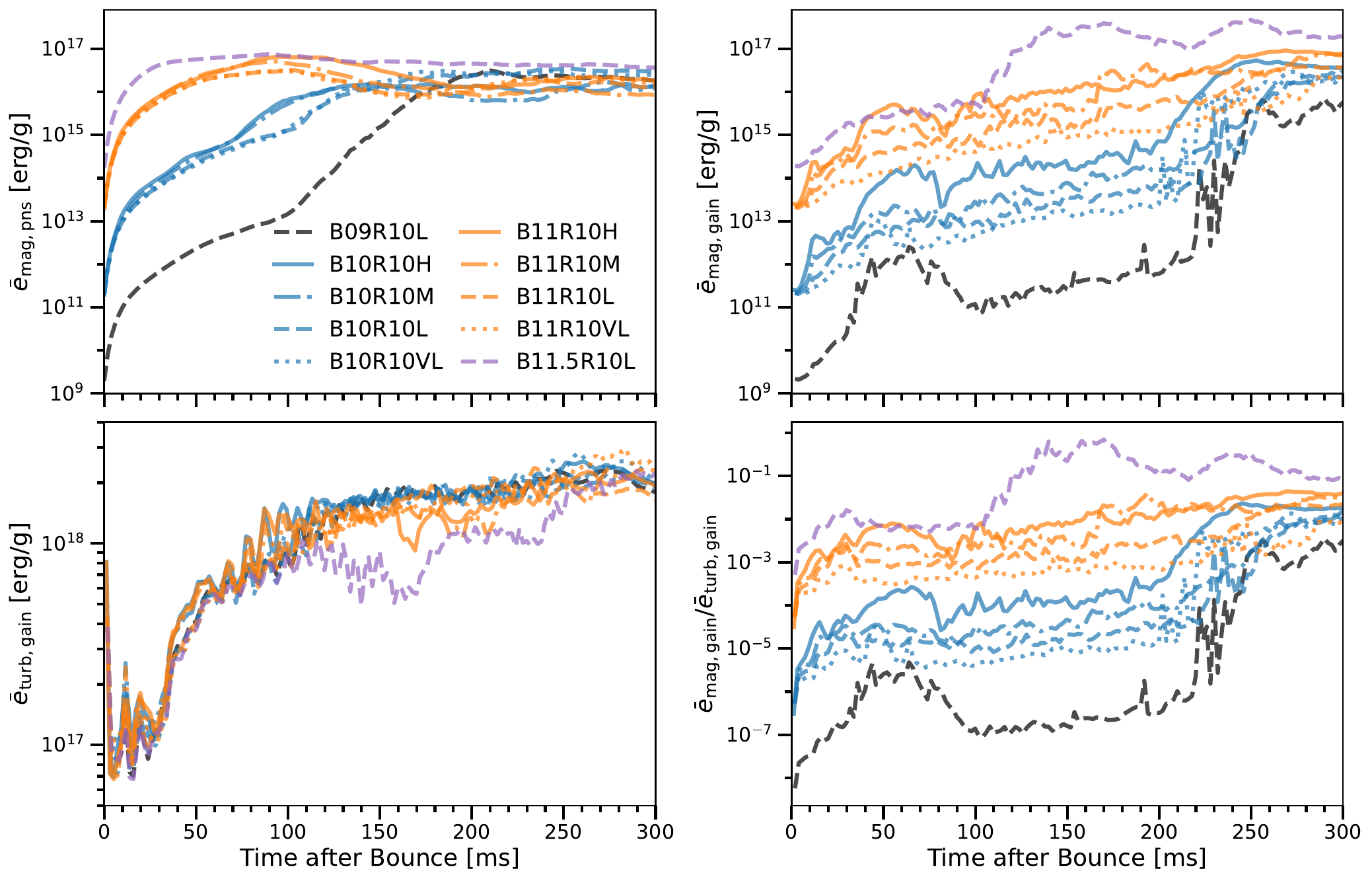}
  \caption{Same as Figure \ref{fig:emag}, but for the B10R10 and B11R10 series at different resolutions. The B09R10L and B11.5R10L models are included for comparison.}
  \label{fig:emag_res}
\end{figure*}

\subsection{Dependence on Resolution}

We begin the resolution study by examining the spatial structure of the magnetic field in the B11R10 series. Figure \ref{fig:sliceplot_mag_B11R10_20ms} shows the radial component of the magnetic field in the XZ-plane at the early postbounce stage of \tpbms{20}, while Figure \ref{fig:sliceplot_mag_B11R10_210ms} presents the azimuthal component in the XY-plane prior to shock revival at \tpbms{210}. At \tpbms{20}, the highest-resolution model B11R10H captures numerous thin and radially extended filamentary structures near the PNS surface and in the gain region, characteristic of MRI channel flows. These features become increasingly broadened and suppressed in lower-resolution models, reflecting the limited ability to capture high-wavenumber channel modes. By \tpbms{210}, the magnetic morphology in the gain region is dominated by turbulent structures. The B11R10H model exhibits smaller-scale fluctuations than its lower-resolution counterparts. In addition, the PNS surface appears to be more perturbed in higher-resolution models, indicative of more developed and better-resolved turbulence.

These morphological differences are reflected in the temporal evolution of the mean magnetic energy shown in the upper panels of Figure \ref{fig:emag_res}. Focusing on the B10R10 and B11R10 series at different resolutions (blue and orange lines), the mean magnetic energy in the PNS follows a similar overall evolution across models. Higher-resolution models exhibit faster growth during the first amplification phase, and the transition between the two amplification phases occurs earlier, particularly in the B10R10 series. After the two-stage amplification, the magnetic energy approaches a similar level in all models, with no strictly monotonic dependence on resolution.

In contrast, the magnetic energy in the gain region exhibits a stronger resolution dependence. Higher-resolution models show more rapid amplification and reach higher levels at $t_\mathrm{pb} \approx 40$--$80$~ms, reflecting their earlier transition to the second amplification phase in the PNS. This difference persists, as the magnetic energy in higher-resolution models remains systematically higher than in lower-resolution counterparts prior to shock revival. Despite these differences, the magnetic energy converges to a comparable level of $\sim 10^{16}$~\ergg{} after the pre-explosion amplification.

The lower-left panel of Figure \ref{fig:emag_res} shows the mean turbulent energy in the gain region, which exhibits weak resolution dependence in both series. In the B11R10 series, the two highest-resolution models (B11R10H and B11R10M) show a transient drop in turbulent energy at $t_\mathrm{pb} \approx 150$--$210$~ms. This decrease is one to two orders of magnitude larger than the corresponding change in the magnetic energy, indicating that it is not associated with energy transfer to the magnetic energy reservoir. We find that the total kinetic energy in the gain region remains comparable among the B11R10 series during this interval, further suggesting that the reduction in turbulent energy reflects a temporary reorganization into larger-scale motions.

The lower-right panel of Figure \ref{fig:emag_res} shows the magnetic-to-turbulent energy ratio in the gain region. Prior to shock revival, the ratio is systematically lower in the B10R10 series than in the B11R10 series and tends to increase with resolution. The final ratio reaches $\sim 1\%$ in both series, with no clear resolution dependence.

\subsection{Dependence on Initial Field Strengths}

We now turn to the dependence on the initial magnetic field strength using the R10L models, shown by dashed lines in Figure \ref{fig:emag_res}. In the PNS (upper left), the evolution of the mean magnetic energy in the early postbounce phase varies significantly with the initial field strength. The two-stage amplification remains visible in weaker-field models (B09R10L and B10R10L) but becomes less distinct in the strongest-field model B11.5R10L, where an early overshoot obscures the transition between these two phases. At later times, however, all models approach a similar level of $\sim 10^{16}$~\ergg{}, despite the large variation in the initial field strength.

In the gain region (upper right), models with $B_0 \le 10^{11}$~G follow a broadly similar evolution, where the transient amplification at $t_\mathrm{pb} \approx 40$--$90$~ms is more pronounced in weaker-field models. In contrast, the strongest-field model B11.5R10L exhibits an abrupt amplification around \tpbms{110}, accompanied by a sharp reduction in turbulent energy, as seen in the lower-left panel of Figure \ref{fig:emag_res}. This behavior indicates energy transfer from kinetic to magnetic energy is efficient in B11.5R10L. While the attained magnetic energy increases with the initial field strength among the R10L models, the overall amplification factor is larger in weaker-field models, primarily due to greater growth during the pre-explosion amplification.

Although the magnetic-to-turbulent energy ratio in B11.5R10L transiently reaches $\sim 1$ around \tpbms{150}, we find that the total energy stored in the combined magnetic and turbulent reservoirs is lower than in the other R10L models. Consequently, shock revival in B11.5R10L is significantly delayed relative to these models (see Figure \ref{fig:dynamic_res}). This suggests that, in rotating models, the presence of a strong magnetic field during the early postbounce phase may suppress the subsequent development of turbulence in the gain region, contributing to the delayed shock revival.

\section{Gravitational Wave Emissions}
\label{sec:gw}

\begin{figure*}[ht!]
    \centering
    \includegraphics[width=0.92\textwidth]{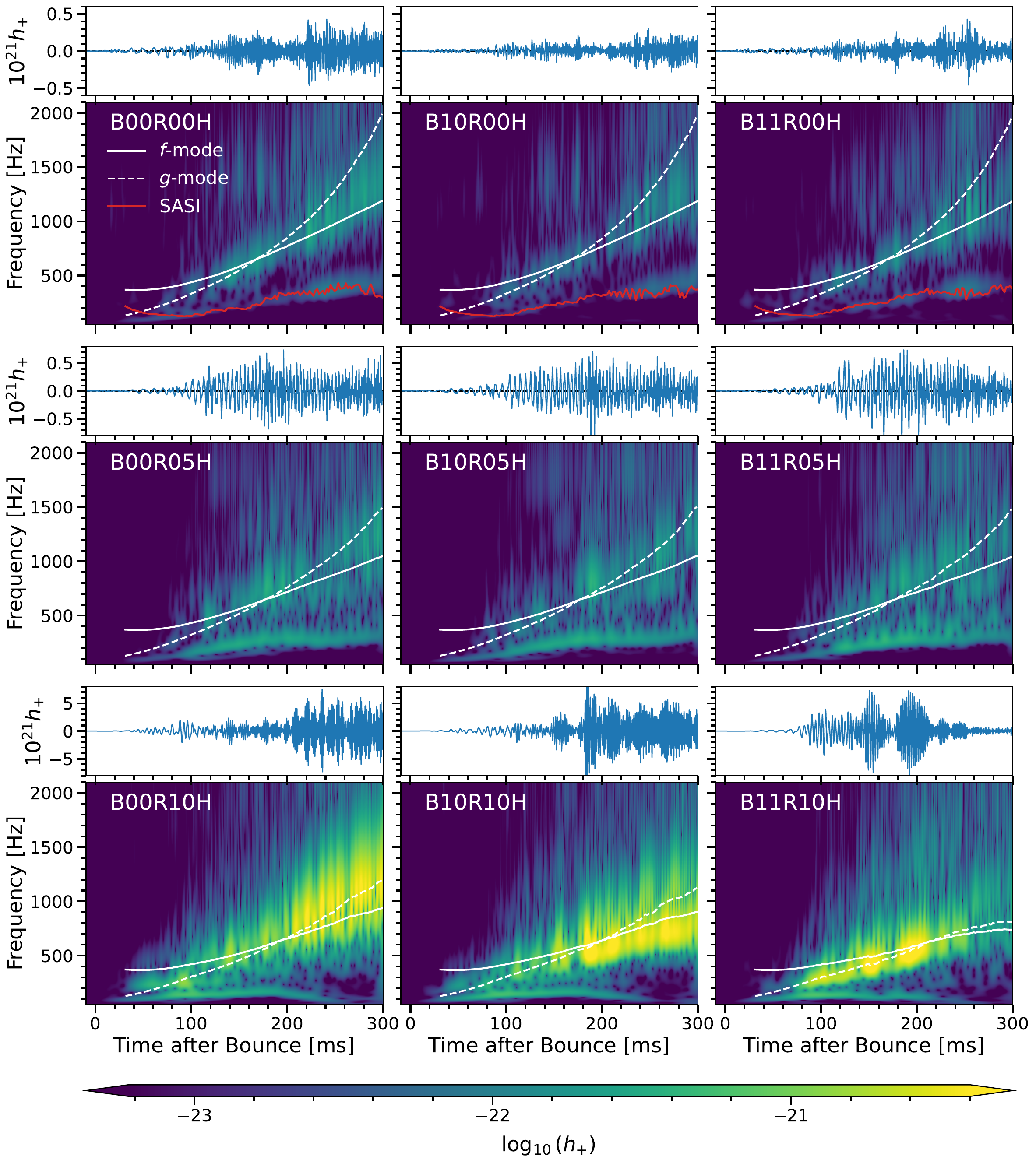}
  \caption{GW strains (top sub-panels) and spectrograms (bottom sub-panels) of the plus-polarized component, seen from the pole at a distance of $10$~kpc. Different panels represent the highest-resolution models at different initial rotation and magnetic field strengths. The white solid and dashed lines denote the predicted frequencies for the $^2f$ and $^2g_2$ PNS oscillation modes, respectively, based on universal relations. The red line indicates the predicted frequency of the SASI signal.}
  \label{fig:gw_spect_pole}
\end{figure*}

Gravitational waves serve as diagnostic probes of the internal dynamics of CCSNe; various physical mechanisms such as core bounce \citep{2008PhRvD..78f4056D, 2014PhRvD..90d4001A, 2017PhRvD..95f3019R}, PNS oscillations \citep{2013ApJ...766...43M, 2018ApJ...861...10M}, and SASI activity \citep{2009ApJ...707.1173M, 2016ApJ...829L..14K} imprint characteristic signatures onto the emitted signals. These features are clearly resolved in our simulations. In this section, we analyze the GW signals extracted from our models, assuming an observer located at a distance of $10$~kpc.

Figure \ref{fig:gw_spect_pole} presents the GW emissions for the highest-resolution models, viewed from the pole. In each panel, the GW strains and spectrograms are shown in the top and bottom sub-panels, respectively. We compute the spectrogram via wavelet analysis using the PyCWT package \citep{1998BAMS...79...61T, KriegerFreij2023}. To ensure physical accuracy, the power spectrum is normalized by the wavelet scales to rectify the energy bias \citep{2007JAtOT..24.2093L}. Furthermore, we divide the resulting amplitude by the square root of the sampling rate to ensure the spectral power is independent of the sampling frequency.

In all models, a prominent time-evolving feature emerges after the bounce at $t_\mathrm{pb} \approx 40$--$80$~ms, with frequencies increasing from several hundred Hz to the kHz range. This feature is associated with PNS oscillations, initially dominated by the $^2g$-mode and transitioning into the $^2f$-mode \citep[e.g.,][]{2025PhRvD.112f3062M}. In our models, the overall amplitude increases with the initial angular velocity, while showing little dependence on the initial magnetic field strength.

Several groups have proposed universal relations for this oscillation feature, connecting its frequency to the PNS mass and radius \citep[e.g.,][]{2019PhRvL.123e1102T, 2021PhRvD.104l3009S}.
Although these relations do not explicitly include rotation and magnetic fields, they provide a useful framework for interpreting the oscillation feature.
Additionally, recent comparisons between effective-GR and full GR simulations indicate that such relations can be relatively insensitive to the treatment of gravity \citep{2024PhRvD.109l3021S}, supporting their applicability to our effective-GR models.
In the R00H and R05H series, the frequency is largely insensitive to the magnetic field strength, consistent with the similar evolution of PNS mass and radius among models with the same initial angular velocity (see Figure \ref{fig:dynamic}). In particular, the R05H models exhibit systematically lower frequencies than the R00H models. This trend is consistent with centrifugal support, which leads to a more oblate and less compact PNS.

However, this behavior changes in the rapidly rotating R10H models. Despite the similar evolution of the PNS mass and radius in B00R10H and B10R10H, the frequency is significantly lower in B10R10H. This discrepancy indicates a breakdown of the simple dependence of the oscillation frequency on PNS mass and radius in rapidly rotating, magnetized models. Our results suggest that magnetic fields introduce additional dynamical effects, such as MRI-driven redistribution of angular momentum, that modify the PNS structure and the resulting frequency. In B11R10H, where the PNS has the largest radius among the R10H series, the frequency is further reduced, and the signal attenuates after $t_\mathrm{pb} \sim 220$~ms.

To assess the agreement between existing universal relations and our simulations, we evaluate the predicted frequencies from these relations. Specifically, we adopt the universal relation for the $^2f$-mode from \citet{2021PhRvD.104l3009S}, given by
\begin{equation}
f_f = -1.410 - 0.443 \ln{x_f} + 9.337 x_f - 6.714 x_f^2~\mathrm{[kHz]},
\end{equation}
where
\begin{equation}
x_f = \left(\frac{M_\mathrm{pns}}{1.4 M_\odot}\right)^{1/2}
      \left(\frac{R_\mathrm{pns}}{10~\mathrm{km}}\right)^{-3/2},
\end{equation}
and $M_\mathrm{pns}$ and $R_\mathrm{pns}$ are the PNS mass and radius, respectively.
The universal relation for the $^2g_2$-mode follows \citet{2019PhRvL.123e1102T} and \citet{2024MNRAS.532.4326P}:
\begin{equation}
f_g = 5.88 \times 10^{5} x_g - 86.2 \times 10^{6} x_g^2 + 4.67 \times 10^{10} x_g^3~\mathrm{[Hz]},
\end{equation}
where
\begin{equation}
x_g = \frac{M_\mathrm{pns}}{M_\odot}
      \left(\frac{R_\mathrm{pns}}{\mathrm{km}}\right)^{-2}.
\end{equation}
Note that while the numerical coefficients are adopted from \citet{2024MNRAS.532.4326P}, we include the powers of ten from \citet{2019PhRvL.123e1102T} to ensure the resulting frequency is in the expected range of several hundred Hz to kHz.

The predicted frequencies of the $^2f$-mode and the $^2g_2$-mode are shown by the solid and dashed white lines in Figure \ref{fig:gw_spect_pole}, respectively. For the R00H and R05H series, the universal relation for the $^2g_2$-mode provides a reasonable description of the oscillation feature until $t_\mathrm{pb} \sim 180$--$200$~ms, after which the $^2f$-mode relation becomes more accurate. In the R10H series, the early signal ($t_\mathrm{pb} \lesssim 200$~ms) remains consistent with the $^2g_2$-mode prediction, whereas the subsequent oscillation frequency deviates from both relations. Specifically, both relations underestimate the frequency in B00R10H, overestimate it in B10R10H, and are broadly consistent with the results in B11R10H. Deviations from these universal relations in the presence of rotation and magnetic fields have been reported in previous studies \citep[e.g.,][]{2020MNRAS.494.4665P, 2022MNRAS.510.5535J, 2024MNRAS.532.4326P}. Our results further indicate that magnetic fields can influence the agreement with these universal relations.

\begin{figure*}[ht!]
    \centering
    \includegraphics[width=0.92\textwidth]{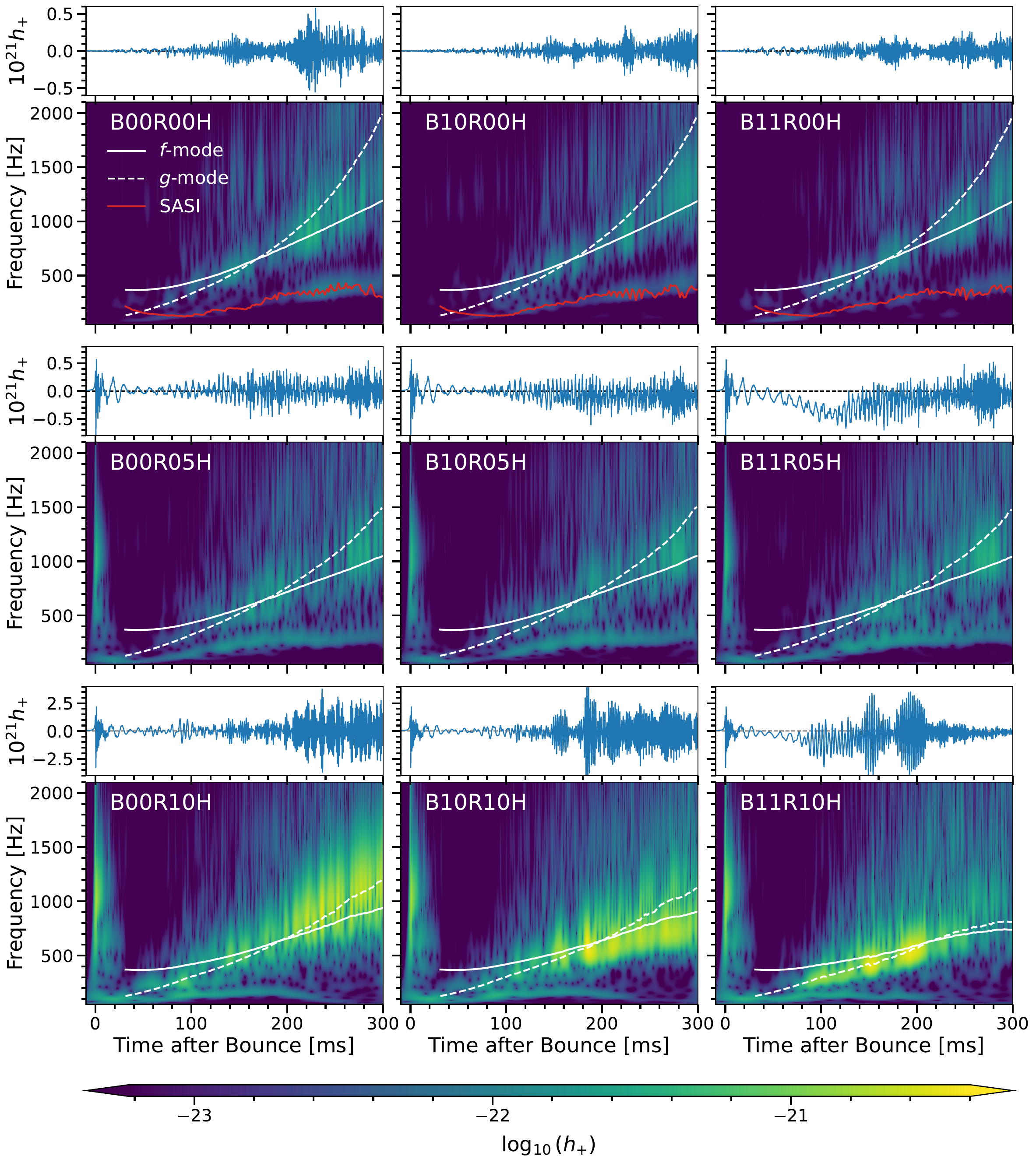}
  \caption{Same as Figure \ref{fig:gw_spect_pole}, but observed from the equatorial plane.}
  \label{fig:gw_spect_eq}
\end{figure*}

Beneath the primary oscillation signal, a feature with frequencies of $\sim 100$--$400$~Hz is present in all models, which is associated with SASI. The frequency of this SASI signal approximately follows the characteristic frequency of SASI activity, which can be estimated using the formulation of \citet{2014ApJ...788...82M}:
\begin{equation}
f = \frac{1}{C_\mathrm{sasi}}
    \left(\frac{R_\mathrm{sh}}{100~\mathrm{km}}\right)^{-3/2}
    \left[\ln \left(\frac{R_\mathrm{sh}}{R_\mathrm{pns}}\right) \right]^{-1}
    ~\mathrm{[kHz]},
\end{equation}
where $R_\mathrm{sh}$ is the shock radius and $C_\mathrm{sasi}$ is a dimensionless scaling factor. Since this relation does not include rotational effects, we restrict the comparison to the non-rotating R00H models and adopt $C_\mathrm{sasi} = 8$. The predicted frequencies, shown by the red lines in Figure \ref{fig:gw_spect_pole}, are broadly consistent with our results in these models. In the rotating R05H models, the SASI signal exhibits a frequency evolution comparable to the R00H models but with higher intensity. In contrast, in the R10H models that develop explosions, the frequency decreases over time as the shock expands. Overall, the SASI feature shows little dependence on the initial magnetic field strength.

\begin{figure*}[ht!]
    \centering
    \includegraphics[width=0.99\textwidth]{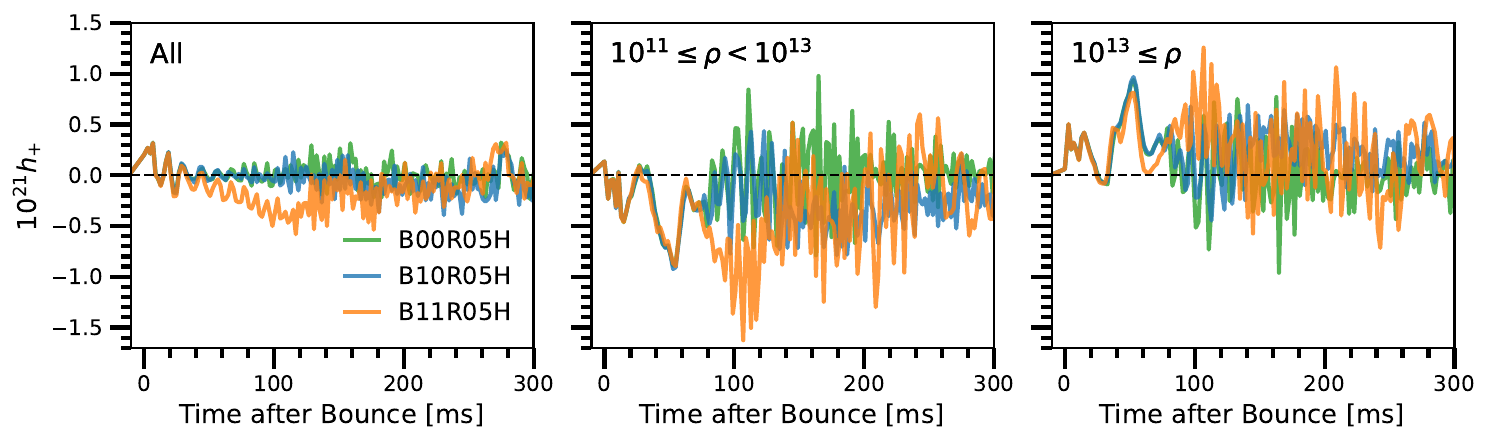}
  \caption{GW strains of the plus-polarized component emanating from the whole domain (left), outer PNS (middle), and inner PNS (right) for the highest-resolution R05H models with different initial magnetic field strengths, observed from the equatorial plane.}
  \label{fig:gw_strain_offset}
\end{figure*}

\begin{figure*}[ht!]
    \centering
    \includegraphics[width=0.82\textwidth]{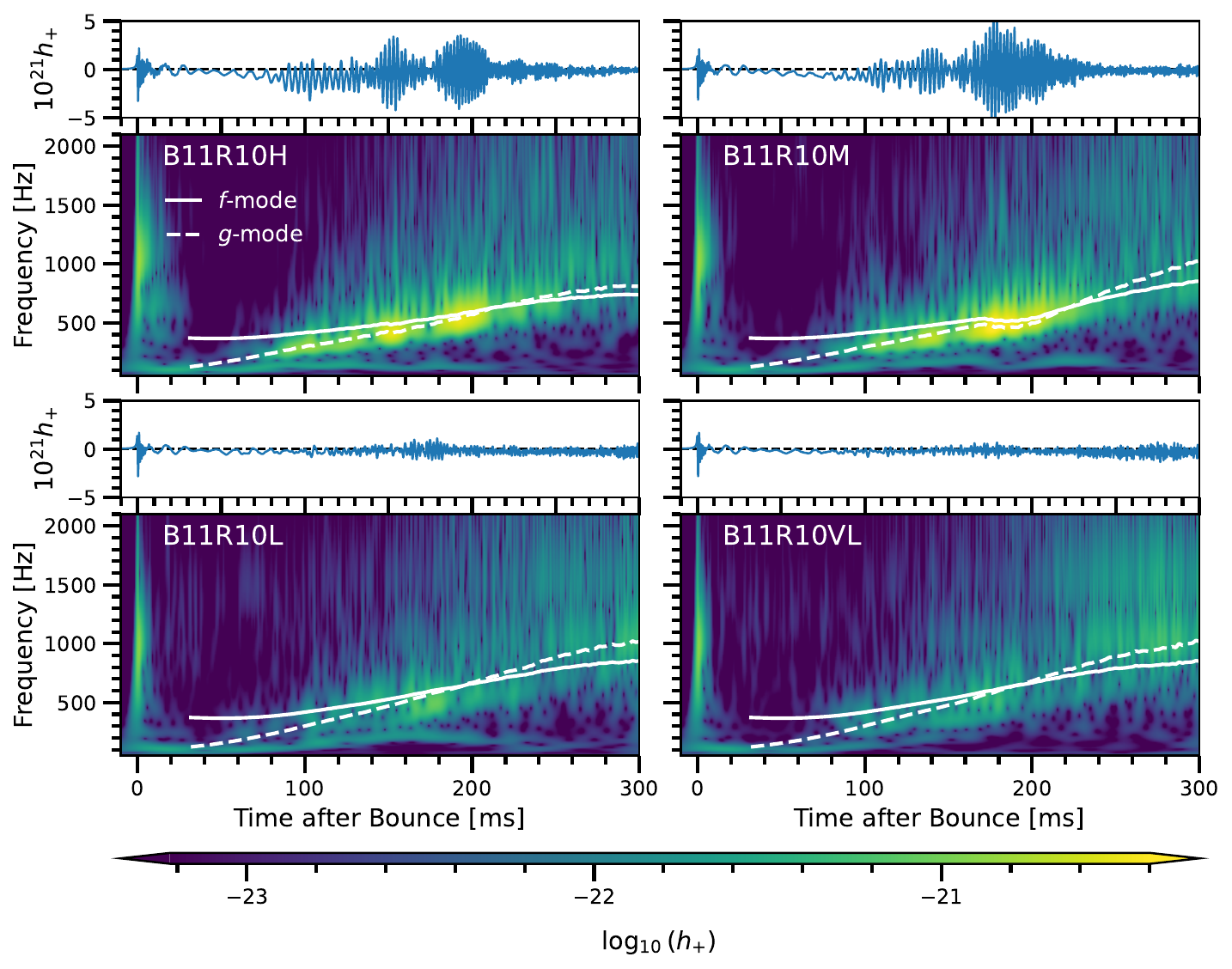}
  \caption{Same as Figure \ref{fig:gw_spect_eq}, but for the B11R10 models at different spatial resolutions.}
  \label{fig:gw_spect_B11R10_res}
\end{figure*}

Several studies have reported GW signatures associated with the low-$T/|W|$ instability in rapidly rotating models \citep[e.g.,][]{2021MNRAS.502.3066S, 2023MNRAS.520.5622B, 2024ApJ...961..194H}, typically characterized by peak frequencies ranging from several hundred Hz to the kHz range. However, we do not observe a clear signal of this instability in our models. In the R10H series, the rotation-to-gravitational energy ratio, $T/|W|$, is $\sim 2 \times 10^{-4}$ initially over the entire domain, and increases to $10^{-2}$ at bounce within the PNS. These values are lower than typically reported in the literature for models with comparable initial angular velocities. The absence of the low-$T/|W|$ signal thus reflects the comparatively weaker rotation achieved in our models, which likely arises from differences in progenitor structure and the resulting PNS evolution.

Figure \ref{fig:gw_spect_eq} shows the GW emissions for the same highest-resolution models, as observed from the equatorial plane. The overall features of the GW emissions are broadly comparable to those observed from the pole shown in Figure \ref{fig:gw_spect_pole}. However, two notable differences can be identified. First, the rotating models exhibit a broadband feature in the spectrogram around core bounce, a well-known signature associated with asymmetric bounce in rotating progenitors. Second, the GW strains in B11R05H and B11R10H display a pronounced offset during $t_\mathrm{pb} \approx 40$--$160$~ms. To isolate the origin of this offset, we further examine the GW emissions from different density regions. Figure \ref{fig:gw_strain_offset} shows the GW strains emanating from the outer PNS ($10^{11} \le \rho < 10^{13}$~\gcm{}) and inner PNS ($\rho \ge 10^{13}$~\gcm{}) for the R05H series. In the B00R05H and B10R05H models, the quasi-oscillatory emissions from the outer and inner PNS remain centered around the zero baseline and largely cancel each other out. In contrast, the B11R05H model exhibits a pronounced one-sided displacement in both the inner and outer PNS contributions before gradually recovering after $t_\mathrm{pb} \approx 160$~ms. The resulting non-canceling contributions produce the GW strain offset, suggesting that it is associated with asymmetric dynamical evolution induced by the strong magnetic fields.

In Figure \ref{fig:gw_spect_B11R10_res}, we present the GW strains and spectrograms for the B11R10 series at different resolutions. While the amplitude of the oscillation signal increases significantly with resolution, the signals exhibit a similar frequency evolution across all resolutions, consistent with their comparable PNS evolution (see Figure \ref{fig:dynamic_res}). Consequently, the predicted $^2f$- and $^2g_2$-mode frequencies are in good agreement with the oscillation signals in the B11R10 series. The close agreement in both frequency and amplitude between the two highest-resolution models, B11R10H and B11R10M, suggests a degree of numerical convergence in the GW signal from the PNS. In contrast, the SASI signal exhibits a stronger dependence on resolution; while it is evident in most models, no clear corresponding signature is observed in the lowest-resolution model B11R10VL. This absence occurs because the SASI either fails to develop or remains weak in B11R10VL, likely due to insufficient resolution to capture the instability.

\begin{figure}[t!]
    \centering
    \includegraphics[width=0.45\textwidth]{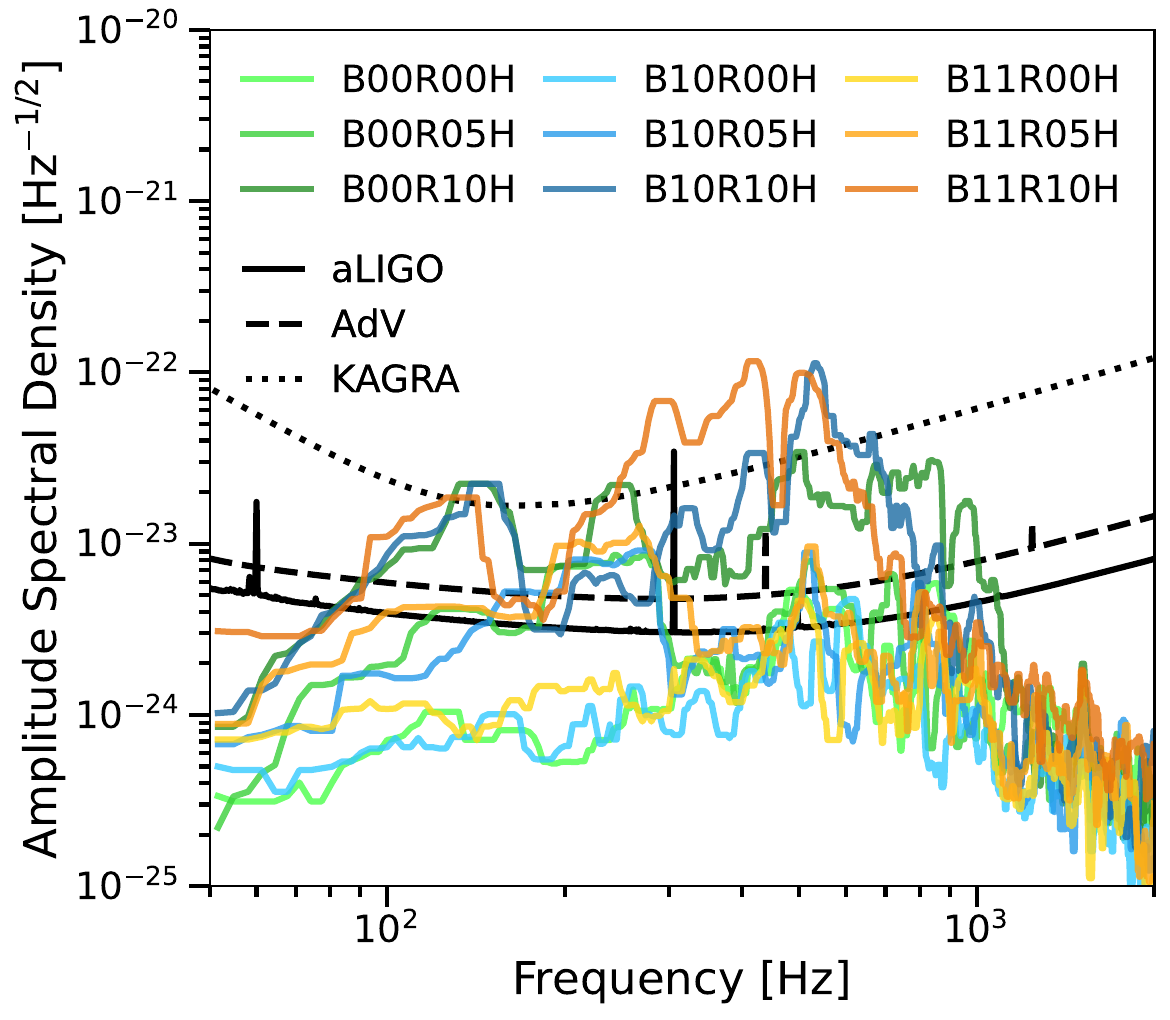}
  \caption{Amplitude spectral density of the plus-polarized GWs for the highest-resolution models, calculated using a time window between $0$ and $300$~ms postbounce and assuming a source distance of $10$~kpc. The black solid, dashed, and dotted lines denote the sensitivity curves for advanced LIGO (aLIGO), advanced Virgo (AdV), and KAGRA, respectively, adopted from \citet{LVK_NoiseCurves_2022}.}
  \label{fig:gw_asd}
\end{figure}

We conclude this section by discussing the detectability of the oscillation and SASI signals in our models. Figure \ref{fig:gw_asd} shows the amplitude spectral density of the GW strain for the highest-resolution models, using a time window of $t_\mathrm{pb} = 0$--$300$~ms. The sensitivity curves for advanced LIGO, advanced Virgo, and KAGRA are shown as black solid, dashed, and dotted lines, respectively, adopted from the noise curves used in simulations prior to the O4 observation run \citep{LVK_NoiseCurves_2022}.

The GW emissions in the R05H and R10H series exhibits clear spectral peaks associated with both oscillation and SASI signals, whereas these signatures are less distinct in the R00H series. The oscillation signal appears as a broad distribution of peaks between $\sim 400$ and $1000$~Hz, with the detailed structure varying across models. In addition, the SASI signal produces peaks around $500$~Hz, $200$--$300$~Hz and $100$--$200$~Hz for the R00H, R05H, and R10H series, respectively. We note that the characteristic peak frequencies in Figure \ref{fig:gw_asd} depend sensitively on the chosen time window, reflecting the time variability of both the oscillation and SASI signals. Despite these differences, the GW signals from the rapidly rotating models exceed the sensitivities of LIGO and Virgo and are marginally detectable by KAGRA. Overall, our results suggest that rapidly rotating Galactic CCSNe would be detectable by the current LIGO--Virgo--KAGRA network.

\section{Summary}
\label{sec:summary}

In this paper, we conducted a suite of 3D magnetohydrodynamic CCSN simulations of a $40 M_\odot$ progenitor using the GPU-accelerated \textsc{GAMER} code, systematically exploring the effects of the initial angular velocity ($\Omega_0$), magnetic field strength ($B_0$), and numerical resolution on the dynamical evolution, magnetic field amplification, and GW emissions. Our highest-resolution models achieve a spatial resolution of $\sim 0.25$~km in both the PNS and gain region, among the highest resolutions attained in recent CCSN studies. For these highest-resolution models, we explored the parameter space of $\Omega_0 = 0.0$, $0.5$, and $1.0$~\rads{} and $B_0 = 0$, $10^{10}$, and $10^{11}$~G. In addition, for the models with $\Omega_0 = 1.0$~\rads{} and $B_0 = 10^{10}$ and $10^{11}$~G, we performed a series of lower-resolution simulations to investigate the effects of numerical resolution. We further extended the parameter survey for the $\Omega_0 = 1.0$~\rads{} models by considering $B_0 = 10^{9}$ and $3 \times 10^{11}$~G, although these runs were performed at a lower resolution of $\sim 1$~km. These models enable a systematic assessment of the interplay among rotation, magnetic fields, and numerical resolution in shaping the postbounce evolution and GW emissions of rotating, magnetized CCSNe.

Our simulations primarily employ single-precision floating-point arithmetic, with double precision used for numerical operations involving accumulation. The comparison between single- and double-precision simulations shows some quantitative differences in the shock radius evolution, while the evolution of PNS mass and radius, mean magnetic energy, and GW emissions remain comparable between the two precision levels (see Appendix \ref{appendix:prec}).

Across the highest-resolution models, successful explosions are primarily governed by the initial rotation and occur only in the rapidly rotating models with $\Omega_0 = 1.0$~\rads{}. In contrast, magnetic fields have only a limited impact on shock revival and the dynamical evolution of both the non-rotating and slowly rotating models.

However, among the rapidly rotating models that explode, the presence of strong magnetic fields can notably affect the postbounce evolution, even in the dynamically weak regime.
In particular, shock revival is delayed in models with stronger magnetic fields, although the trend is not monotonic. This behavior contrasts with magnetic-assisted explosions reported for non-rotating progenitors \citep{2020MNRAS.498L.109M, 2022MNRAS.516.1752M}. Our results therefore suggest that the impact of magnetic fields on the explosion mechanism could be sensitive to the physical and numerical setup, including the progenitor structure, initial rotation, and spatial resolution.
However, we note that the shock radius evolution is sensitive to small density perturbations \citep{2018ApJ...854...63O}; therefore, the robustness of this trend remains to be investigated.

In all models, the magnetic field undergoes significant amplification, reaching maximum strengths exceeding $10^{16}$~G by the end of the simulations, located in the vicinity of the PNS surface. In particular, a pronounced hump appears in the radial profile of magnetic field strength near the PNS surface at radii of $\sim10$--$40$~km across all the models, with its location gradually shifting inward as the PNS contracts. This structure persists until the end of the simulations in most models, except in the rotating, strongly magnetized models with $\Omega_0 = 0.5$ and $1.0$~\rads{} and $B_0 = 10^{11}$~G where MRI-driven angular momentum transport becomes effective and progressively flattens the rotation profile.

The magnetic energy per unit mass within the PNS exhibits a two-stage amplification process in the early postbounce phase, with saturation at a level of $10^{16}$~\ergg{} around \tpbms{120}, largely independent of the initial angular velocity and magnetic field strength. In the first stage, the growth rate of the mean magnetic energy is higher in models with larger initial angular velocity and higher resolutions, reflecting differences in amplification mechanisms and efficiencies. In the second phase, the growth becomes even more rapid, primarily driven by magnetic energy advected by accreting material. This second-phase growth is more pronounced in models with lower initial angular velocity and weaker magnetic fields. In models with stronger fields, the mean magnetic energy reaches saturation earlier, which reduces the growth rate in the second phase.

However, the mean magnetic energy in the gain region shows comparable growth rates across models during the early postbounce phase. In the non-rotating and slowly rotating models, an excess amplification is observed at early postbounce times, which gradually diminishes and converges to values similar to those in the rapidly rotating models once the PNS magnetic energy saturates. This excess is more pronounced in models with weaker initial magnetic fields. In addition, the mean magnetic energy in the gain region exhibits further amplification prior to explosion in models that successfully explode. The final mean magnetic energy spans a broad range of $\sim 10^{14}$--$10^{17}$~\ergg{}, depending on the initial angular velocity and magnetic field strength.

The GW emissions in our models exhibits pronounced features associated with core bounce, PNS oscillations, and SASI. The amplitude of the oscillation signal increases with both the initial angular velocity and the numerical resolution. In addition, we find that the frequency of the oscillation signal strongly depends on the initial magnetic field strength in the rapidly rotating models, with lower frequencies in models with stronger fields. This behavior is likely driven by differences in the PNS properties induced by magnetic feedback. Furthermore, for the rotating, strongly magnetized models, the GW strain shows a transient shift in the early postbounce phase, reflecting asymmetric dynamical evolution in the PNS. Overall, our results suggest that these features are detectable by the current LIGO--Virgo--KAGRA network for rapidly rotating Galactic CCSNe.

The initial magnetic fields explored in our highest-resolution models, $B_0 \le 10^{11}$~G, produce limited magnetic feedback on the dynamical evolution. In the lower-resolution model with $B_0 = 3 \times 10^{11}$~G, however, we find that a significant fraction of the turbulent kinetic energy in the gain region is converted into magnetic energy, with the magnetic-to-turbulent energy ratio transiently reaching order unity, indicating dynamically important magnetic feedback. In addition, previous studies have demonstrated that the initial magnetic-field configuration can significantly affect the postbounce evolution and explosion mechanism \citep{2020MNRAS.492...58B, 2021MNRAS.507..443B}. Furthermore, the magnetic-field structure in realistic progenitors may evolve into more complex and chaotic configurations \citep{2023MNRAS.526.5249V}. These results suggest that the role of magnetic fields in CCSNe requires further investigation across a broader range of field strengths and configurations.

In the current \textsc{GAMER} code, we employ a neutrino leakage scheme, which captures qualitative neutrino heating and cooling but does not treat neutrino transport self-consistently. This limitation may affect the dynamical evolution of the gain region and the conditions for shock revival. In addition, the approximate treatment of general relativistic effects may influence both the core dynamics and the resulting GW signals. More sophisticated treatments of neutrino transport and general relativity are therefore required for fully quantitative CCSN modeling.

\begin{acknowledgments}
This work was supported by the National Science and Technology Council through grants NSTC 111-2628-M-002-005-MY4, 113-2112-M-007-031, 114-2112-M-007-020, 114-2918-I-007-016, and 115-2628-M-002-019-MY4, the Ministry of Education (Higher Education Sprout Project NTU-115L104022), the National Center for Theoretical Sciences of Taiwan, the NTU Academic Research--Career Development Project under Grant No.~NTU-CDP-113L7729, and the Center for Informatics and Computation in Astronomy at National Tsing Hua University through a grant from the Ministry of Education of Taiwan.
KCP acknowledges Professor Carla Fr\"{o}hlich for her hospitality during his sabbatical leave at the Department of Physics, North Carolina State University, where part of this work was carried out.
Simulations and data analysis have been carried out on the NCTS Cluster at the National Center for Theoretical Sciences of Taiwan, on the supercomputers at the National Center for High-Performance Computing of Taiwan, and on the CICA Cluster at the National Tsing Hua University.
\end{acknowledgments}

\section*{Data Availability}
The simulation data will be made available upon reasonable request to the authors.
The simulations were performed using the \textsc{GAMER} code, which is publicly available at the \href{https://github.com/gamer-project/gamer}{GAMER GitHub repository}. The specific version used corresponds to Git commit \texttt{53e51bb} on the main branch.

\software{
    GAMER \citep{2018MNRAS.481.4815S, 2018ApJS..236...50Z},
    libyt \citep{2026ApJS..284...30T},
    Matplotlib \citep{2007CSE.....9...90H},
    NumPy \citep{harris2020array},
    ParaView \citep{Ahrens2005ParaView},
    PyCWT \citep{KriegerFreij2023},
    SciPy \citep{2020SciPy-NMeth},
    yt \citep{2011ApJS..192....9T}.
}

\appendix
\section{Effects of Floating-Point Precision}
\label{appendix:prec}

We assess the reliability of single-precision floating-point arithmetic by comparing the results obtained with single and double precision for the B11R10M, B11R10L, and B11R10VL models. These models share the same initial conditions but have different numerical resolutions, allowing us to assess the precision dependence of the results across resolutions.

\begin{figure*}[t]
    \centering
    \includegraphics[width=0.98\textwidth]{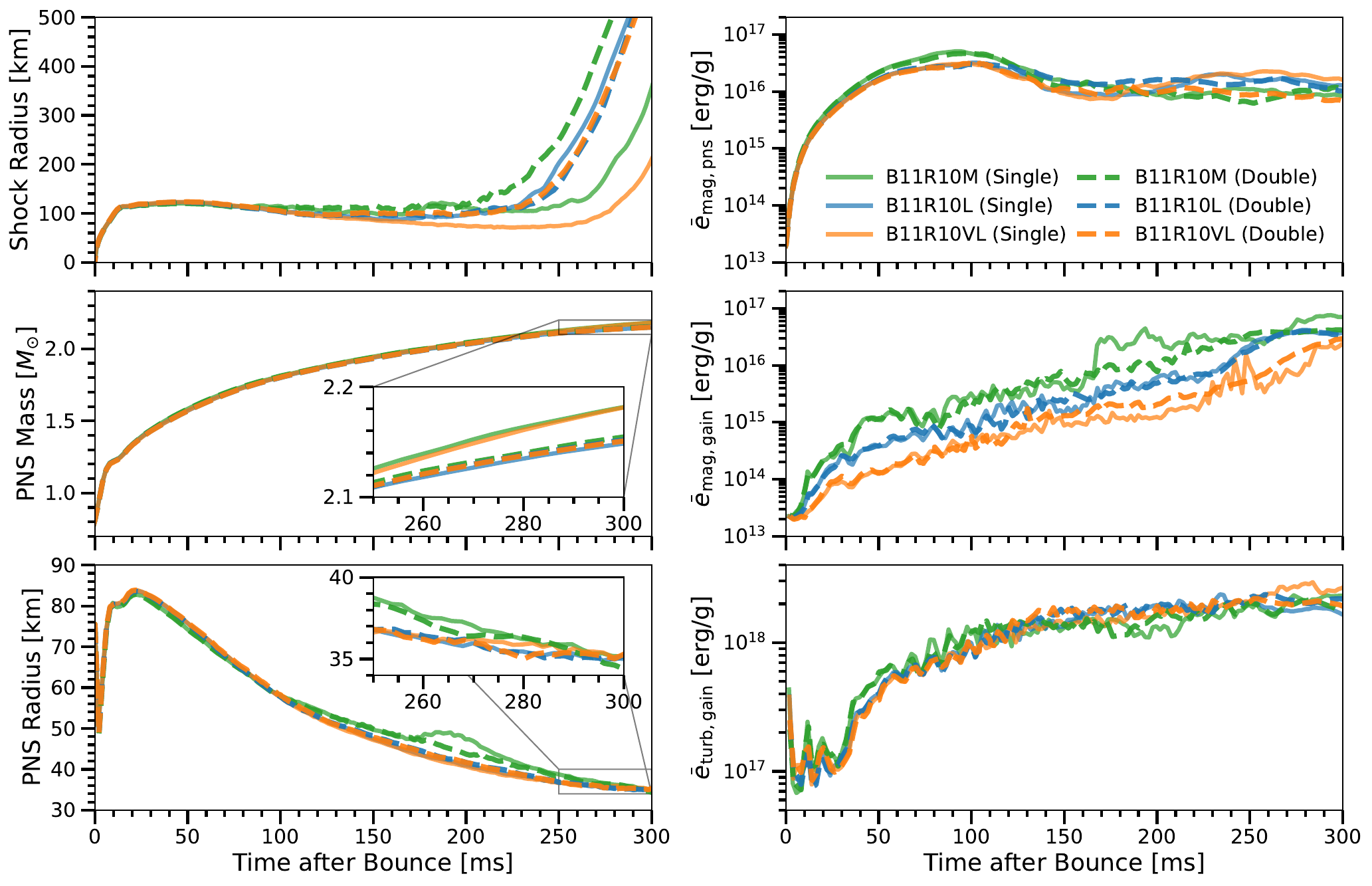}
    \caption{Temporal evolution of key quantities comparing the single-precision (solid) and double-precision (dashed) simulations of the B11R10 series. The left panels show the average shock radius, PNS mass, and PNS radius, while the right panels show the magnetic energy per unit mass in the PNS and gain region, and turbulent energy per unit mass in the gain region.}
    \label{fig:prec_pns}
\end{figure*}

Figure \ref{fig:prec_pns} presents the temporal evolution of the shock radius, PNS mass and radius, the mean magnetic energy in the PNS and gain region, and the mean turbulent energy in the gain region. The shock radius evolution differs between the two precision levels: shock revival occurs earlier in the double-precision simulations for the B11R10M and B11R10VL models, but later for the B11R10L model. These stochastic differences in the shock radius evolution arise from the chaotic nature of the hydrodynamic instabilities behind the shock, making the shock radius evolution sensitive to small perturbations \citep{2018ApJ...854...63O}.
In contrast, the overall evolution of the PNS properties and energy-related quantities remains in close agreement between the two precision levels before $t_\mathrm{pb} \approx100$--$150$~ms, after which the evolution begins to diverge due to the different shock revival times.

\begin{figure*}[!]
    \centering
    \includegraphics[width=0.98\textwidth]{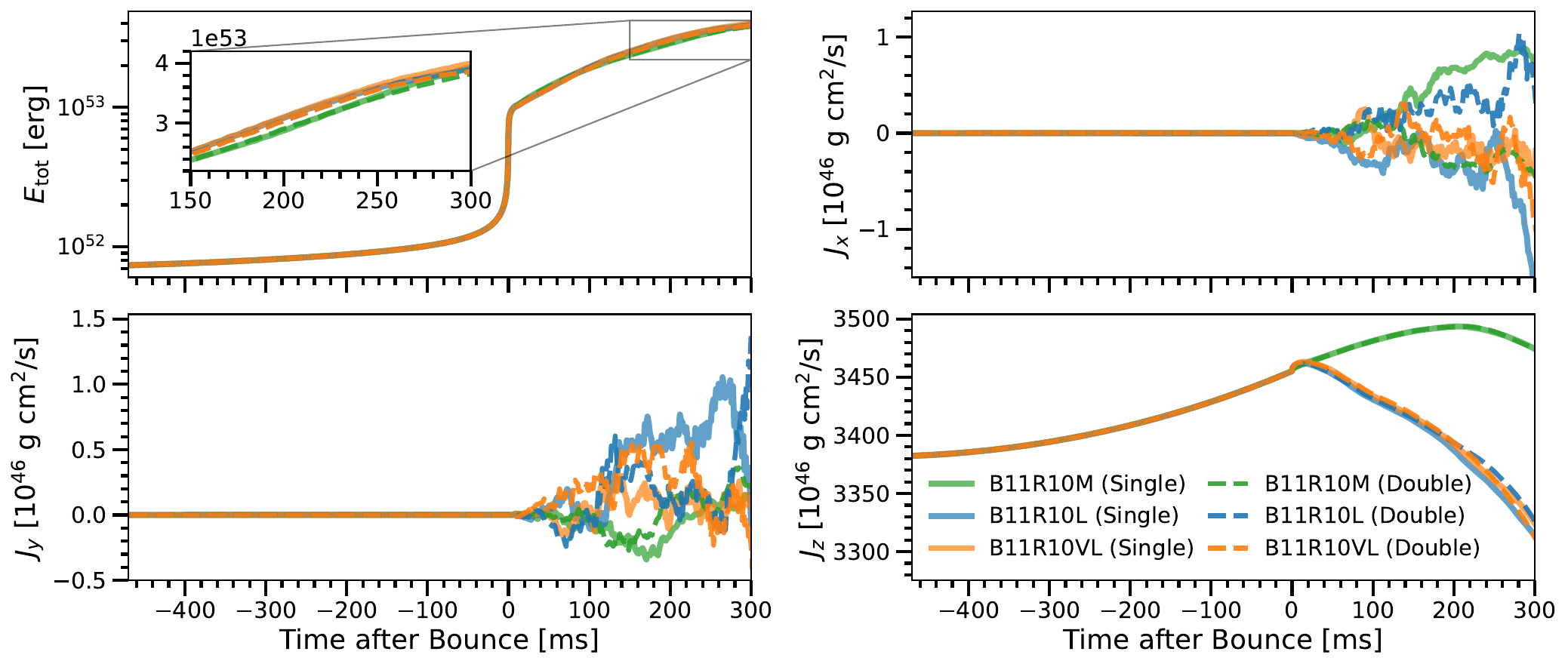}
    \caption{Comparison of the total energy and angular momentum components between the single-precision (solid) and double-precision (dashed) simulations of the B11R10 series.}
    \label{fig:prec_conserved}
\end{figure*}

Figure~\ref{fig:prec_conserved} shows the evolution of total energy and angular momentum components. Good agreement is found for the total energy and $z$-component of angular momentum between the two precision levels throughout the simulation. Although the $x$- and $y$-components of angular momentum exhibit larger relative differences after bounce, their absolute magnitudes remain negligible compared with the dominant $z$-component. The total energy grows continuously due to gravitational collapse and subsequent postbounce neutrino heating, while the $z$-component of angular momentum varies by less than $5\%$ across the entire evolution.

\begin{figure*}[!]
    \centering
    \includegraphics[width=0.92\textwidth]{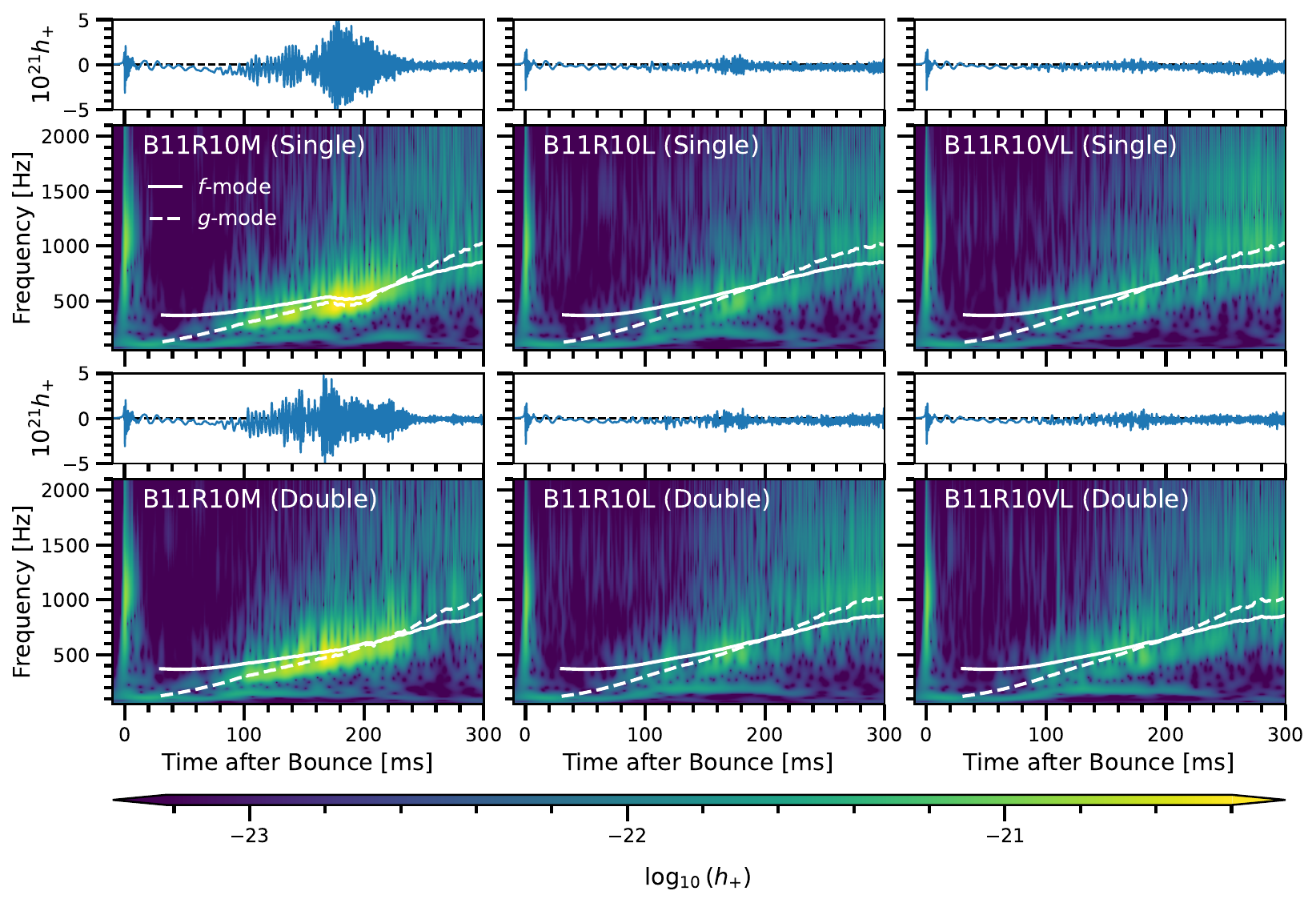}
    \caption{GW strains and spectrograms of the plus-polarized component viewed from the equatorial plane, comparing single-precision (top) and double-precision (bottom) simulations of the B11R10 series.} 
    \label{fig:prec_gw}
\end{figure*}

\begin{figure}[!]
    \centering
    \includegraphics[width=0.45\textwidth]{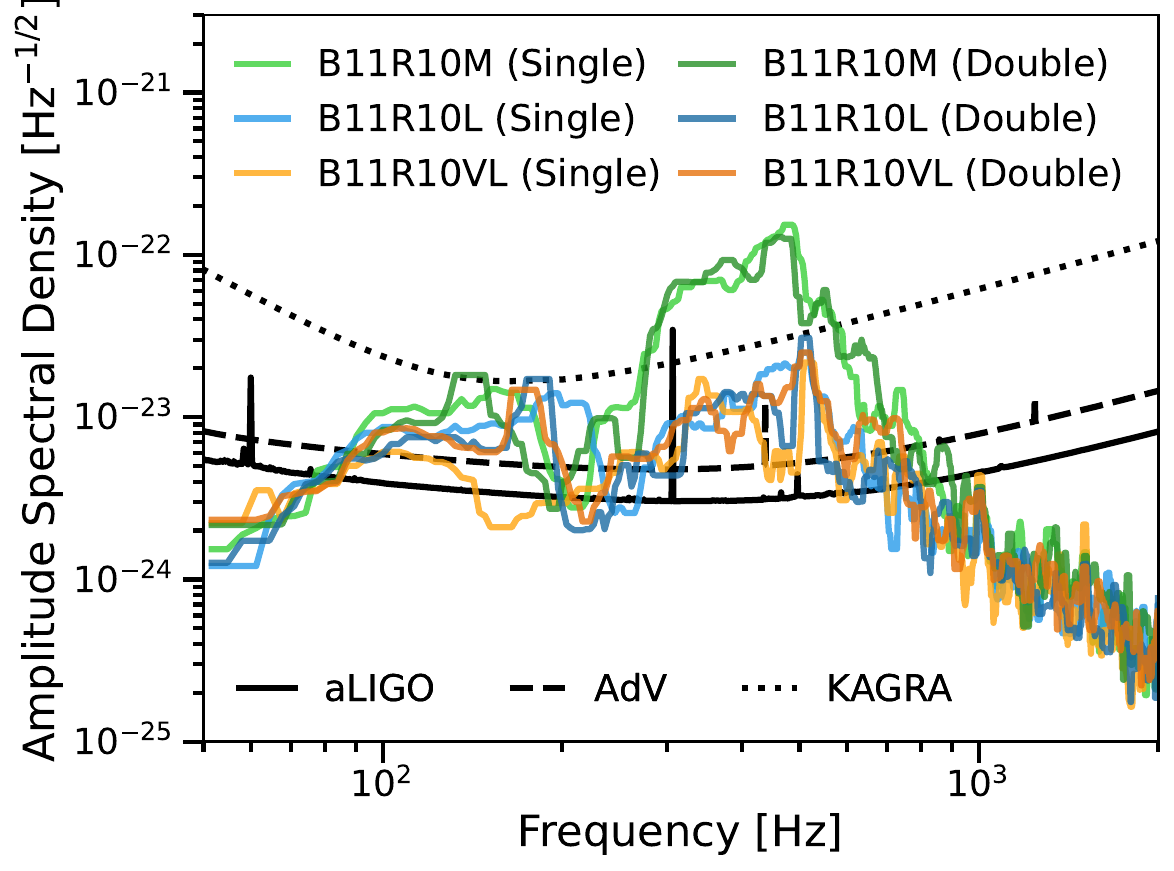}
    \caption{Amplitude spectral density of the plus-polarized GW component for the single-precision (lighter) and \mbox{double-precision} (darker) simulations of the B11R10 series.}
    \label{fig:prec_asd}
\end{figure}

Figure \ref{fig:prec_gw} compares the GW emissions viewed from the equatorial plane. Overall, the main oscillation features show good agreement between the two precision levels. Differences are primarily associated with the SASI, whose development can be affected by the complex shock dynamics. In particular, SASI activity develops in the double-precision B11R10VL model, resulting in a more prominent GW feature at $\sim100$--$200$~Hz during $t_\mathrm{pb}\approx120$--$240$~ms. Figure \ref{fig:prec_asd} shows the corresponding amplitude spectral densities, which exhibit good overall agreement between the two precision levels. The main oscillation features therefore have comparable detectability.

\bibliography{reference}{}

@article{2007CSE.....9...90H,
 adsurl = {https://ui.adsabs.harvard.edu/abs/2007CSE.....9...90H},
 author = {{Hunter}, John D.},
 doi = {10.1109/MCSE.2007.55},
 journal = {Computing in Science and Engineering},
 month = {May},
 number = {3},
 pages = {90-95},
 title = {{Matplotlib: A 2D Graphics Environment}},
 volume = {9},
 year = {2007}
}

@article{harris2020array,
 title         = {Array programming with {NumPy}},
 author        = {Charles R. Harris and K. Jarrod Millman and St{\'{e}}fan J.
                 van der Walt and Ralf Gommers and Pauli Virtanen and David
                 Cournapeau and Eric Wieser and Julian Taylor and Sebastian
                 Berg and Nathaniel J. Smith and Robert Kern and Matti Picus
                 and Stephan Hoyer and Marten H. van Kerkwijk and Matthew
                 Brett and Allan Haldane and Jaime Fern{\'{a}}ndez del
                 R{\'{i}}o and Mark Wiebe and Pearu Peterson and Pierre
                 G{\'{e}}rard-Marchant and Kevin Sheppard and Tyler Reddy and
                 Warren Weckesser and Hameer Abbasi and Christoph Gohlke and
                 Travis E. Oliphant},
 year          = {2020},
 month         = sep,
 journal       = {Nature},
 volume        = {585},
 number        = {7825},
 pages         = {357--362},
 doi           = {10.1038/s41586-020-2649-2},
 publisher     = {Springer Science and Business Media {LLC}},
 url           = {https://doi.org/10.1038/s41586-020-2649-2}
}

@misc{KriegerFreij2023,
  author       = {Sebastian Krieger and Nabil Freij},
  title        = {{PyCWT}: wavelet spectral analysis in Python},
  year         = {2023},
  publisher    = {Version 0.4.0-beta; \url{https://github.com/regeirk/pycwt}},
}

@article{1998BAMS...79...61T,
 adsurl = {https://ui.adsabs.harvard.edu/abs/1998BAMS...79...61T},
 author = {{Torrence}, Christopher and {Compo}, Gilbert P.},
 doi = {10.1175/1520-0477(1998)079<0061:APGTWA>2.0.CO;2},
 journal = {Bulletin of the American Meteorological Society},
 month = {January},
 number = {1},
 pages = {61-78},
 title = {{A Practical Guide to Wavelet Analysis.}},
 volume = {79},
 year = {1998}
}

@ARTICLE{2020SciPy-NMeth,
  author  = {Virtanen, Pauli and Gommers, Ralf and Oliphant, Travis E. and
            Haberland, Matt and Reddy, Tyler and Cournapeau, David and
            Burovski, Evgeni and Peterson, Pearu and Weckesser, Warren and
            Bright, Jonathan and {van der Walt}, St{\'e}fan J. and
            Brett, Matthew and Wilson, Joshua and Millman, K. Jarrod and
            Mayorov, Nikolay and Nelson, Andrew R. J. and Jones, Eric and
            Kern, Robert and Larson, Eric and Carey, C J and
            Polat, {\.I}lhan and Feng, Yu and Moore, Eric W. and
            {VanderPlas}, Jake and Laxalde, Denis and Perktold, Josef and
            Cimrman, Robert and Henriksen, Ian and Quintero, E. A. and
            Harris, Charles R. and Archibald, Anne M. and
            Ribeiro, Ant{\^o}nio H. and Pedregosa, Fabian and
            {van Mulbregt}, Paul and {SciPy 1.0 Contributors}},
  title   = {{{SciPy} 1.0: Fundamental Algorithms for Scientific
            Computing in Python}},
  journal = {Nature Methods},
  year    = {2020},
  volume  = {17},
  pages   = {261--272},
  adsurl  = {https://rdcu.be/b08Wh},
  doi     = {10.1038/s41592-019-0686-2},
}

@article{2011ApJS..192....9T,
 adsurl = {https://ui.adsabs.harvard.edu/abs/2011ApJS..192....9T},
 archiveprefix = {arXiv},
 author = {{Turk}, Matthew J. and {Smith}, Britton D. and {Oishi}, Jeffrey S. and {Skory}, Stephen and {Skillman}, Samuel W. and {Abel}, Tom and {Norman}, Michael L.},
 doi = {10.1088/0067-0049/192/1/9},
 eid = {9},
 eprint = {1011.3514},
 journal = {\apjs},
 month = {January},
 number = {1},
 pages = {9},
 primaryclass = {astro-ph.IM},
 title = {{yt: A Multi-code Analysis Toolkit for Astrophysical Simulation Data}},
 volume = {192},
 year = {2011}
}

@ARTICLE{1991NuPhA.535..331L,
 author = {{Lattimer}, James M. and {Swesty}, Douglas F.},
 title = "{A generalized equation of state for hot, dense matter}",
 journal = {\nphysa},
 year = 1991,
 month = dec,
 volume = {535},
 number = {2},
 pages = {331-376},
 doi = {10.1016/0375-9474(91)90452-C},
 adsurl = {https://ui.adsabs.harvard.edu/abs/1991NuPhA.535..331L}
}

@article{2006A&A...445..273M,
 adsurl = {https://ui.adsabs.harvard.edu/abs/2006A&A...445..273M},
 archiveprefix = {arXiv},
 author = {{Marek}, A. and {Dimmelmeier}, H. and {Janka}, H. -Th. and {M{\"u}ller}, E. and {Buras}, R.},
 doi = {10.1051/0004-6361:20052840},
 eprint = {astro-ph/0502161},
 journal = {\aap},
 month = {January},
 number = {1},
 pages = {273-289},
 primaryclass = {astro-ph},
 title = {{Exploring the relativistic regime with Newtonian hydrodynamics: an improved effective gravitational potential for supernova simulations}},
 volume = {445},
 year = {2006}
}

@article{2005ApJ...633.1042L,
 adsurl = {https://ui.adsabs.harvard.edu/abs/2005ApJ...633.1042L},
 archiveprefix = {arXiv},
 author = {{Liebend{\"o}rfer}, Matthias},
 doi = {10.1086/466517},
 eprint = {astro-ph/0504072},
 journal = {\apj},
 month = {November},
 number = {2},
 pages = {1042-1051},
 primaryclass = {astro-ph},
 title = {{A Simple Parameterization of the Consequences of Deleptonization for Simulations of Stellar Core Collapse}},
 volume = {633},
 year = {2005}
}

@ARTICLE{2007PhR...442..269W,
 adsurl = {https://ui.adsabs.harvard.edu/abs/2007PhR...442..269W},
 archiveprefix = {arXiv},
 author = {{Woosley}, S.~E. and {Heger}, A.},
 doi = {10.1016/j.physrep.2007.02.009},
 eprint = {astro-ph/0702176},
 journal = {\physrep},
 month = {April},
 number = {1-6},
 pages = {269-283},
 primaryclass = {astro-ph},
 title = {{Nucleosynthesis and remnants in massive stars of solar metallicity}},
 volume = {442},
 year = {2007}
}

@ARTICLE{2010CQGra..27k4103O,
 author = {{O'Connor}, Evan and {Ott}, Christian D.},
 title = "{A new open-source code for spherically symmetric stellar collapse to neutron stars and black holes}",
 journal = {Classical and Quantum Gravity},
 year = 2010,
 month = jun,
 volume = {27},
 number = {11},
 eid = {114103},
 pages = {114103},
 doi = {10.1088/0264-9381/27/11/114103},
 archivePrefix = {arXiv},
 eprint = {0912.2393},
 primaryClass = {astro-ph.HE},
 adsurl = {https://ui.adsabs.harvard.edu/abs/2010CQGra..27k4103O}
}

@ARTICLE{2018MNRAS.481.4815S,
       author = {{Schive}, Hsi-Yu and {ZuHone}, John A. and {Goldbaum}, Nathan J. and {Turk}, Matthew J. and {Gaspari}, Massimo and {Cheng}, Chin-Yu},
        title = "{GAMER-2: a GPU-accelerated adaptive mesh refinement code - accuracy, performance, and scalability}",
      journal = {\mnras},
         year = 2018,
        month = dec,
       volume = {481},
       number = {4},
        pages = {4815-4840},
          doi = {10.1093/mnras/sty2586},
archivePrefix = {arXiv},
       eprint = {1712.07070},
 primaryClass = {astro-ph.IM},
       adsurl = {https://ui.adsabs.harvard.edu/abs/2018MNRAS.481.4815S}
}

@ARTICLE{2018ApJS..236...50Z,
       author = {{Zhang}, Ui-Han and {Schive}, Hsi-Yu and {Chiueh}, Tzihong},
        title = "{Magnetohydrodynamics with GAMER}",
      journal = {\apjs},
         year = 2018,
        month = jun,
       volume = {236},
       number = {2},
          eid = {50},
        pages = {50},
          doi = {10.3847/1538-4365/aac49e},
archivePrefix = {arXiv},
       eprint = {1804.03479},
 primaryClass = {physics.comp-ph},
       adsurl = {https://ui.adsabs.harvard.edu/abs/2018ApJS..236...50Z}
}

@ARTICLE{2007PASJ...59..771S,
       author = {{Suwa}, Y. and {Takiwaki}, T. and {Kotake}, K. and {Sato}, K.},
        title = "{Magnetorotational Collapse of Population III Stars}",
      journal = {\pasj},
         year = 2007,
        month = aug,
       volume = {59},
        pages = {771-785},
          doi = {10.1093/pasj/59.4.771},
archivePrefix = {arXiv},
       eprint = {0704.1945},
 primaryClass = {astro-ph},
       adsurl = {https://ui.adsabs.harvard.edu/abs/2007PASJ...59..771S}
}

@misc{LVK_NoiseCurves_2022,
  author    = {{LIGO-Virgo-KAGRA Collaboration}},
  title     = {Noise Curves for use in simulations pre-O4},
  year      = {2022},
  publisher = {Technical Report LIGO-T2200043, \url{https://dcc.ligo.org/LIGO-T2200043/public}}
}

@article{2007JAtOT..24.2093L,
 adsurl = {https://ui.adsabs.harvard.edu/abs/2007JAtOT..24.2093L},
 author = {{Liu}, Yonggang and {San Liang}, X. and {Weisberg}, Robert H.},
 doi = {10.1175/2007JTECHO511.1},
 journal = {Journal of Atmospheric and Oceanic Technology},
 month = {January},
 number = {12},
 pages = {2093},
 title = {{Rectification of the Bias in the Wavelet Power Spectrum}},
 volume = {24},
 year = {2007}
}

@article{2014PhRvD..90d4001A,
 adsurl = {https://ui.adsabs.harvard.edu/abs/2014PhRvD..90d4001A},
 archiveprefix = {arXiv},
 author = {{Abdikamalov}, Ernazar and {Gossan}, Sarah and {DeMaio}, Alexandra M. and {Ott}, Christian D.},
 doi = {10.1103/PhysRevD.90.044001},
 eid = {044001},
 eprint = {1311.3678},
 journal = {\prd},
 month = {August},
 number = {4},
 pages = {044001},
 primaryclass = {astro-ph.SR},
 title = {{Measuring the angular momentum distribution in core-collapse supernova progenitors with gravitational waves}},
 volume = {90},
 year = {2014}
}

@article{2017PhRvD..95f3019R,
 adsurl = {https://ui.adsabs.harvard.edu/abs/2017PhRvD..95f3019R},
 archiveprefix = {arXiv},
 author = {{Richers}, Sherwood and {Ott}, Christian D. and {Abdikamalov}, Ernazar and {O'Connor}, Evan and {Sullivan}, Chris},
 doi = {10.1103/PhysRevD.95.063019},
 eid = {063019},
 eprint = {1701.02752},
 journal = {\prd},
 month = {March},
 number = {6},
 pages = {063019},
 primaryclass = {astro-ph.HE},
 title = {{Equation of state effects on gravitational waves from rotating core collapse}},
 volume = {95},
 year = {2017}
}

@ARTICLE{2025PhRvD.112f3062M,
       author = {{Murphy}, R. Daniel and {Mezzacappa}, Anthony and {Lentz}, Eric J. and {Marronetti}, Pedro},
        title = "{Core collapse supernova gravitational wave sourcing and characterization based on three-dimensional models}",
      journal = {\prd},
         year = 2025,
        month = sep,
       volume = {112},
       number = {6},
          eid = {063062},
        pages = {063062},
          doi = {10.1103/5z9g-yr28},
archivePrefix = {arXiv},
       eprint = {2503.06406},
 primaryClass = {astro-ph.HE},
       adsurl = {https://ui.adsabs.harvard.edu/abs/2025PhRvD.112f3062M}
}

@ARTICLE{2021PhRvD.104l3009S,
       author = {{Sotani}, Hajime and {Takiwaki}, Tomoya and {Togashi}, Hajime},
        title = "{Universal relation for supernova gravitational waves}",
      journal = {\prd},
         year = 2021,
        month = dec,
       volume = {104},
       number = {12},
          eid = {123009},
        pages = {123009},
          doi = {10.1103/PhysRevD.104.123009},
archivePrefix = {arXiv},
       eprint = {2110.03131},
 primaryClass = {astro-ph.HE},
       adsurl = {https://ui.adsabs.harvard.edu/abs/2021PhRvD.104l3009S}
}

@ARTICLE{2019PhRvL.123e1102T,
       author = {{Torres-Forn{\'e}}, Alejandro and {Cerd{\'a}-Dur{\'a}n}, Pablo and {Obergaulinger}, Martin and {M{\"u}ller}, Bernhard and {Font}, Jos{\'e} A.},
        title = "{Universal Relations for Gravitational-Wave Asteroseismology of Protoneutron Stars}",
      journal = {\prl},
         year = 2019,
        month = aug,
       volume = {123},
       number = {5},
          eid = {051102},
        pages = {051102},
          doi = {10.1103/PhysRevLett.123.051102},
archivePrefix = {arXiv},
       eprint = {1902.10048},
 primaryClass = {gr-qc},
       adsurl = {https://ui.adsabs.harvard.edu/abs/2019PhRvL.123e1102T}
}

@ARTICLE{2024MNRAS.532.4326P,
       author = {{Powell}, Jade and {M{\"u}ller}, Bernhard},
        title = "{The gravitational-wave emission from the explosion of a 15 solar mass star with rotation and magnetic fields}",
      journal = {\mnras},
         year = 2024,
        month = aug,
       volume = {532},
       number = {4},
        pages = {4326-4339},
          doi = {10.1093/mnras/stae1731},
archivePrefix = {arXiv},
       eprint = {2406.09691},
 primaryClass = {astro-ph.HE},
       adsurl = {https://ui.adsabs.harvard.edu/abs/2024MNRAS.532.4326P}
}

@ARTICLE{2022MNRAS.510.5535J,
       author = {{Jardine}, Rylan and {Powell}, Jade and {M{\"u}ller}, Bernhard},
        title = "{Gravitational wave signals from 2D core-collapse supernova models with rotation and magnetic fields}",
      journal = {\mnras},
         year = 2022,
        month = mar,
       volume = {510},
       number = {4},
        pages = {5535-5552},
          doi = {10.1093/mnras/stab3763},
archivePrefix = {arXiv},
       eprint = {2105.01315},
 primaryClass = {astro-ph.HE},
       adsurl = {https://ui.adsabs.harvard.edu/abs/2022MNRAS.510.5535J}
}

@ARTICLE{2020MNRAS.494.4665P,
       author = {{Powell}, Jade and {M{\"u}ller}, Bernhard},
        title = "{Three-dimensional core-collapse supernova simulations of massive and rotating progenitors}",
      journal = {\mnras},
         year = 2020,
        month = jun,
       volume = {494},
       number = {4},
        pages = {4665-4675},
          doi = {10.1093/mnras/staa1048},
archivePrefix = {arXiv},
       eprint = {2002.10115},
 primaryClass = {astro-ph.HE},
       adsurl = {https://ui.adsabs.harvard.edu/abs/2020MNRAS.494.4665P}
}

@ARTICLE{2014ApJ...788...82M,
       author = {{M{\"u}ller}, Bernhard and {Janka}, Hans-Thomas},
        title = "{A New Multi-dimensional General Relativistic Neutrino Hydrodynamics Code for Core-collapse Supernovae. IV. The Neutrino Signal}",
      journal = {\apj},
         year = 2014,
        month = jun,
       volume = {788},
       number = {1},
          eid = {82},
        pages = {82},
          doi = {10.1088/0004-637X/788/1/82},
archivePrefix = {arXiv},
       eprint = {1402.3415},
 primaryClass = {astro-ph.SR},
       adsurl = {https://ui.adsabs.harvard.edu/abs/2014ApJ...788...82M}
}

@article{2021MNRAS.502.3066S,
 adsurl = {https://ui.adsabs.harvard.edu/abs/2021MNRAS.502.3066S},
 archiveprefix = {arXiv},
 author = {{Shibagaki}, Shota and {Kuroda}, Takami and {Kotake}, Kei and {Takiwaki}, Tomoya},
 doi = {10.1093/mnras/stab228},
 eprint = {2010.03882},
 journal = {\mnras},
 month = {April},
 number = {2},
 pages = {3066-3084},
 primaryclass = {astro-ph.HE},
 title = {{Characteristic time variability of gravitational-wave and neutrino signals from three-dimensional simulations of non-rotating and rapidly rotating stellar core collapse}},
 volume = {502},
 year = {2021}
}

@ARTICLE{2024ApJ...961..194H,
       author = {{Hsieh}, He-Feng and {Cabez{\'o}n}, Rub{\'e}n and {Ma}, Li-Ting and {Pan}, Kuo-Chuan},
        title = "{A New Kilohertz Gravitational-wave Feature from Rapidly Rotating Core-collapse Supernovae}",
      journal = {\apj},
         year = 2024,
        month = feb,
       volume = {961},
       number = {2},
          eid = {194},
        pages = {194},
          doi = {10.3847/1538-4357/ad08c2},
archivePrefix = {arXiv},
       eprint = {2310.20411},
 primaryClass = {astro-ph.HE},
       adsurl = {https://ui.adsabs.harvard.edu/abs/2024ApJ...961..194H}
}

@ARTICLE{2008PhRvD..78f4056D,
       author = {{Dimmelmeier}, Harald and {Ott}, Christian D. and {Marek}, Andreas and {Janka}, H. -Thomas},
        title = "{Gravitational wave burst signal from core collapse of rotating stars}",
      journal = {\prd},
         year = 2008,
        month = sep,
       volume = {78},
       number = {6},
          eid = {064056},
        pages = {064056},
          doi = {10.1103/PhysRevD.78.064056},
archivePrefix = {arXiv},
       eprint = {0806.4953},
 primaryClass = {astro-ph},
       adsurl = {https://ui.adsabs.harvard.edu/abs/2008PhRvD..78f4056D}
}

@article{2018ApJ...861...10M,
 adsurl = {https://ui.adsabs.harvard.edu/abs/2018ApJ...861...10M},
 archiveprefix = {arXiv},
 author = {{Morozova}, Viktoriya and {Radice}, David and {Burrows}, Adam and {Vartanyan}, David},
 doi = {10.3847/1538-4357/aac5f1},
 eid = {10},
 eprint = {1801.01914},
 journal = {\apj},
 month = {July},
 number = {1},
 pages = {10},
 primaryclass = {astro-ph.HE},
 title = {{The Gravitational Wave Signal from Core-collapse Supernovae}},
 volume = {861},
 year = {2018}
}

@ARTICLE{2013ApJ...766...43M,
       author = {{M{\"u}ller}, Bernhard and {Janka}, Hans-Thomas and {Marek}, Andreas},
        title = "{A New Multi-dimensional General Relativistic Neutrino Hydrodynamics Code of Core-collapse Supernovae. III. Gravitational Wave Signals from Supernova Explosion Models}",
      journal = {\apj},
         year = 2013,
        month = mar,
       volume = {766},
       number = {1},
          eid = {43},
        pages = {43},
          doi = {10.1088/0004-637X/766/1/43},
archivePrefix = {arXiv},
       eprint = {1210.6984},
 primaryClass = {astro-ph.SR},
       adsurl = {https://ui.adsabs.harvard.edu/abs/2013ApJ...766...43M}
}

@ARTICLE{2009ApJ...707.1173M,
       author = {{Murphy}, Jeremiah W. and {Ott}, Christian D. and {Burrows}, Adam},
        title = "{A Model for Gravitational Wave Emission from Neutrino-Driven Core-Collapse Supernovae}",
      journal = {\apj},
         year = 2009,
        month = dec,
       volume = {707},
       number = {2},
        pages = {1173-1190},
          doi = {10.1088/0004-637X/707/2/1173},
archivePrefix = {arXiv},
       eprint = {0907.4762},
 primaryClass = {astro-ph.SR},
       adsurl = {https://ui.adsabs.harvard.edu/abs/2009ApJ...707.1173M}
}

@article{2016ApJ...829L..14K,
 adsurl = {https://ui.adsabs.harvard.edu/abs/2016ApJ...829L..14K},
 archiveprefix = {arXiv},
 author = {{Kuroda}, Takami and {Kotake}, Kei and {Takiwaki}, Tomoya},
 doi = {10.3847/2041-8205/829/1/L14},
 eid = {L14},
 eprint = {1605.09215},
 journal = {\apjl},
 month = {September},
 number = {1},
 pages = {L14},
 primaryclass = {astro-ph.HE},
 title = {{A New Gravitational-wave Signature from Standing Accretion Shock Instability in Supernovae}},
 volume = {829},
 year = {2016}
}

@ARTICLE{2022MNRAS.516.1752M,
       author = {{Matsumoto}, J. and {Asahina}, Y. and {Takiwaki}, T. and {Kotake}, K. and {Takahashi}, H.~R.},
        title = "{Magnetic support for neutrino-driven explosion of 3D non-rotating core-collapse supernova models}",
      journal = {\mnras},
         year = 2022,
        month = oct,
       volume = {516},
       number = {2},
        pages = {1752-1767},
          doi = {10.1093/mnras/stac2335},
archivePrefix = {arXiv},
       eprint = {2202.07967},
 primaryClass = {astro-ph.HE},
       adsurl = {https://ui.adsabs.harvard.edu/abs/2022MNRAS.516.1752M}
}

@ARTICLE{2026MNRAS.548ag626V,
       author = {{Varma}, Vishnu and {M{\"u}ller}, Bernhard},
        title = "{Resolution dependence in magnetohydrodynamic simulations of neutrino-driven core-collapse supernovae}",
      journal = {\mnras},
         year = 2026,
        month = may,
       volume = {548},
       number = {2},
          eid = {stag626},
        pages = {stag626},
          doi = {10.1093/mnras/stag626},
archivePrefix = {arXiv},
       eprint = {2601.18357},
 primaryClass = {astro-ph.HE},
       adsurl = {https://ui.adsabs.harvard.edu/abs/2026MNRAS.548ag626V}
}

@ARTICLE{2015ApJ...808...70A,
       author = {{Abdikamalov}, Ernazar and {Ott}, Christian D. and {Radice}, David and {Roberts}, Luke F. and {Haas}, Roland and {Reisswig}, Christian and {M{\"o}sta}, Philipp and {Klion}, Hannah and {Schnetter}, Erik},
        title = "{Neutrino-driven Turbulent Convection and Standing Accretion Shock Instability in Three-dimensional Core-collapse Supernovae}",
      journal = {\apj},
         year = 2015,
        month = jul,
       volume = {808},
       number = {1},
          eid = {70},
        pages = {70},
          doi = {10.1088/0004-637X/808/1/70},
archivePrefix = {arXiv},
       eprint = {1409.7078},
 primaryClass = {astro-ph.HE},
       adsurl = {https://ui.adsabs.harvard.edu/abs/2015ApJ...808...70A}
}

@ARTICLE{1998RvMP...70....1B,
       author = {{Balbus}, Steven A. and {Hawley}, John F.},
        title = "{Instability, turbulence, and enhanced transport in accretion disks}",
      journal = {Reviews of Modern Physics},
         year = 1998,
        month = jan,
       volume = {70},
       number = {1},
        pages = {1-53},
          doi = {10.1103/RevModPhys.70.1},
       adsurl = {https://ui.adsabs.harvard.edu/abs/1998RvMP...70....1B}
}

@ARTICLE{2003ApJ...584..954A,
       author = {{Akiyama}, Shizuka and {Wheeler}, J. Craig and {Meier}, David L. and {Lichtenstadt}, Itamar},
        title = "{The Magnetorotational Instability in Core-Collapse Supernova Explosions}",
      journal = {\apj},
         year = 2003,
        month = feb,
       volume = {584},
       number = {2},
        pages = {954-970},
          doi = {10.1086/344135},
archivePrefix = {arXiv},
       eprint = {astro-ph/0208128},
 primaryClass = {astro-ph},
       adsurl = {https://ui.adsabs.harvard.edu/abs/2003ApJ...584..954A}
}

@ARTICLE{2009A&A...498..241O,
       author = {{Obergaulinger}, M. and {Cerd{\'a}-Dur{\'a}n}, P. and {M{\"u}ller}, E. and {Aloy}, M.~A.},
        title = "{Semi-global simulations of the magneto-rotational instability in core collapse supernovae}",
      journal = {\aap},
         year = 2009,
        month = apr,
       volume = {498},
       number = {1},
        pages = {241-271},
          doi = {10.1051/0004-6361/200811323},
archivePrefix = {arXiv},
       eprint = {0811.1652},
 primaryClass = {astro-ph},
       adsurl = {https://ui.adsabs.harvard.edu/abs/2009A&A...498..241O}
}

@ARTICLE{2015Natur.528..376M,
       author = {{M{\"o}sta}, Philipp and {Ott}, Christian D. and {Radice}, David and {Roberts}, Luke F. and {Schnetter}, Erik and {Haas}, Roland},
        title = "{A large-scale dynamo and magnetoturbulence in rapidly rotating core-collapse supernovae}",
      journal = {\nat},
         year = 2015,
        month = dec,
       volume = {528},
       number = {7582},
        pages = {376-379},
          doi = {10.1038/nature15755},
archivePrefix = {arXiv},
       eprint = {1512.00838},
 primaryClass = {astro-ph.HE},
       adsurl = {https://ui.adsabs.harvard.edu/abs/2015Natur.528..376M}
}

@ARTICLE{2016MNRAS.456.3782R,
       author = {{Rembiasz}, T. and {Obergaulinger}, M. and {Cerd{\'a}-Dur{\'a}n}, P. and {M{\"u}ller}, E. and {Aloy}, M.~A.},
        title = "{Termination of the magnetorotational instability via parasitic instabilities in core-collapse supernovae}",
      journal = {\mnras},
         year = 2016,
        month = mar,
       volume = {456},
       number = {4},
        pages = {3782-3802},
          doi = {10.1093/mnras/stv2917},
archivePrefix = {arXiv},
       eprint = {1508.04799},
 primaryClass = {astro-ph.SR},
       adsurl = {https://ui.adsabs.harvard.edu/abs/2016MNRAS.456.3782R}
}

@ARTICLE{2016MNRAS.460.3316R,
       author = {{Rembiasz}, T. and {Guilet}, J. and {Obergaulinger}, M. and {Cerd{\'a}-Dur{\'a}n}, P. and {Aloy}, M.~A. and {M{\"u}ller}, E.},
        title = "{On the maximum magnetic field amplification by the magnetorotational instability in core-collapse supernovae}",
      journal = {\mnras},
         year = 2016,
        month = aug,
       volume = {460},
       number = {3},
        pages = {3316-3334},
          doi = {10.1093/mnras/stw1201},
archivePrefix = {arXiv},
       eprint = {1603.00466},
 primaryClass = {astro-ph.SR},
       adsurl = {https://ui.adsabs.harvard.edu/abs/2016MNRAS.460.3316R}
}

@ARTICLE{2014MNRAS.445.3169O,
       author = {{Obergaulinger}, M. and {Janka}, H. -Th. and {Aloy}, M.~A.},
        title = "{Magnetic field amplification and magnetically supported explosions of collapsing, non-rotating stellar cores}",
      journal = {\mnras},
         year = 2014,
        month = dec,
       volume = {445},
       number = {3},
        pages = {3169-3199},
          doi = {10.1093/mnras/stu1969},
archivePrefix = {arXiv},
       eprint = {1405.7466},
 primaryClass = {astro-ph.SR},
       adsurl = {https://ui.adsabs.harvard.edu/abs/2014MNRAS.445.3169O}
}

@ARTICLE{2010ApJ...713.1219E,
       author = {{Endeve}, Eirik and {Cardall}, Christian Y. and {Budiardja}, Reuben D. and {Mezzacappa}, Anthony},
        title = "{Generation of Magnetic Fields By the Stationary Accretion Shock Instability}",
      journal = {\apj},
         year = 2010,
        month = apr,
       volume = {713},
       number = {2},
        pages = {1219-1243},
          doi = {10.1088/0004-637X/713/2/1219},
archivePrefix = {arXiv},
       eprint = {0811.3385},
 primaryClass = {astro-ph},
       adsurl = {https://ui.adsabs.harvard.edu/abs/2010ApJ...713.1219E}
}

@ARTICLE{2012ApJ...751...26E,
       author = {{Endeve}, Eirik and {Cardall}, Christian Y. and {Budiardja}, Reuben D. and {Beck}, Samuel W. and {Bejnood}, Alborz and {Toedte}, Ross J. and {Mezzacappa}, Anthony and {Blondin}, John M.},
        title = "{Turbulent Magnetic Field Amplification from Spiral SASI Modes: Implications for Core-collapse Supernovae and Proto-neutron Star Magnetization}",
      journal = {\apj},
         year = 2012,
        month = may,
       volume = {751},
       number = {1},
          eid = {26},
        pages = {26},
          doi = {10.1088/0004-637X/751/1/26},
archivePrefix = {arXiv},
       eprint = {1203.3108},
 primaryClass = {astro-ph.SR},
       adsurl = {https://ui.adsabs.harvard.edu/abs/2012ApJ...751...26E}
}

@ARTICLE{2025MNRAS.536..280N,
       author = {{Nakamura}, Ko and {Takiwaki}, Tomoya and {Matsumoto}, Jin and {Kotake}, Kei},
        title = "{Three-dimensional magnetohydrodynamic simulations of core-collapse supernovae - I. Hydrodynamic evolution and protoneutron star properties}",
      journal = {\mnras},
         year = 2025,
        month = jan,
       volume = {536},
       number = {1},
        pages = {280-294},
          doi = {10.1093/mnras/stae2611},
archivePrefix = {arXiv},
       eprint = {2405.08367},
 primaryClass = {astro-ph.HE},
       adsurl = {https://ui.adsabs.harvard.edu/abs/2025MNRAS.536..280N}
}

@ARTICLE{2020MNRAS.498L.109M,
       author = {{M{\"u}ller}, Bernhard and {Varma}, Vishnu},
        title = "{A 3D simulation of a neutrino-driven supernova explosion aided by convection and magnetic fields}",
      journal = {\mnras},
         year = 2020,
        month = nov,
       volume = {498},
       number = {1},
        pages = {L109-L113},
          doi = {10.1093/mnrasl/slaa137},
archivePrefix = {arXiv},
       eprint = {2007.04775},
 primaryClass = {astro-ph.HE},
       adsurl = {https://ui.adsabs.harvard.edu/abs/2020MNRAS.498L.109M}
}

@incollection{Ahrens2005ParaView,
  author    = {James Ahrens and Berk Geveci and Charles Law},
  title     = {ParaView: An End-User Tool for Large Data Visualization},
  booktitle = {Visualization Handbook},
  editor    = {Charles D. Hansen and Christopher R. Johnson},
  publisher = {Elsevier},
  year      = {2005},
  pages     = {717--731},
  isbn      = {9780123875822},
  doi       = {10.1016/B978-012387582-2/50038-1}
}

@ARTICLE{2023MNRAS.520.5622B,
       author = {{Bugli}, M. and {Guilet}, J. and {Foglizzo}, T. and {Obergaulinger}, M.},
        title = "{Three-dimensional core-collapse supernovae with complex magnetic structures - II. Rotational instabilities and multimessenger signatures}",
      journal = {\mnras},
         year = 2023,
        month = apr,
       volume = {520},
       number = {4},
        pages = {5622-5634},
          doi = {10.1093/mnras/stad496},
archivePrefix = {arXiv},
       eprint = {2210.05012},
 primaryClass = {astro-ph.HE},
       adsurl = {https://ui.adsabs.harvard.edu/abs/2023MNRAS.520.5622B}
}

@ARTICLE{2007ApJ...654.1006F,
       author = {{Foglizzo}, T. and {Galletti}, P. and {Scheck}, L. and {Janka}, H.-Th.},
        title = "{Instability of a Stalled Accretion Shock: Evidence for the Advective-Acoustic Cycle}",
      journal = {\apj},
         year = 2007,
        month = jan,
       volume = {654},
       number = {2},
        pages = {1006-1021},
          doi = {10.1086/509612},
archivePrefix = {arXiv},
       eprint = {astro-ph/0606640},
 primaryClass = {astro-ph},
       adsurl = {https://ui.adsabs.harvard.edu/abs/2007ApJ...654.1006F}
}

@ARTICLE{2013ApJ...771...52M,
       author = {{Murphy}, Jeremiah W. and {Dolence}, Joshua C. and {Burrows}, Adam},
        title = "{The Dominance of Neutrino-driven Convection in Core-collapse Supernovae}",
      journal = {\apj},
         year = 2013,
        month = jul,
       volume = {771},
       number = {1},
          eid = {52},
        pages = {52},
          doi = {10.1088/0004-637X/771/1/52},
archivePrefix = {arXiv},
       eprint = {1205.3491},
 primaryClass = {astro-ph.SR},
       adsurl = {https://ui.adsabs.harvard.edu/abs/2013ApJ...771...52M}
}

@ARTICLE{2015MNRAS.448.2141M,
       author = {{M{\"u}ller}, B. and {Janka}, H. -Th.},
        title = "{Non-radial instabilities and progenitor asphericities in core-collapse supernovae}",
      journal = {\mnras},
         year = 2015,
        month = apr,
       volume = {448},
       number = {3},
        pages = {2141-2174},
          doi = {10.1093/mnras/stv101},
archivePrefix = {arXiv},
       eprint = {1409.4783},
 primaryClass = {astro-ph.SR},
       adsurl = {https://ui.adsabs.harvard.edu/abs/2015MNRAS.448.2141M}
}

@ARTICLE{2014ApJ...785L..29M,
       author = {{M{\"o}sta}, Philipp and {Richers}, Sherwood and {Ott}, Christian D. and {Haas}, Roland and {Piro}, Anthony L. and {Boydstun}, Kristen and {Abdikamalov}, Ernazar and {Reisswig}, Christian and {Schnetter}, Erik},
        title = "{Magnetorotational Core-collapse Supernovae in Three Dimensions}",
      journal = {\apjl},
         year = 2014,
        month = apr,
       volume = {785},
       number = {2},
          eid = {L29},
        pages = {L29},
          doi = {10.1088/2041-8205/785/2/L29},
archivePrefix = {arXiv},
       eprint = {1403.1230},
 primaryClass = {astro-ph.HE},
       adsurl = {https://ui.adsabs.harvard.edu/abs/2014ApJ...785L..29M}
}

@ARTICLE{2021MNRAS.507..443B,
       author = {{Bugli}, M. and {Guilet}, J. and {Obergaulinger}, M.},
        title = "{Three-dimensional core-collapse supernovae with complex magnetic structures - I. Explosion dynamics}",
      journal = {\mnras},
         year = 2021,
        month = oct,
       volume = {507},
       number = {1},
        pages = {443-454},
          doi = {10.1093/mnras/stab2161},
archivePrefix = {arXiv},
       eprint = {2105.00665},
 primaryClass = {astro-ph.HE},
       adsurl = {https://ui.adsabs.harvard.edu/abs/2021MNRAS.507..443B}
}

@ARTICLE{2023MNRAS.522.6070P,
       author = {{Powell}, Jade and {M{\"u}ller}, Bernhard and {Aguilera-Dena}, David R. and {Langer}, Norbert},
        title = "{Three dimensional magnetorotational core-collapse supernova explosions of a 39 solar mass progenitor star}",
      journal = {\mnras},
         year = 2023,
        month = jul,
       volume = {522},
       number = {4},
        pages = {6070-6086},
          doi = {10.1093/mnras/stad1292},
archivePrefix = {arXiv},
       eprint = {2212.00200},
 primaryClass = {astro-ph.HE},
       adsurl = {https://ui.adsabs.harvard.edu/abs/2023MNRAS.522.6070P}
}

@ARTICLE{2012ApJ...750L..22W,
       author = {{Winteler}, C. and {K{\"a}ppeli}, R. and {Perego}, A. and {Arcones}, A. and {Vasset}, N. and {Nishimura}, N. and {Liebend{\"o}rfer}, M. and {Thielemann}, F.-K.},
        title = "{Magnetorotationally Driven Supernovae as the Origin of Early Galaxy r-process Elements?}",
      journal = {\apjl},
         year = 2012,
        month = may,
       volume = {750},
       number = {1},
          eid = {L22},
        pages = {L22},
          doi = {10.1088/2041-8205/750/1/L22},
archivePrefix = {arXiv},
       eprint = {1203.0616},
 primaryClass = {astro-ph.SR},
       adsurl = {https://ui.adsabs.harvard.edu/abs/2012ApJ...750L..22W}
}

@ARTICLE{2020MNRAS.492.4613O,
       author = {{Obergaulinger}, M. and {Aloy}, M. {\'A}.},
        title = "{Magnetorotational core collapse of possible GRB progenitors - I. Explosion mechanisms}",
      journal = {\mnras},
         year = 2020,
        month = mar,
       volume = {492},
       number = {4},
        pages = {4613-4634},
          doi = {10.1093/mnras/staa096},
archivePrefix = {arXiv},
       eprint = {1909.01105},
 primaryClass = {astro-ph.HE},
       adsurl = {https://ui.adsabs.harvard.edu/abs/2020MNRAS.492.4613O}
}

@ARTICLE{2020ApJ...896..102K,
       author = {{Kuroda}, Takami and {Arcones}, Almudena and {Takiwaki}, Tomoya and {Kotake}, Kei},
        title = "{Magnetorotational Explosion of a Massive Star Supported by Neutrino Heating in General Relativistic Three-dimensional Simulations}",
      journal = {\apj},
         year = 2020,
        month = jun,
       volume = {896},
       number = {2},
          eid = {102},
        pages = {102},
          doi = {10.3847/1538-4357/ab9308},
archivePrefix = {arXiv},
       eprint = {2003.02004},
 primaryClass = {astro-ph.HE},
       adsurl = {https://ui.adsabs.harvard.edu/abs/2020ApJ...896..102K}
}

@ARTICLE{2023MNRAS.518.3622V,
       author = {{Varma}, Vishnu and {M{\"u}ller}, Bernhard and {Schneider}, Fabian R.~N.},
        title = "{3D simulations of strongly magnetized non-rotating supernovae: explosion dynamics and remnant properties}",
      journal = {\mnras},
         year = 2023,
        month = jan,
       volume = {518},
       number = {3},
        pages = {3622-3636},
          doi = {10.1093/mnras/stac3247},
archivePrefix = {arXiv},
       eprint = {2204.11009},
 primaryClass = {astro-ph.HE},
       adsurl = {https://ui.adsabs.harvard.edu/abs/2023MNRAS.518.3622V}
}

@ARTICLE{2020SciA....6.2732R,
       author = {{Raynaud}, Rapha{\"e}l and {Guilet}, J{\'e}r{\^o}me and {Janka}, Hans-Thomas and {Gastine}, Thomas},
        title = "{Magnetar formation through a convective dynamo in protoneutron stars}",
      journal = {Science Advances},
         year = 2020,
        month = mar,
       volume = {6},
       number = {11},
        pages = {eaay2732},
          doi = {10.1126/sciadv.aay2732},
archivePrefix = {arXiv},
       eprint = {2003.06662},
 primaryClass = {astro-ph.HE},
       adsurl = {https://ui.adsabs.harvard.edu/abs/2020SciA....6.2732R}
}

@ARTICLE{2022ApJ...924...75M,
       author = {{Masada}, Youhei and {Takiwaki}, Tomoya and {Kotake}, Kei},
        title = "{Convection and Dynamo in Newly Born Neutron Stars}",
      journal = {\apj},
         year = 2022,
        month = jan,
       volume = {924},
       number = {2},
          eid = {75},
        pages = {75},
          doi = {10.3847/1538-4357/ac34f6},
archivePrefix = {arXiv},
       eprint = {2001.08452},
 primaryClass = {astro-ph.HE},
       adsurl = {https://ui.adsabs.harvard.edu/abs/2022ApJ...924...75M}
}

@ARTICLE{2024MNRAS.528L..96M,
       author = {{Matsumoto}, Jin and {Takiwaki}, Tomoya and {Kotake}, Kei},
        title = "{Neutrino-driven massive stellar explosions in 3D fostered by magnetic fields via turbulent {\ensuremath{\alpha}}-effect}",
      journal = {\mnras},
         year = 2024,
        month = feb,
       volume = {528},
       number = {1},
        pages = {L96-L101},
          doi = {10.1093/mnrasl/slad173},
archivePrefix = {arXiv},
       eprint = {2307.03400},
 primaryClass = {astro-ph.HE},
       adsurl = {https://ui.adsabs.harvard.edu/abs/2024MNRAS.528L..96M}
}

@ARTICLE{2010ApJ...721L.134S,
       author = {{Sur}, Sharanya and {Schleicher}, D.~R.~G. and {Banerjee}, Robi and {Federrath}, Christoph and {Klessen}, Ralf S.},
        title = "{The Generation of Strong Magnetic Fields During the Formation of the First Stars}",
      journal = {\apjl},
         year = 2010,
        month = oct,
       volume = {721},
       number = {2},
        pages = {L134-L138},
          doi = {10.1088/2041-8205/721/2/L134},
archivePrefix = {arXiv},
       eprint = {1008.3481},
 primaryClass = {astro-ph.CO},
       adsurl = {https://ui.adsabs.harvard.edu/abs/2010ApJ...721L.134S}
}

@ARTICLE{2011ApJ...731...62F,
       author = {{Federrath}, Christoph and {Sur}, Sharanya and {Schleicher}, Dominik R.~G. and {Banerjee}, Robi and {Klessen}, Ralf S.},
        title = "{A New Jeans Resolution Criterion for (M)HD Simulations of Self-gravitating Gas: Application to Magnetic Field Amplification by Gravity-driven Turbulence}",
      journal = {\apj},
         year = 2011,
        month = apr,
       volume = {731},
       number = {1},
          eid = {62},
        pages = {62},
          doi = {10.1088/0004-637X/731/1/62},
archivePrefix = {arXiv},
       eprint = {1102.0266},
 primaryClass = {astro-ph.SR},
       adsurl = {https://ui.adsabs.harvard.edu/abs/2011ApJ...731...62F}
}

@ARTICLE{2013ApJ...770L..19S,
       author = {{Sawai}, H. and {Yamada}, S. and {Suzuki}, H.},
        title = "{Global Simulations of Magnetorotational Instability in the Collapsed Core of a Massive Star}",
      journal = {\apjl},
         year = 2013,
        month = jun,
       volume = {770},
       number = {2},
          eid = {L19},
        pages = {L19},
          doi = {10.1088/2041-8205/770/2/L19},
archivePrefix = {arXiv},
       eprint = {1303.2856},
 primaryClass = {astro-ph.HE},
       adsurl = {https://ui.adsabs.harvard.edu/abs/2013ApJ...770L..19S}
}

@ARTICLE{2026MNRAS.548ag646S,
       author = {{Shankar}, Swapnil and {M{\"o}sta}, Philipp and {Haas}, Roland and {Schnetter}, Erik},
        title = "{3D full-GR simulations of magnetorotational core-collapse supernovae on GPUs: a systematic study of rotation rates and magnetic fields}",
      journal = {\mnras},
         year = 2026,
        month = may,
       volume = {548},
       number = {2},
          eid = {stag646},
        pages = {stag646},
          doi = {10.1093/mnras/stag646},
archivePrefix = {arXiv},
       eprint = {2504.11537},
 primaryClass = {astro-ph.HE},
       adsurl = {https://ui.adsabs.harvard.edu/abs/2026MNRAS.548ag646S}
}

@ARTICLE{2021ApJ...914..140P,
       author = {{Pan}, Kuo-Chuan and {Liebend{\"o}rfer}, Matthias and {Couch}, Sean M. and {Thielemann}, Friedrich-Karl},
        title = "{Stellar Mass Black Hole Formation and Multimessenger Signals from Three-dimensional Rotating Core-collapse Supernova Simulations}",
      journal = {\apj},
         year = 2021,
        month = jun,
       volume = {914},
       number = {2},
          eid = {140},
        pages = {140},
          doi = {10.3847/1538-4357/abfb05},
archivePrefix = {arXiv},
       eprint = {2010.02453},
 primaryClass = {astro-ph.HE},
       adsurl = {https://ui.adsabs.harvard.edu/abs/2021ApJ...914..140P}
}

@ARTICLE{2026CQGra..43n5018P,
       author = {{Pan}, Kuo-Chuan and {Li}, Yi-Fang},
        title = "{From jets to failed supernovae: morphologies and gravitational-wave signatures in two-dimensional magnetorotational core-collapse supernovae}",
      journal = {Classical and Quantum Gravity},
         year = 2026,
        month = jul,
       volume = {43},
       number = {14},
          eid = {145018},
        pages = {145018},
          doi = {10.1088/1361-6382/ae86a9},
       adsurl = {https://ui.adsabs.harvard.edu/abs/2026CQGra..43n5018P}
}

@ARTICLE{2026arXiv260525879M,
       author = {{Mueller}, B. and {Sykes}, B.},
        title = "{Core-collapse supernovae and supernova neutrinos}",
      journal = {arXiv e-prints},
         year = 2026,
        month = may,
          eid = {arXiv:2605.25879},
        pages = {arXiv:2605.25879},
          doi = {10.48550/arXiv.2605.25879},
archivePrefix = {arXiv},
       eprint = {2605.25879},
 primaryClass = {astro-ph.HE},
       adsurl = {https://ui.adsabs.harvard.edu/abs/2026arXiv260525879M}
}

@ARTICLE{2014ApJ...785..123C,
       author = {{Couch}, Sean M. and {O'Connor}, Evan P.},
        title = "{High-resolution Three-dimensional Simulations of Core-collapse Supernovae in Multiple Progenitors}",
      journal = {\apj},
         year = 2014,
        month = apr,
       volume = {785},
       number = {2},
          eid = {123},
        pages = {123},
          doi = {10.1088/0004-637X/785/2/123},
archivePrefix = {arXiv},
       eprint = {1310.5728},
 primaryClass = {astro-ph.HE},
       adsurl = {https://ui.adsabs.harvard.edu/abs/2014ApJ...785..123C}
}

@ARTICLE{2020MNRAS.492...58B,
       author = {{Bugli}, M. and {Guilet}, J. and {Obergaulinger}, M. and {Cerd{\'a}-Dur{\'a}n}, P. and {Aloy}, M.~A.},
        title = "{The impact of non-dipolar magnetic fields in core-collapse supernovae}",
      journal = {\mnras},
         year = 2020,
        month = feb,
       volume = {492},
       number = {1},
        pages = {58-71},
          doi = {10.1093/mnras/stz3483},
archivePrefix = {arXiv},
       eprint = {1909.02824},
 primaryClass = {astro-ph.HE},
       adsurl = {https://ui.adsabs.harvard.edu/abs/2020MNRAS.492...58B}
}

@ARTICLE{2023MNRAS.526.5249V,
       author = {{Varma}, Vishnu and {M{\"u}ller}, Bernhard},
        title = "{3D simulations of magnetoconvection in a rapidly rotating supernova progenitor}",
      journal = {\mnras},
         year = 2023,
        month = dec,
       volume = {526},
       number = {4},
        pages = {5249-5262},
          doi = {10.1093/mnras/stad3113},
archivePrefix = {arXiv},
       eprint = {2307.04833},
 primaryClass = {astro-ph.SR},
       adsurl = {https://ui.adsabs.harvard.edu/abs/2023MNRAS.526.5249V}
}

@ARTICLE{2026CQGra..43n3001M,
       author = {{M{\"u}ller}, Bernhard},
        title = "{Core-collapse supernovae and their gravitational wave signals: the status of theory and modeling}",
      journal = {Classical and Quantum Gravity},
         year = 2026,
        month = jul,
       volume = {43},
       number = {14},
          eid = {143001},
        pages = {143001},
          doi = {10.1088/1361-6382/ae8a08},
archivePrefix = {arXiv},
       eprint = {2603.24243},
 primaryClass = {astro-ph.HE},
       adsurl = {https://ui.adsabs.harvard.edu/abs/2026CQGra..43n3001M}
}

@ARTICLE{2025RvMP...97d1002M,
       author = {{Mezzacappa}, A. and {Zanolin}, M.},
        title = "{Colloquium: Gravitational waves from neutrino-driven core collapse supernovae}",
      journal = {Reviews of Modern Physics},
         year = 2025,
        month = oct,
       volume = {97},
       number = {4},
          eid = {041002},
        pages = {041002},
          doi = {10.1103/pv6p-dtr2},
       adsurl = {https://ui.adsabs.harvard.edu/abs/2025RvMP...97d1002M}
}

@ARTICLE{2025ARNPS..75..425J,
       author = {{Janka}, Hans-Thomas},
        title = "{Long-Term Multidimensional Models of Core-Collapse Supernovae: Progress and Challenges}",
      journal = {Annual Review of Nuclear and Particle Science},
         year = 2025,
        month = sep,
       volume = {75},
       number = {1},
        pages = {425-461},
          doi = {10.1146/annurev-nucl-121423-100945},
archivePrefix = {arXiv},
       eprint = {2502.14836},
 primaryClass = {astro-ph.HE},
       adsurl = {https://ui.adsabs.harvard.edu/abs/2025ARNPS..75..425J}
}

@ARTICLE{1997PThPS.128..183O,
       author = {{Oohara}, Ken-ichi and {Nakamura}, Takashi and {Shibata}, Masaru},
        title = "{Chapter 3. A Way to 3D Numerical Relativity}",
      journal = {Progress of Theoretical Physics Supplement},
         year = 1997,
        month = jan,
       volume = {128},
        pages = {183-249},
          doi = {10.1143/PTPS.128.183},
       adsurl = {https://ui.adsabs.harvard.edu/abs/1997PThPS.128..183O}
}

@ARTICLE{2001JCoPh.174..614B,
       author = {{Balsara}, Dinshaw S.},
        title = "{Divergence-Free Adaptive Mesh Refinement for Magnetohydrodynamics}",
      journal = {Journal of Computational Physics},
         year = 2001,
        month = dec,
       volume = {174},
       number = {2},
        pages = {614-648},
          doi = {10.1006/jcph.2001.6917},
archivePrefix = {arXiv},
       eprint = {astro-ph/0112150},
 primaryClass = {astro-ph},
       adsurl = {https://ui.adsabs.harvard.edu/abs/2001JCoPh.174..614B}
}

@ARTICLE{2026ApJS..284...30T,
       author = {{Tsai}, Shin-Rong and {Schive}, Hsi-Yu and {Turk}, Matthew J.},
        title = "{libyt: An In Situ Interface Connecting Simulations with yt, Python, and Jupyter Workflows}",
      journal = {\apjs},
         year = 2026,
        month = may,
       volume = {284},
       number = {1},
          eid = {30},
        pages = {30},
          doi = {10.3847/1538-4365/ae5640},
archivePrefix = {arXiv},
       eprint = {2512.11142},
 primaryClass = {astro-ph.IM},
       adsurl = {https://ui.adsabs.harvard.edu/abs/2026ApJS..284...30T}
}

@book{Toro2009,
  author = {Toro, E. F.},
  title = {Riemann Solvers and Numerical Methods for Fluid Dynamics: A Practical Introduction},
  edition = {3rd},
  publisher = {Springer},
  address = {Berlin},
  year = {2009},
  doi = {10.1007/b79761}
}

@ARTICLE{1984JCoPh..54..174C,
       author = {{Colella}, P. and {Woodward}, Paul R.},
        title = "{The Piecewise Parabolic Method (PPM) for Gas-Dynamical Simulations}",
      journal = {Journal of Computational Physics},
         year = 1984,
        month = sep,
       volume = {54},
        pages = {174-201},
          doi = {10.1016/0021-9991(84)90143-8},
       adsurl = {https://ui.adsabs.harvard.edu/abs/1984JCoPh..54..174C}
}

@ARTICLE{2005JCoPh.208..315M,
       author = {{Miyoshi}, Takahiro and {Kusano}, Kanya},
        title = "{A multi-state HLL approximate Riemann solver for ideal magnetohydrodynamics}",
      journal = {Journal of Computational Physics},
         year = 2005,
        month = sep,
       volume = {208},
       number = {1},
        pages = {315-344},
          doi = {10.1016/j.jcp.2005.02.017},
       adsurl = {https://ui.adsabs.harvard.edu/abs/2005JCoPh.208..315M}
}

@ARTICLE{2015ApJ...799....5C,
       author = {{Couch}, Sean M. and {Ott}, Christian D.},
        title = "{The Role of Turbulence in Neutrino-driven Core-collapse Supernova Explosions}",
      journal = {\apj},
         year = 2015,
        month = jan,
       volume = {799},
       number = {1},
          eid = {5},
        pages = {5},
          doi = {10.1088/0004-637X/799/1/5},
archivePrefix = {arXiv},
       eprint = {1408.1399},
 primaryClass = {astro-ph.HE},
       adsurl = {https://ui.adsabs.harvard.edu/abs/2015ApJ...799....5C}
}

@ARTICLE{2018A&A...619A.118C,
       author = {{Cabez{\'o}n}, Rub{\'e}n M. and {Pan}, Kuo-Chuan and {Liebend{\"o}rfer}, Matthias and {Kuroda}, Takami and {Ebinger}, Kevin and {Heinimann}, Oliver and {Perego}, Albino and {Thielemann}, Friedrich-Karl},
        title = "{Core-collapse supernovae in the hall of mirrors. A three-dimensional code-comparison project}",
      journal = {\aap},
         year = 2018,
        month = nov,
       volume = {619},
          eid = {A118},
        pages = {A118},
          doi = {10.1051/0004-6361/201833705},
archivePrefix = {arXiv},
       eprint = {1806.09184},
 primaryClass = {astro-ph.HE},
       adsurl = {https://ui.adsabs.harvard.edu/abs/2018A&A...619A.118C}
}

@ARTICLE{2024PhRvD.109l3021S,
       author = {{Sotani}, Hajime and {M{\"u}ller}, Bernhard and {Takiwaki}, Tomoya},
        title = "{Universality in supernova gravitational waves with protoneutron star properties}",
      journal = {\prd},
         year = 2024,
        month = jun,
       volume = {109},
       number = {12},
          eid = {123021},
        pages = {123021},
          doi = {10.1103/PhysRevD.109.123021},
archivePrefix = {arXiv},
       eprint = {2405.09030},
 primaryClass = {astro-ph.HE},
       adsurl = {https://ui.adsabs.harvard.edu/abs/2024PhRvD.109l3021S}
}

@ARTICLE{2018ApJ...854...63O,
       author = {{O'Connor}, Evan P. and {Couch}, Sean M.},
        title = "{Two-dimensional Core-collapse Supernova Explosions Aided by General Relativity with Multidimensional Neutrino Transport}",
      journal = {\apj},
         year = 2018,
        month = feb,
       volume = {854},
       number = {1},
          eid = {63},
        pages = {63},
          doi = {10.3847/1538-4357/aaa893},
archivePrefix = {arXiv},
       eprint = {1511.07443},
 primaryClass = {astro-ph.HE},
       adsurl = {https://ui.adsabs.harvard.edu/abs/2018ApJ...854...63O}
}

@ARTICLE{2011ApJ...730...70O,
       author = {{O'Connor}, Evan and {Ott}, Christian D.},
        title = "{Black Hole Formation in Failing Core-Collapse Supernovae}",
      journal = {\apj},
         year = 2011,
        month = apr,
       volume = {730},
       number = {2},
          eid = {70},
        pages = {70},
          doi = {10.1088/0004-637X/730/2/70},
archivePrefix = {arXiv},
       eprint = {1010.5550},
 primaryClass = {astro-ph.HE},
       adsurl = {https://ui.adsabs.harvard.edu/abs/2011ApJ...730...70O}
}

@ARTICLE{1987IJNMF...7.1093L,
       author = {{Lohner}, Rainald and {Morgan}, Ken and {Peraire}, Jaime and {Vahdati}, Mehdi},
        title = "{Finite element flux-corrected transport (FEM-FCT) for the Euler and Navier-Stokes equations}",
      journal = {International Journal for Numerical Methods in Fluids},
         year = 1987,
        month = oct,
       volume = {7},
        pages = {1093-1109},
          doi = {10.1002/fld.1650071007},
       adsurl = {https://ui.adsabs.harvard.edu/abs/1987IJNMF...7.1093L}
}

@ARTICLE{2000ApJS..131..273F,
       author = {{Fryxell}, B. and {Olson}, K. and {Ricker}, P. and {Timmes}, F.~X. and {Zingale}, M. and {Lamb}, D.~Q. and {MacNeice}, P. and {Rosner}, R. and {Truran}, J.~W. and {Tufo}, H.},
        title = "{FLASH: An Adaptive Mesh Hydrodynamics Code for Modeling Astrophysical Thermonuclear Flashes}",
      journal = {\apjs},
         year = 2000,
        month = nov,
       volume = {131},
       number = {1},
        pages = {273-334},
          doi = {10.1086/317361},
       adsurl = {https://ui.adsabs.harvard.edu/abs/2000ApJS..131..273F}
}
\bibliographystyle{aasjournalv7}

\end{document}